\documentclass[11pt,letterpaper]{article}
\usepackage[margin=1in]{geometry}
\usepackage{amsmath,amssymb,amsthm}
\usepackage[hidelinks,bookmarksdepth=3]{hyperref}
\usepackage{microtype}
\usepackage{tikz}
\usepackage{booktabs}
\newtheorem{theorem}{Theorem}[section]
\newtheorem{lemma}[theorem]{Lemma}
\newtheorem{proposition}[theorem]{Proposition}

\newtheorem{definition}[theorem]{Definition}
\theoremstyle{remark}

\newcommand{\red}{\operatorname{red}}
\newcommand{\supp}{\operatorname{supp}}
\newcommand{\spn}{\operatorname{span}}
\newcommand{\cK}{\mathcal K}
\newcommand{\cW}{\mathcal W}
\newcommand{\cC}{\mathcal C}
\newcommand{\cE}{\mathcal E}
\newcommand{\cS}{\mathcal S}
\title{Explicit codes correcting $t$ edits\\
with redundancy coefficient $2t-1$}
\author{Eyal En Gad\\
Independent researcher\\
\texttt{eyal@engad.me}}
\date{}
\begin{document}
\pagenumbering{Alph}
\begin{titlepage}
\maketitle
\thispagestyle{empty}
\begin{abstract}
We give explicit codes of length $n$ over any fixed alphabet of size $q$
that correct any combination of at most $t$ insertions, deletions and
substitutions, where $t\ge2$ is fixed. Their redundancy is
$(2t-1)\log_q n+O_{t,q}(\log_q\log_q n)$, and code construction,
encoding and decoding are deterministic and take polynomial time in $n$.
The same holds, up to the hidden constants, for $t$ bounded substring
edits, where both the removed and inserted strings have bounded length.
Codes with leading redundancy coefficient $2t-1$ were recently shown to
exist, improving the coefficient $2t$ of Levenshtein's 1965 bound, but
that proof gives no efficient construction, encoder or decoder.
Earlier explicit codes for $t\ge2$ edits have coefficient at least
$2t$, attained for general $t$ in three recent preprints.
As in the existence proof, words are labelled by a linear hash of their
substring counts together with a colour separating confusable words that
share a hash value.
Here we choose the hash deterministically and give a polynomial-time
test that rejects words whose equal-hash conflicts have too many
overlapping edits, and computes the colour of every word that passes it.
The encoder reversibly shortens any word that fails the test,
in the main case by using the overlapping edits that cause the
failure, and repeats until a word passes.
\begingroup
\renewcommand\thefootnote{\fnsymbol{footnote}}%
The main theorem, including the polynomial-time bounds, has been
formally verified in Lean~4.\footnote{\emph{Formal verification and AI
methodology.}
The Lean~4 formalization verifies the main theorem, including
deterministic polynomial-time computability in Mathlib's Turing-machine
model (\url{https://github.com/eengad/deletion-codes-lean}).
OpenAI's GPT, Anthropic's Claude and Google's Gemini were used to
develop the construction, produce the formalization, and draft and
revise the proofs and exposition.
The author guided and simplified the construction, improved the
exposition, verified the formal theorem statement and the project
definitions it depends on, and takes full responsibility for the
content.}%
\addtocounter{footnote}{-1}%
\endgroup
\end{abstract}
\end{titlepage}
\pagenumbering{roman}
\setcounter{tocdepth}{1}
\tableofcontents
\clearpage
\pagenumbering{arabic}

\section{Introduction}\label{sec:intro}

\subsection{Model and definitions}

Fix a finite alphabet $\Sigma$ of size $q\ge2$ and an integer $b\ge1$.
A word is a finite string over $\Sigma$. A \emph{$b$-substring edit}
replaces $U$ by $V$ in a word $AUB$, where $0\le |U|,|V|\le b$ and
$U\ne V$.
For $b=1$, these are exactly ordinary insertions, deletions and substitutions.
Unlike substitutions alone, insertions and deletions change the positions
of the remaining symbols. We seek codes that recover the original message
after any sequence of at most $t$ $b$-substring edits, for a fixed
integer $t\ge1$, using as few redundant symbols as possible.

Let $d_b(x,y)$ be the minimum number of $b$-substring edits transforming
$x$ into $y$. The reverse of an edit is again an edit, so $d_b$ is
symmetric and a metric on finite words. Two words $x$ and $y$ are
\emph{confusable} if a word can be obtained from each by at most $t$
edits. Equivalently, $d_b(x,y)\le2t$. A common received word gives an edit sequence from
$x$ to $y$ of length at most $2t$. Conversely, splitting such a sequence
into two parts of at most $t$ edits each gives a common received word.

A code $\cC\subseteq\Sigma^n$ corrects $t$ such edits if distinct
codewords are not confusable. Its redundancy, measured in $q$-ary
symbols, is
\[
 \red(\cC)=n-\log_q|\cC|.
\]
For an injective encoder $\Sigma^k\to\Sigma^n$, this is $n-k$.
Write $\red^*(n)$ for the minimum redundancy of a code in $\Sigma^n$
correcting $t$ such edits.

\subsection{Previous bounds and constructions}\label{sec:bounds}

The deletion sphere-packing bound
(Levenshtein~\cite{Levenshtein1966} for binary codes,
and~\cite[Theorem~7]{SpeeWeber} over general alphabets) and a greedy
count of confusable partners (as in~\cite{Levenshtein1966}) give
\begin{equation}
 t\log_qn-O_{t,q}(1)\le\red^*(n)\le2t\log_qn+O_{t,b,q}(1).
 \label{eq:lev}
\end{equation}
The lower bound does not depend on $b$ because every code correcting
$t$ $b$-substring edits also corrects $t$ deletions, whereas the count
of confusable partners depends on $b$. We call the constant that
multiplies $\log_qn$ in a redundancy bound its \emph{coefficient}; these two bounds have coefficients $t$ and
$2t$.
For a single insertion or deletion ($t=1$), coefficient $1$ is attained
explicitly by the Varshamov--Tenengolts codes~\cite{VT,Levenshtein1966}
and their nonbinary analogues~\cite{Tenengolts1984}. For every fixed $t\ge2$,
codes with coefficient $2t-1$ were recently shown to
exist~\cite{EnGadExistence}, for mixed edits and for bounded substring
edits over every fixed alphabet. Whether any smaller coefficient can be
reached remains open. The existence proof gives no polynomial-time
construction, encoder or decoder.

For explicit codes, coefficient $2t$ was the best previously known for
any $t\ge2$, attained for general $t$ and mixed edits in three recent
preprints: Gabrys, Singhvi and Yaakobi~\cite{GabrysSinghviYaakobi} and
Bui, Wang, Hagiwara and Vu~\cite{BuiWangHagiwaraVu} treat binary
alphabets, and Xie and Chen~\cite{XieChen} treat every fixed alphabet.
Section~\ref{sec:related} below discusses these and the earlier explicit
constructions.

\subsection{The main result}

We give a deterministic polynomial-time construction that attains the
coefficient $2t-1$ of the existence result, including for bounded
substring edits. For each blocklength, the setup algorithm computes the
\emph{public data} once and makes them available to both the encoder and
the decoder for all messages at that blocklength.

\begin{theorem}[Explicit construction]\label{thm:deterministic}
Fix integers $t\ge2$, $b\ge1$, and an alphabet $\Sigma$ of size
$q\ge2$. There are a constant $C_{t,b,q}$ and deterministic algorithms
with the following property. For every sufficiently large prescribed
length $n$, setup produces public data for an injective encoder
$\operatorname{Enc}_n:\Sigma^{k_n}\to\Sigma^n$ and a decoder, where
\[
 n-k_n\le(2t-1)\log_qn+C_{t,b,q}\log_q\log_qn.
\]
For every message $u\in\Sigma^{k_n}$ and every word $z$ obtained from
$\operatorname{Enc}_n(u)$ by at most $t$ $b$-substring edits, the decoder
returns $u$. Setup, encoding and decoding take polynomial time in $n$,
and the public data have polynomial size.
The polynomials may depend on the fixed parameters $t,b,q$.
\end{theorem}

The codes correct arbitrary mixtures of the permitted edits, including
overlapping edits. Taking $b=1$ gives redundancy
$(2t-1)\log_qn+O_{t,q}(\log_q\log_qn)$ for ordinary mixed edits.
Unlike the existence bound~\cite[Theorem~1.2]{EnGadExistence}, which
gives $(2t-1)\log_qn+C_{t,b}\log_q\log_qn$ with a constant $C_{t,b}$
independent of the alphabet size, the constant $C_{t,b,q}$ here depends
on $q$.

The construction is an asymptotic result: the degrees of the
polynomials and the least length to which it applies are very large,
and we make no attempt to optimize them. For binary codes correcting
two edits, for instance, the bounds proved here on the running times
have degree about $10^4$ (Section~\ref{sec:c-parameters}).

\subsection{Relation to the existence proof}

The existence proof uses a random binary linear hash on substring
counts, a count of overlapping local changes, and a two-colouring
argument, for which some words are discarded. The construction keeps
the substring counts and the saving from overlaps, and replaces the
other ingredients. We work over the field of three elements and
derandomize the choice of the hash by the method of conditional
expectations. The two colours become three, and a polynomial-time test
replaces the discarding: for every word that passes the test, its
colour is computed from the word in polynomial time. Just as the
existence proof uses a union bound over overlapping local changes to
show that few words are discarded, here only a small fraction of words
fail the test, and the union bound becomes a reversible compression
that shortens every failing word.
The existence proof takes the words of one label, as a coset of a
linear code consists of the words with one syndrome; the construction
uses every label and transmits it with the word, as a systematic
encoder appends check symbols. The overall code is not systematic,
however: the encoder leaves a message intact only if it passes the
test, and first shortens the others.

The proof of Theorem~\ref{thm:deterministic} can be read without the
existence paper. Section~\ref{sec:borrowed} restates, with proofs, the
definitions and lemmas on substring counts and local changes
from~\cite[Section~2]{EnGadExistence}, for the range of parameters
used here; this material is not new. No other result
of~\cite{EnGadExistence} is used.

\subsection{Further related work}\label{sec:related}

\paragraph{Deletion and edit correction.}
Table~\ref{tab:explicit} lists the explicit codes that correct a fixed
number of errors, with the coefficient of each; we add here what the
table does not show. For two deletions, Guruswami and
H\aa stad~\cite{GuruswamiHastad} also give codes with coefficient $3$
that decode to a list of at most two words;
Theorem~\ref{thm:deterministic} attains coefficient $3$ with unique
decoding. The codes of Brakensiek, Guruswami and Zbarsky~\cite{BGZ}
were the first explicit ones with redundancy $O_t(\log n)$ for general
fixed $t$. Among the three recent coefficient-$2t$ constructions, Bui,
Wang, Hagiwara and Vu~\cite{BuiWangHagiwaraVu} also allow adjacent
transpositions.

\begin{table}[htbp]
\centering
\small
\renewcommand{\arraystretch}{1.15}
\begin{tabular}{lllll}
\toprule
Reference & Alphabet & Errors corrected & Coefficient & Remainder\\
\midrule
\cite{GuruswamiHastad} & binary & two deletions & $4$
  & $O(\log\log n)$\\
\cite{SongCai} & even $q>2$ & two deletions & $5$
  & $O_q(\log\log n)$\\
\cite{LiuTjuawinataXing} & every $q>2$ & two deletions & $5$
  & $O_q(\log\log n)$\\
\cite{SunGeTwoEdits} & binary & two edits & $6$ & $O(\log\log n)$\\
\cite{PiZhangTwoEdits} & binary & two edits & $6$ & $8$\\
\cite{YeEtAlBursts} & every $q$ & two bursts of exactly $b$ deletions
  & $5$ & $O_{b,q}(\log\log n)$\\
\midrule
\cite{BGZ} & binary & $t$ deletions & $O(t^2\log t)$ & ---\\
\cite{SimaGabrysBruck} & binary & $t$ deletions & $4t$ & $o(\log n)$\\
\cite{SongEtAl} & binary & $t$ deletions & $4t-1$ & $o(\log n)$\\
\cite[Cor.~17, 39]{LiGabrysFarnoud} & every $q$
  & $t$ insertions and deletions & $4t$ & $O_{t,q}(\log\log n)$\\
\cite[Thm.~6]{LiGabrysFarnoud} & binary & $t$ $b$-substring edits
  & $4t$ & $O_{t,b}(\log\log n)$\\
\cite{GabrysSinghviYaakobi} & binary & $t$ edits & $2t$ & $O_t(1)$\\
\cite{BuiWangHagiwaraVu} & binary & $t$ edits & $2t$
  & $O_t(\log\log n)$\\
\cite{XieChen} & every $q$ & $t$ edits & $2t$
  & $O_{t,q}(\log\log n)$\\
\midrule
Theorem~\ref{thm:deterministic} & every $q$ & $t$ $b$-substring edits
  & $2t-1$ & $O_{t,b,q}(\log\log n)$\\
\bottomrule
\end{tabular}
\caption{Explicit codes that correct a fixed number $t\ge2$ of errors. The
redundancy is the coefficient times $\log_qn$ plus the remainder, in
$q$-ary symbols. An \emph{edit} is an insertion, a deletion or a
substitution; a $b$-substring edit replaces a substring of length at
most $b$ by a string of length at most $b$.}
\label{tab:explicit}
\end{table}

Spee and Weber~\cite{SpeeWeber} consider separate budgets of $t_1$
insertions/deletions and $t_2$ substitutions. Their existence bound
has coefficient $2(t_1+t_2)$. With $t=t_1+t_2\ge2$, the code of
Theorem~\ref{thm:deterministic} has the smaller coefficient $2t-1$. It
corrects each such budget pair, and also permits the mixture to vary
subject to the total budget.

For two deletion bursts of exactly $b>1$ symbols, Ye, Sun, Yu, Ge and
Elishco~\cite{YeEtAlBursts} also give an existence bound of
$4\log_qn+2b$. Theorem~\ref{thm:deterministic} covers this special
case with coefficient $3$. Complementary to
Theorem~\ref{thm:deterministic}, Ye and Ge~\cite{YeGeSubstring2026}
treat a single bounded substring edit ($t=1$) and obtain coefficient
$1$ for every fixed alphabet.

\paragraph{Compression and iterative repair.}
Reversible shortening to remove forbidden configurations predates
this work. Elishco, Gabrys, Yaakobi and M\'edard~\cite{RepeatFree}
encode into binary repeat-free words by eliminating repeated windows
and recording their locations. Each repeated-window elimination shortens
the string; their algorithm also has auxiliary constraint-repair steps.
This supplies a direct precedent for compressing violations and iterating
until a constraint holds. More generally, Kobovich, Leitersdorf,
Bar-Lev and Yaakobi~\cite{UniversalFramework} give a framework that
converts reversible compression of forbidden words into a constrained
encoder.

\paragraph{Other error models and regimes.}
Several related settings differ from the fixed-number, fixed-alphabet
worst-case model.
In the oblivious model, where the encoder uses private randomness
unknown to the adversary and a small decoding error probability is
allowed, Con and Li~\cite[Theorem~1.7]{ConLi} give a randomized
construction of binary codes for $t$ deletions with coefficient $t+1$
(whereas setup, encoding and decoding in
Theorem~\ref{thm:deterministic} are deterministic and zero-error).
When the number of edits $t$ grows with $n$, explicit binary codes are
known through deterministic document exchange: Cheng, Jin, Li and
Wu~\cite{CJLW} achieve redundancy $O(t\log n)$, and
Haeupler~\cite{Haeupler2019} achieves $O(t\log^2(n/t))$. Over
sufficiently large alphabets of polynomial size in $n$, a constant
number of redundant symbols suffices for a fixed number of
deletions~\cite{SimaGabrysBruckQary,GrishinZabokritskiy}. For a
positive fraction of
insertions or deletions, one studies rate as a function of that
fraction~\cite{GuruswamiWang,HaeuplerShahrasbi}, and for independent
random deletions, capacity is
central~\cite{Mitzenmacher,CheraghchiRibeiro}.

\section{Technical overview}\label{sec:overview}

We first recall how overlaps among local edits reduce the leading
redundancy coefficient from $2t$ to $2t-1$ in the existence
proof~\cite{EnGadExistence}. We then describe the additional ideas
needed for a deterministic construction with polynomial-time encoding
and decoding.

\subsection{The saving from overlaps}\label{sec:idea}

Two confusable words are at most $2t$ edits apart, so a word has
$O(n^{2t})$ confusable partners. Independent random labels from a
range of order $n^{2t}$ make
it unlikely that a word shares its label with a confusable partner, and
this gives the coefficient $2t$ of~\eqref{eq:lev}.
The existence proof gives each word a \emph{hash value} from a range
about $n$ times smaller, and allows confusable words to share a hash
value. After a few exceptional words are set aside, confusable
pairs that share a hash value, called \emph{conflicts}, form the
\emph{conflict graph}. The words in its components that contain odd
cycles are discarded and the rest are two-coloured; the colour, one
extra bit, then separates every conflicting pair. The hash values are
chosen so that few words are discarded; the largest surviving class of
words with the same hash value and the same colour forms the code.

Restrict to words whose sufficiently long substrings occur at most
once. Represent each word by its \emph{spectrum}, the vector counting
its substrings of a chosen length of order $\log n$. The restriction
ensures that this vector has entries zero and one and determines the
word. The hash value of a word is the image of its spectrum under a
random binary linear map, so two words share a hash value exactly when
the map sends their spectrum difference to zero.

When the $2t$ edits between two confusable words are far apart, or
\emph{separated}, they change the spectrum in $2t$ places, giving $2t$
\emph{local changes}.
Each local change is described by the substrings around the edit,
before and after it. Two changes overlap when their descriptions
contain the same sufficiently long substring. Knowing the substrings
describing one change gives the letters in the shared part of the
other. By the restriction on repeated substrings, a known sufficiently
long substring determines its position in any word that contains it.
A connected group of overlapping local changes is therefore located
from one freely chosen position; the remaining choices contribute only
powers of $\log n$ per local change.

A component containing an odd cycle contains a closed walk with an odd
number of steps, and the spectrum differences along it sum to zero.
Because the length is odd, the differences cannot cancel in pairs
modulo two; from this walk the existence proof extracts a bounded
\emph{witness}:
$d\ge2$ spectrum differences independent modulo two, together with a
further difference that is a sum of at least two of them. In such a
dependence no local change can cancel alone modulo two, so every local
change in the dependence shares a group with another. Counting groups
shows that a witness needs about $(2t-1)d$ freely chosen positions,
where independent choices would need $2td$. A random linear map with
$Q$ hash values sends $d$
independent differences to zero with probability $Q^{-d}$. Taking $Q$
of order $n^{2t-1}$ times a suitable power of $\log n$ makes the union
bound over witnesses small, which gives the coefficient $2t-1$.

\subsection{The three parts of the construction}\label{sec:needs}

Apart from choosing the linear map, the existence proof leaves two
things uncomputed. The colour of a word
is defined through its whole component in the conflict graph, and
that component may be too large to examine. The proof also discards
words, so it gives no map from arbitrary messages to codewords.

The construction keeps the linear map on spectra, but fixes the map
$H$ deterministically, before any word is seen. We
call $H$ the \emph{hash}, and the hash value of a word is the image of
its spectrum under $H$. In the existence proof the map is over the
field of two elements. Here it is over the field $\mathbb F_3$ of
three elements: a
difference of two zero-one spectra has entries $-1$, $0$ and $1$,
which are the three elements of $\mathbb F_3$, whereas modulo two the
removal of a substring cannot be told from its insertion, and the test
must tell them apart (Section~\ref{sec:ov-parity}).

The construction then has three parts. A test accepts or rejects each
word, and computes a colour for the words it accepts. A rejected word
is not discarded: a compressor shortens it, and the encoder repeats
this until a word is accepted. The test may therefore reject any word
that can be shortened, and that is what it looks for.
\begin{description}
\item[The test.] For a word of length $\ell$, the test runs in polynomial
time.
It collects conflicts one at a time, starting from those of the word
itself, and records where their local changes overlap.
It rejects the word as soon as a new conflict overlaps in two places
with conflicts that are already connected to each other by overlaps,
or as soon as more than about $\log \ell/\log\log \ell$ conflicts are
connected.
These overlapping conflicts play the role of the witness of
Section~\ref{sec:idea}, and they are what the compressor uses to
shorten the word.
The test also rejects two kinds of rare words;
Section~\ref{sec:ov-parity} says which.
The test gives every accepted word a label, made of its hash value and
its colour, which is one of three. Two accepted words of the same
length with the same label are never confusable.
\item[The compressor.] Every rejected word of length $\ell$ is mapped
injectively to a word of length $\ell-1$, in polynomial time in both
directions.
\item[The encoder.] The encoder applies the compressor until it reaches
an accepted word, and appends a short protected description of that
word's label and length.
\end{description}

In the existence proof the hashed words are the codewords, of length
$n$. Here the encoder may shorten the message and always appends the
protected description, so a hashed word has length $\ell<n$. A hash
value is a vector over $\mathbb F_3$ of length
\[
   \theta=\bigl\lceil(2t-1)\log_3\ell+A\log_3L\bigr\rceil,
\]
where the substring length $L$ is of order $\log\ell$ and $A$ is a
large constant. This takes about $(2t-1)\log_q\ell$ symbols of $\Sigma$
(plus a doubly logarithmic term) to represent, which is where the
redundancy $(2t-1)\log_qn$ of
Theorem~\ref{thm:deterministic} comes from.

Sections~\ref{sec:ov-parity} to~\ref{sec:ov-encoder} describe the
three parts in turn.

\subsection{The test and the colour}\label{sec:ov-parity}

Let $x$ be a word whose spectrum $v=R_L(x)$ has entries zero and one.
A \emph{rule} is a vector that can arise as the spectrum difference of
$2t$ separated edits; it is a sum of $2t$ local changes and has entries in
$\{-1,0,1\}$. Suppose $z$ is confusable with $x$, has the same length,
and has the same hash value. If the edits between them are $2t$ separated edits, then
$R_L(z)-v$ is a rule in the kernel of $H$, a \emph{kernel rule}. Few
words have an equal-hash partner of another kind, with fewer edits or
with edits that are not separated, and the test rejects those words.
We therefore want a colour that changes whenever a kernel rule is
applied.

\paragraph{The closure.}
We first collect kernel rules, starting from those that apply at $v$.
A rule $\rho$ \emph{applies} at a zero-one vector $u$ if $u+\rho$ is
again a zero-one vector. Start with the space $W=\{0\}$ over
$\mathbb F_3$. As long as some kernel rule outside $W$ applies at some
zero-one vector of $v+W$, adjoin it to $W$. The final space is the
\emph{closure} of $v$; it does not depend on the order of the
additions.

A zero-one vector of $v+W$ need not be the spectrum of a word, and it
need not be reached from $v$ by applying rules one after another. All
of them are allowed, so that the closure depends only on the set
$v+W$. This is what makes it the same for $x$ and its partners. If a
kernel rule $\rho$ applies at $v$, then $\rho$ lies in $W$, so $v+W$
and $(v+\rho)+W$ are the same set; symmetrically, $-\rho$ is a kernel
rule applying at $v+\rho$, so $v$ and $v+\rho$ have the same closure. Hence $x$ and each of its equal-hash partners $z$ above have
the same closure.

\paragraph{The colour.}
Suppose that from $W$ alone we can compute a vector $\alpha$ over
$\mathbb F_3$ whose inner product $\langle\alpha,\rho\rangle$ with
every rule $\rho$ in $W$ is not zero. Here
$\langle\alpha,u\rangle=\sum_g\alpha_gu_g$, summed over all
coordinates $g$. Give $x$ the colour $\langle\alpha,v\rangle$, an
element of $\mathbb F_3$. A partner $z$ has the same closure and hence
the same $\alpha$, and its spectrum is $v+\rho$ for a rule $\rho$ in
$W$, so its colour differs from that of $x$ by
$\langle\alpha,\rho\rangle$, which is not zero. These three colours
replace the two colours of the existence proof, and the colour of $x$
is computed from $x$ alone. We use three colours and not two to
simplify the construction: the colour is then computed in the field of
the hash. The price is a factor $3/2$ in the number of labels, which
adds at most a constant to the redundancy.

\begin{figure}[htbp]
\centering
\begin{tikzpicture}[x=0.8cm,y=0.62cm,
  lone/.style={draw,fill=white,minimum width=0.5cm,minimum height=0.36cm,inner sep=0pt},
  shared/.style={draw,fill=black!25,minimum width=0.5cm,minimum height=0.36cm,inner sep=0pt},
  rnode/.style={draw,circle,fill=white,minimum size=0.52cm,inner sep=0pt,font=\small},
  plone/.style={draw,fill=white,minimum size=0.40cm,inner sep=0pt,font=\footnotesize},
  pshared/.style={draw,fill=black!25,minimum size=0.40cm,inner sep=0pt,font=\footnotesize}]
  \begin{scope}
  \foreach \x in {1,...,7} {
    \draw[black!20] (\x,0.3) -- (\x,2.5);
    \node[below] at (\x,0.3) {\small \x};
  }
  \node[left] at (0.4,2) {$\rho_1$};
  \node[left] at (0.4,1) {$\rho_2$};
  \foreach \x in {1,2,3} \node[lone] at (\x,2) {};
  \node[shared] at (4,2) {};
  \node[shared] at (4,1) {};
  \foreach \x in {5,6,7} \node[lone] at (\x,1) {};
  \node[rnode] (a-r1) at (2.4,-2.6) {$\rho_1$};
  \node[rnode] (a-r2) at (5.6,-2.6) {$\rho_2$};
  \node[plone] (a-p1) at (1.0,-1.5) {$1$};
  \node[plone] (a-p2) at (1.0,-2.6) {$2$};
  \node[plone] (a-p3) at (1.0,-3.7) {$3$};
  \node[pshared] (a-p4) at (4.0,-2.6) {$4$};
  \node[plone] (a-p5) at (7.0,-1.5) {$5$};
  \node[plone] (a-p6) at (7.0,-2.6) {$6$};
  \node[plone] (a-p7) at (7.0,-3.7) {$7$};
  \foreach \p in {a-p1,a-p2,a-p3,a-p4} \draw (a-r1) -- (\p);
  \foreach \p in {a-p4,a-p5,a-p6,a-p7} \draw (a-r2) -- (\p);
  \node at (4,-4.85) {\small (a) a tree: $7=(2t-1)\cdot2+1$ patches};
  \end{scope}
  \begin{scope}[xshift=7.6cm]
  \foreach \x in {1,...,6} {
    \draw[black!20] (\x,0.3) -- (\x,2.5);
    \node[below] at (\x,0.3) {\small \x};
  }
  \node[left] at (0.4,2) {$\rho_1$};
  \node[left] at (0.4,1) {$\rho_2$};
  \foreach \x in {1,2} \node[lone] at (\x,2) {};
  \foreach \x in {3,4} \node[shared] at (\x,2) {};
  \foreach \x in {3,4} \node[shared] at (\x,1) {};
  \foreach \x in {5,6} \node[lone] at (\x,1) {};
  \node[rnode] (b-r1) at (2.2,-2.6) {$\rho_1$};
  \node[rnode] (b-r2) at (4.8,-2.6) {$\rho_2$};
  \node[plone] (b-p1) at (1.0,-1.7) {$1$};
  \node[plone] (b-p2) at (1.0,-3.5) {$2$};
  \node[pshared] (b-p3) at (3.5,-1.7) {$3$};
  \node[pshared] (b-p4) at (3.5,-3.5) {$4$};
  \node[plone] (b-p5) at (6.0,-1.7) {$5$};
  \node[plone] (b-p6) at (6.0,-3.5) {$6$};
  \foreach \p in {b-p1,b-p2,b-p3,b-p4} \draw (b-r1) -- (\p);
  \foreach \p in {b-p3,b-p4,b-p5,b-p6} \draw (b-r2) -- (\p);
  \node at (3.5,-4.85) {\small (b) one cycle: $6=(2t-1)\cdot2$ patches};
  \end{scope}
\end{tikzpicture}
\caption{Two rules for two edits, so $2t=4$. Top: the incidence layout,
where each row shows the four local changes of one rule and each column
is a patch. Bottom: the corresponding rule--patch graph, with rules as
circles and patches as squares. Grey marks patches shared by both
rules. In (a) the rules share only patch $4$ and the graph is a tree.
In (b) they share patches $3$ and $4$, closing a cycle and saving one
position.}
\label{fig:incidence}
\end{figure}
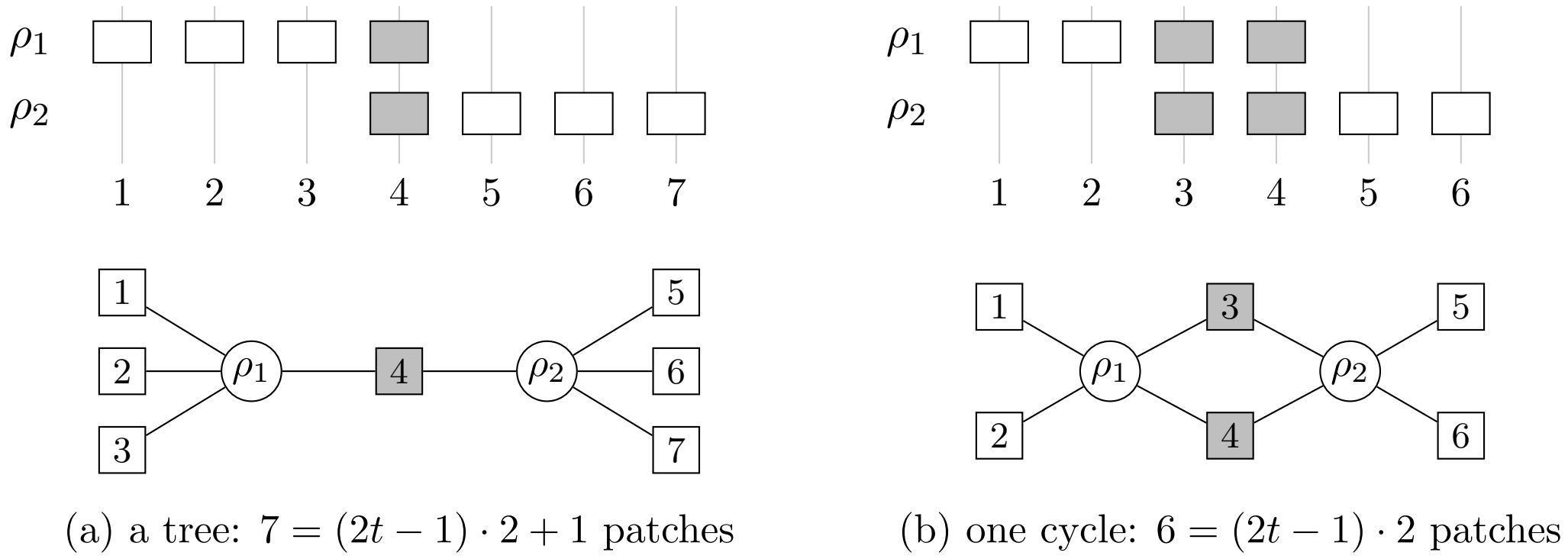

\paragraph{When the colour exists.}
The rules adjoined while building $W$, which we call the \emph{added rules},
are linearly independent, because each lies outside the span of the earlier
ones. Still, a linear combination of two or more added rules can happen to
be a rule as well. Such a rule is never adjoined because it already lies in
$W$, yet $\alpha$ must be nonzero on it too.
In particular, if $\rho_1$, $\rho_2$, $\rho_1+\rho_2$ and $\rho_1-\rho_2$
are all rules in $W$, then $\langle\alpha,\rho_1\rangle$ and
$\langle\alpha,\rho_2\rangle$ are each $1$ or $-1$, so their sum or their
difference is zero, and no such $\alpha$ exists. This obstruction is a
linear dependence among rules in $W$, and a dependence forces local
changes to overlap, as in Section~\ref{sec:idea}. The test therefore
records the overlaps of the added rules. To each
local change of an added rule, the test assigns an interval of positions
of $x$ (as explained below, even when the rule does not apply at $v$
itself). Merge intersecting intervals into \emph{patches}.
The \emph{rule--patch graph} has one vertex for each added rule and
one for each patch, and joins a rule to a patch once for every local
change of the rule in that patch. Every rule has degree $2t$.
Figure~\ref{fig:incidence} shows two examples.

If the rule--patch graph is a forest, the obstruction cannot occur.
Consider a combination of two or more added rules and the forest formed
by those rules and their patches. Building any tree of this forest one
rule at a time, the first rule has $2t$ degree-one patches, and each
further rule shares one patch with the earlier ones, removing at most
one degree-one patch while adding $2t-1$ new ones; so the combination
leaves at least $4t-2$ patches in which a single local change is
uncancelled (Lemma~\ref{d:forest-intersection}; six of the seven
patches in Figure~\ref{fig:incidence}(a)).
Distinct patches occupy disjoint coordinates of the spectrum (as
explained below), and each local change of a rule in $W$ lies in one
patch (Lemma~\ref{d:patch-support}), so such a combination is not a
rule, since a rule has only $2t<4t-2$ local changes. So the only rules in $W$ are the added rules
and their negatives. Because the added rules are linearly independent,
there is an $\alpha$ whose inner product with each added rule is $1$
or $-1$; its inner product with the negative of the rule is then the
opposite value (Section~\ref{sec:d-alpha}). It is not unique, and $x$
and its partners must use the same one. We therefore fix the choices.
The inner product is $1$ with whichever of each pair $\{\rho,-\rho\}$
of rules in $W$ comes first in a fixed order. These linear equations for
$\alpha$ are solved by Gaussian elimination with a fixed order of the
coordinates and the value zero for every free variable. The resulting
$\alpha$ depends only on $W$.

\paragraph{Which letters a local change uses.}
To build the rule--patch graph, the test must decide which
local changes share a patch, and it does so by comparing the intervals
of positions of $x$ assigned to them. For a change made to $x$ itself,
the interval consists of the positions of the window around the edit
that the change affects. A later rule, however, applies at a vector in
$v+W$ formed by combining $v$ with earlier rules, so its local changes
may use letters inserted, or skip letters removed, by those earlier
rules. Because $v+W$ holds many such combinations at once (and its
vectors need not be spectra of words), the test overlays the letters
of $x$ with the insertions and skips of earlier rules in a second
graph, the \emph{letter graph}, and reads each local change's interval
from a path in it. For this, a word read in the letter graph has to be
tied to a place in $x$, and that needs a condition stronger than the
one of Section~\ref{sec:idea}. A reading may now skip a few positions
of $x$, and the condition is that two readings of the same long word
use the same position of $x$ for at least one of its letters. A word
that satisfies this condition is called \emph{strong}. In a strong
word, any two local changes that affect the same length-$L$ substring
share a position of $x$ and therefore lie in the same patch, so
distinct patches act on disjoint coordinates of the spectrum.
Section~\ref{sec:d-provenance} gives this construction.

\paragraph{The test.}
The test first rejects two rare kinds of words: words that are not
strong, and \emph{exceptional} words, which have an equal-hash partner of the
same length reached by fewer than $2t$ edits or by edits that are not
separated. For every other word it builds the closure one rule at a time,
stopping when the closure is complete or at the \emph{first event}:
the first added rule that closes a cycle in the
rule--patch graph, or that creates a connected component with more
than $R$ rules, where
\[
   R\asymp\frac{\log \ell}{\log\log \ell}.
\]
A word with a first event is rejected. Before a first event, distinct
components use disjoint patches and therefore act on disjoint
coordinates of the spectrum, so the test can check whether a rule
applies one component at a time; a component
of at most $R$ rules contributes at most $2^R=\ell^{o(1)}$ zero-one
vectors, which keeps the running time polynomial. If no event occurs, the
rule--patch graph
is a forest when the closure is complete, and the word is accepted
with the label formed by its hash value and its colour. The accepted
words of length $\ell$ that share a label thus form a code correcting
$t$ edits.
Sections~\ref{sec:d-closure} and~\ref{sec:d-parity} prove these
statements.

\subsection{Why a rejected word can be compressed}\label{sec:ov-count}

A first event gives a \emph{witness} inside the rejected word: the new
rule together with the components it touches, which it joins into one.
It consists of $d=O_t(R)$ kernel rules whose rule--patch graph is
connected. They are linearly independent, the new rule included,
because the
test adds only rules outside the span of the earlier ones. Unlike the
witness described in Section~\ref{sec:idea}, this witness is never a
linear dependence: it is a cycle of overlaps, which a dependence would
need, or a large component. A cycle of overlaps need not create a linear
dependence among rules in $W$, so the test may reject a word whose closure
could still be coloured; it rejects it anyway because the cycle or large
component already supplies the overlaps that let the compressor shorten
the word. Order
the rules so that each one after the first shares a patch with an
earlier rule. The first rule contributes $2t$ patches and each later
rule at most $2t-1$, so the number $c$ of patches is at most
$2t+(d-1)(2t-1)=(2t-1)d+1$. Exactly,
\[
   c=(2t-1)d+1-g,
\]
where $g$ is the number of independent cycles of the witness's
rule--patch graph. Either the event closed a cycle and $g\ge1$, or
this graph is a tree with $d>R$.
Section~\ref{sec:d-witness} proves this count.

In the main case, the compressor uses the witness in two steps. It
writes a description of the witness. Then it replaces some letters of
$x$ by shorter indices, one for each rule of the witness.
Section~\ref{sec:ov-compress} gives these indices, shows how the
inverse reads them, and treats the other cases. The word gets shorter
if the
second step saves more symbols than the first one spends.

The description gives one position of $x$ for each patch, at a cost of
$c\log_q\ell$ symbols. It also gives, for each local change, its offset
from that position and its \emph{shape}: the lengths of the substrings
around the edit, the removed and inserted words, and the places and
symbols of the letters inserted by earlier rules. Each patch has width
$O_t(dL)$, so this costs a further $O_{t,b,q}(d\log_q(dL))$ symbols. The second step saves about
$\log_qP$ symbols for each of the $d$ rules, where $P=3^\theta$ is the
number of hash values, so that
$\log_qP\approx(2t-1)\log_q\ell+A\log_qL$. By the count of patches above,
the word gets shorter by about
\begin{equation}
  d\log_qP-c\log_q\ell-O_{t,b,q}\bigl(d\log_q(dL)\bigr)
  = Ad\log_qL+(g-1)\log_q\ell-O_{t,b,q}\bigl(d\log_q(dL)\bigr)
  \label{eq:ov-saving}
\end{equation}
symbols. Since $d=O_t(R)$ and $L\asymp\log\ell$, we have
$\log_q(dL)=O(\log_q L)$, so if $g\ge1$ this is positive once $A$ is
large. If $g=0$, then $d>R\asymp\log\ell/\log\log\ell$, and
$Ad\log_qL$ exceeds $\log_q\ell$ as well.

Figure~\ref{fig:incidence} shows both cases for two rules and $2t=4$,
where each rule saves about $3\log_q\ell+A\log_qL$. In~(b) the six
patches cost $6\log_q\ell$ and the two rules save $6\log_q\ell+2A\log_qL$:
the positions are paid for, and $2A\log_qL$ remains to pay for the
shapes. The tree in~(a) needs a seventh position, which costs another
$\log_q\ell$, and the $2A\log_qL$ of two rules do not cover it. In a tree
with more than $R$ rules, the terms $A\log_qL$ of the rules add up to
more than $\log_q\ell$ and do cover it. This is why a small tree is not a
first event.

This is the union bound of the existence proof read as a compression.
There the number of witnesses, about $\ell^c$, times the probability
$P^{-d}$ that the $d$ rules of a witness lie in the kernel is less than
one. Here the
$c\log_q\ell$ symbols spent are fewer than the $d\log_qP$ symbols saved.
The union bound shows that the words with a witness are few, and a set
that holds at most a fraction $1/q$ of the words can be mapped
injectively to words one symbol shorter. The estimate above says more:
it finds the saving inside each such word, in its own witness.
Section~\ref{sec:ov-compress} turns this into a map that can be
computed.

\subsection{Turning the count into a compressor}\label{sec:ov-compress}

The estimate~\eqref{eq:ov-saving} shows that the indices can save more
symbols than the description of a witness costs. It is not yet a
compressor: we need the indices themselves, and an explicit map that
shortens every rejected word, in polynomial time in both directions.
Three devices provide them: peeling, a balanced hash, and ranks in small
sets.

\paragraph{Peeling.}
The saving of one rule comes from the fact that it lies in the kernel.
A local change
is itself a vector, the difference that it makes to the substring
counts, and we call its image under $H$ its hash value. The map $H$ is
linear and a rule is the sum of its $2t$ local changes, so the hash
values of the local changes of a kernel rule sum to zero. Any $2t-1$
of them therefore determine the hash value of the last one.

Suppose that some local change of the witness is alone in its patch.
Take the first such one in a fixed order, and call it the \emph{pivot}
of its rule. The description of the witness gives the shape of the
pivot but not its letters of $x$, and the other $2t-1$ local changes
of its rule give its hash value, as we have just seen. Many local
changes have that shape and that hash value; they differ in their
letters. The compressor deletes the letters of $x$ in the pivot, which
no other local change uses, and writes instead the number of the pivot
in the list of these local changes, as the index of the rule. Since
such a list holds about one in $P$ of the local changes of that shape
on average, the index is about $\log_qP$ symbols shorter than the
letters. This is the saving of the rule.

Now remove this rule from the rule--patch graph and repeat; a local
change of another rule may have become alone in its patch. The inverse
restores the rules in the reverse order; Figure~\ref{fig:peeling} in
Section~\ref{sec:c-peeling} follows this for the two rules of
Figure~\ref{fig:incidence}(b).
If all $d$ rules are peeled, the compressed form of $x$ consists of the
description, the letters of $x$ outside the pivots, and one index for
each rule, and the total saving is~\eqref{eq:ov-saving}. The case
where peeling stops earlier is treated below.

\paragraph{A balanced hash.}
The index is short only if few local changes of the same shape share a
hash value. To state this, group the possible local changes into
\emph{families}, one for each shape. The members of a family differ
only in their letters of $x$, which occupy $O(L)$ positions. There are
polynomially many families, each with polynomially many members. We
choose $H$ to be \emph{balanced}: in every family with $M$ members, at
most $2M/P$ members have any given hash value, provided $M$ exceeds a
fixed power of $\ell$. Call a family with that many members \emph{large},
and the others \emph{small}. The method of conditional
expectations~\cite[Chapter~16]{AlonSpencer} finds such a map, fixing
the entries of $H$ one at a time
(Sections~\ref{sec:c-balance} and~\ref{sec:c-hash}).

A small family gets no guarantee from the balance, and needs none. The
index of a local change in a small family costs only $O(\log \ell)$
symbols, and the local change contains about $L$ letters of $x$, where
$L$ is a larger multiple of $\log_q\ell$. So a word whose witness
contains a local change from a small family can be compressed without
peeling, by writing that local change as this index. Otherwise every
family in the witness is large, and the indices written in peeling
are short.

\paragraph{Ranks for the rare cases.}
Peeling may stop before every rule is removed. This happens when no
remaining rule has a local change alone in its patch, so that every
remaining patch contains at least two local changes. Call the
remaining rules the \emph{core}. A core with $r$
rules has $2tr$ local changes and hence at most $tr$ patches. With
that few patches the rule--patch graph has many independent cycles. A
witness has only a bounded number of them, so $r$ is bounded by a
constant (Section~\ref{sec:c-core}).

Words with a core are rare. A core has at most $\ell^{tr}$ placements,
one position for each patch, and for a random $H$ its $r$ linearly
independent rules all lie in the kernel with probability
$P^{-r}\approx \ell^{-(2t-1)r}$, which is much smaller than $\ell^{-tr}$.
The words rejected before any first event are rare as well: the
exceptional words, and the words that are not strong. The same
conditional expectations choose $H$ so that it is balanced and, at the
same time, all these words are a small fraction of the words of
length $\ell$.

A word in a small set can be written as its rank in the set, which is
shorter than the word. Here we cannot count the rejected words with a
given prefix directly, so instead we count pairs of a word and a reason
for rejecting it. Those prefix counts can be computed in polynomial
time, and assigning each word the total count of all earlier words
gives a variant of the rank; its values are distinct on the rejected
words, and they are shorter than the word whenever the overall total
is small (Section~\ref{sec:c-rank}).

In summary, every rejected word falls into at least one of three
cases: it is one of the rare words, those rejected before any first
event and those whose witness has a core; its witness contains a local
change from a small family; or peeling removes every rule. The
compressor applies the first case that occurs, in this order, and
records which one it used. The first case uses the variant of the
rank, the second uses the index in a small family, and the third uses
the indices written in peeling.
This maps every rejected word of length $\ell$ injectively to a word of
length $\ell-1$.
Section~\ref{sec:d-compression} proves the balance, counting and
savings bounds.

\subsection{From shrinking to an encoder}\label{sec:ov-encoder}

Three problems remain. The output of the compressor may itself be
rejected. The label of the accepted word has to be sent with it, and
the edits may fall on the label as well. The length of that word has
to be sent too, because labels separate only words of the same length,
and a length costs about $\log_qn$ symbols.

For the first problem, start with the message. While the current word
is rejected, replace it by its compressed form, which is one symbol
shorter. All sufficiently short words are accepted, so this
\emph{repair loop} ends at an accepted word. To go back, the decoder
undoes compressions until
the word has the length of the message.
Elishco, Gabrys, Yaakobi and M\'edard~\cite{RepeatFree} use a similar
loop to eliminate repeated windows. Here, a repeated long substring is
one of several reasons the test can reject a word.

For the other two, the transmitted word has the length $n$ of the
code and consists of some padding, the accepted word, an
\emph{inner tag} and
an \emph{outer tag}, in this order (Figure~\ref{fig:wrapped-word} in
Section~\ref{sec:d-encoding}). A tag is a word of a short code
that itself corrects $t$ edits. The inner tag carries the label and
the length. The length adds nothing to the redundancy, because the
loop pays for it: if the loop removes $\Delta$ symbols, the accepted
word is $\Delta$ symbols shorter than the message, and
once the order of magnitude of $\Delta$ is known, the length takes at
most $\Delta$ symbols. The outer tag carries that order of magnitude,
the \emph{bin} of the length. There are only about $\log_qn$ bins, so
the outer tag has $O_{t,b,q}(\log\log n)$ symbols. The padding fills
what is left of the $n$ symbols.

Two distinct transmitted words are never confusable: they differ in
the outer tags, in the inner tags, or in accepted words of the same
length and label (Section~\ref{sec:d-separation}). The decoder does not
parse the received word, whose boundaries the edits may have moved. It
lists the words of length $n$ within $t$ edits of it. There are
$O_{t,b,q}(n^t)$ of them, because an edit is determined by its
position, its removed length and its inserted word. The decoder tests
each for being a transmitted word, and exactly one passes. The
redundancy is the length of the two tags when no compression occurs
(the extra symbols for the length are paid for by the loop). At each
length up to $n$, there are $O_{t,b,q}(n^{2t-1}(\log n)^A)$ labels,
which gives
\[
  (2t-1)\log_q n+O_{t,b,q}(\log_q\log_q n+1).
\]
Section~\ref{sec:d-encoding} gives the details.

\subsection{Organization of the proof}\label{sec:roadmap}

Section~\ref{sec:borrowed} recalls spectra, bubbles and rules; a bubble
is one local change of a rule. The construction then occupies six
sections, which write $s=2t$.
\begin{description}
\item[Section~\ref{sec:d-closure}: the closure.]
It defines the closure of a zero-one vector and proves that a word and
its equal-hash partners share it (Lemma~\ref{d:closure-invariance}).
\item[Section~\ref{sec:d-parity}: the test and the colour.]
Every bubble of an added rule lies in a patch, and the test stops at
the first event of the rule--patch graph. When that graph is a forest,
the only rules in the closure are the added rules and their negatives
(Lemma~\ref{d:forest-intersection}). This gives the colour
(Definition~\ref{d:canonical-alpha}). The accepted words have at most
$3P$ labels, and each label class corrects $t$ edits
(Proposition~\ref{d:proper-parity}). The section takes two facts from
the next one, and states the second as Lemma~\ref{d:patch-support}.
\item[Section~\ref{sec:d-provenance}: the letter graph.]
These are the two facts. The section builds the letter graph and gives
every bubble of an added rule its interval of positions
(Proposition~\ref{d:selected-replay}). It then proves
Lemma~\ref{d:patch-support}: distinct patches involve disjoint sets of
coordinates of the spectrum.
\item[Section~\ref{sec:d-witness}: the witness.]
A first event gives a connected witness with $d\le8sR+1$ rules,
$g\le10s$ independent cycles and $c=(s-1)d+1-g$ patches, where $g\ge1$
or $d>R$ (Proposition~\ref{d:first-event}). It has a short description
apart from one position for each patch (Proposition~\ref{d:grammar}).
\item[Section~\ref{sec:d-compression}: compression.]
Conditional expectations choose a hash that is balanced on all families
and makes the remaining rejected words rare
(Lemmas~\ref{d:balance} and~\ref{d:combined-CE}). A rejected word is
then shortened through a small family (Lemma~\ref{d:small-family}), by
peeling (Lemma~\ref{d:peeling}), or, if it is one of the rare words,
by a variant of its rank among them
(Sections~\ref{sec:c-rank} to~\ref{sec:c-exceptions}).
Lemma~\ref{d:parameters} fixes all parameters, and
Proposition~\ref{d:compressor} gives the compressor
$\operatorname{Comp}_\ell$, an injection from the rejected words of
length $\ell$ to $\Sigma^{\ell-1}$.
\item[Section~\ref{sec:d-encoding}: encoding and decoding.]
The repair loop ends at an accepted word and is reversible
(Lemma~\ref{d:repair}). Two tag codes protect its label and length
(Propositions~\ref{d:wrapper} and~\ref{d:wrapper-decoding}), which
proves Theorem~\ref{thm:deterministic}.
\end{description}
\label{d:overview-end}

\section{Substring spectra and local changes}\label{sec:borrowed}

The argument of Section~\ref{sec:idea} works with differences of
substring counts and describes each by its local changes, one at each
edit. This section makes the local changes precise. Throughout the
proof, fix $t\ge2$ and $b\ge1$. An \emph{edit} now means a
$b$-substring edit, which for $b=1$ is an ordinary insertion, deletion
or substitution, and two words are confusable when some word can be
obtained from each by at most $t$ edits. We first
restrict to a family containing a constant fraction of all words, on
which the substring counts determine the word. We then show that when one
word is transformed into another of the same length by exactly $2t$ edits,
far apart from one another and from the ends, the spectrum difference is a
sum of $2t$ small local changes, one for each edit, which do not interact.

Confusable pairs that fail these conditions, with fewer edits or with
edits too close to one another or to an end, are treated separately.
The construction rejects a word that has the same hash as such a
partner (Proposition~\ref{d:proper-parity}) and compresses it in
Section~\ref{sec:d-compression}. Every remaining confusable pair with
the same hash then has a spectrum difference of this form.

The definitions and lemmas of
Sections~\ref{sec:spectra}--\ref{sec:records} are those
of~\cite[Section~2]{EnGadExistence}, stated for the range of parameters
that the construction uses. We include their proofs to keep the paper
self-contained. Section~\ref{sec:prime-field} adds two facts about
spectra and linear maps over the field of three elements.

\subsection{Substring spectra}\label{sec:spectra}

We first restrict to words whose sufficiently long substrings are all
distinct. Each such substring then occurs at most once, so it determines
its position in the word. We use this in two ways: the substring counts
determine the word, and a local change that overlaps one already placed
can be located from their shared letters, which is how overlaps save
positions in Section~\ref{sec:idea}. Fix the word length $\ell$ and an integer
$K\ge2\lceil\log_q\ell\rceil+2$. Lemma~\ref{d:parameters} will choose $K$; the statements of this
section hold for every $K$ in this range.
For a positive integer $j$, a word is \emph{$j$-unique} if its substrings
of length $j$ are pairwise distinct. Write $\cW_{\ell,K}$ for the set of
$K$-unique words over $\Sigma$ of length $\ell$. This restriction retains a
constant fraction of all words, by the following elementary union bound
(see, for example, \cite[Sec.~III]{RepeatFree}).

\begin{lemma}[Most words are $K$-unique]
\label{lem:family}
For every $K\ge2\lceil\log_q\ell\rceil+2$,
\[
   |\cW_{\ell,K}|\ \ge\ \Bigl(1-\binom{\ell}{2}q^{-K}\Bigr)q^\ell
   \ \ge\ \tfrac78\,q^\ell\ \ge\ q^\ell/2.
\]
\end{lemma}

\begin{proof}
Two length-$K$ substrings at distinct prescribed positions agree with
probability $q^{-K}$ in a uniformly random word. If their displacement
is $h<K$, equality leaves $h$ free letters among their $K+h$ positions,
giving $q^h/q^{K+h}=q^{-K}$; disjoint substrings give the same probability.
A union bound over pairs of positions proves the first inequality, and
$\binom{\ell}{2}q^{-K}\le1/(2q^2)\le1/8$ proves the rest.
\end{proof}

Fix an integer $L>K$. A word of length
$L$ is an \emph{$L$-gram}, or simply a \emph{gram}. For a word $y$ let
$R_L(y)\in\mathbb Z^{\Sigma^L}$ be its \emph{spectrum}, whose
coordinate at an $L$-gram $g$ is the number of occurrences of $g$ in $y$
as a substring. Such counts are standard in string
matching~\cite{Ukkonen} and in coding for DNA storage, where they are
called profile vectors~\cite{KiahPuleoMilenkovic}.

Two $L$-grams that start at consecutive positions of a word overlap in
$L-1$ letters. We record these
overlaps in the de Bruijn graph: its vertices are the words of length
$m=L-1$. Each $L$-gram $a_1\cdots a_L$ labels a directed edge from its prefix
$a_1\cdots a_{L-1}$ to its suffix $a_2\cdots a_L$. A \emph{walk} in
this graph spells a word, and a word of length $h\ge L$ spells a walk
of $h-L+1$ edges. Since $K\le m$, every $K$-unique word is
$m$-unique: two equal substrings of length $m$ at different
positions would begin with equal substrings of length $K$. For such a
word, the next lemma shows that the $L$-grams counted by its spectrum,
viewed as edges, form a simple path in this graph. A simple path can be
followed in only one way, so the spectrum determines the word.
That the spectrum determines an $m$-unique word is due to
Ukkonen~\cite[Theorem~2.2(iii)]{Ukkonen}.
We include the short proof because later sections use the path itself.

\begin{lemma}[The spectrum is a simple path, and determines the word]
\label{lem:path}
Let $y$ be an $m$-unique word of length $\ell\ge L$. Then $R_L(y)$ is
a \emph{zero-one vector} (all its entries are zero or one), and the
edges it carries
form a simple directed path
\[
   y_1\cdots y_{L-1}\ \to\ y_2\cdots y_{L}\ \to\ \cdots\ \to\
    y_{\ell-L+2}\cdots y_\ell
\]
in the de Bruijn graph, with pairwise distinct vertices. Moreover, if
$z\in\Sigma^\ell$ satisfies $R_L(z)=R_L(y)$, then $z=y$.
\end{lemma}

\begin{proof}
The vertices listed are the substrings of $y$ of length $m$, pairwise
distinct by $m$-uniqueness, so the walk that $y$ spells is a simple
path, and each of its edges is carried once, which makes $R_L(y)$
a zero-one vector. Along a simple path the initial vertex is the unique vertex of
indegree zero, the terminal vertex is the unique vertex of outdegree
zero, and every other vertex has indegree and outdegree one. A word $z$
of length $\ell$ with $R_L(z)=R_L(y)$ spells a walk of $\ell-L+1$ edges using
exactly the edges of that path, each once. It uses the edge leaving the
indegree-zero vertex, and it can be at that vertex only at its start,
since no edge of the path enters it; so the walk begins there. At most one
edge of the path leaves each vertex, so every step of the walk is forced,
and the walk follows the path edge by edge. Hence $z$ spells the same path
and $z=y$.
\end{proof}

\subsection{Shared source letters}

From here on we require
\begin{equation}
   L\ge3(K+b+1)
\label{eq:lengths}
\end{equation}
and take $\ell$ sufficiently large that $K>b$ and $\ell\ge L$. Positions in a
word start at zero, $z[i:j)$ denotes the
substring at positions $i,\ldots,j-1$, and an occurrence of a
fixed-length substring is called a \emph{window}.

We need three facts about words obtained by one edit from a
\emph{source} word $x\in\cW_{\ell,K}$: their spectra are still simple paths, the old and new
paths of an edit's local change meet only at their ends
(Lemma~\ref{lem:local-bubble}), and the local changes of edits far
apart are disjoint (Lemma~\ref{lem:coverage}).
With this lower bound on $L$, all three follow from the next lemma: equal windows of length $m$ in such words come from the
same letters of $x$.

\begin{lemma}[Shared source letters]\label{lem:rigidity}
Let $x\in\cW_{\ell,K}$, and fix words $y,z$ obtained from $x$ by at most
one edit each. Call the letters of a replacement word \emph{new} and
every other letter \emph{original}; an original letter keeps its
position in $x$, its \emph{source position}. If a length-$m$ window of
$y$ and one of $z$ spell the same word, then at some $K$ consecutive
offsets both windows hold original letters with the same source
positions. Consequently every word within one edit of $x$ is
$m$-unique.
\end{lemma}

\begin{proof}
Compare the windows at equal offsets. Discard offsets occupied by a new
letter on either side, and split the remaining offsets at gaps in the
source positions. Each edit contributes at most one discarded interval,
or one split if its replacement is empty. The two edits, one in each
word, therefore cut the offsets in at most two places: at most $2b$
offsets are discarded and at most three intervals remain. Within each
interval both sequences of source positions are consecutive. Since $m-2b\ge3K$, one
interval contains $K$ consecutive offsets. Their equal letters give two
equal length-$K$ substrings of $x$, whose source positions agree by
$K$-uniqueness.

If equal windows in the same word started at different positions, this
argument would find, at some offset, the same original letter of $x$ in
both windows. That letter would then occur at two positions of the
word, whereas an edit never duplicates an original letter. Thus the
word is $m$-unique.
\end{proof}

\subsection{One edit gives one bubble}

An edit changes the walk of a word only along a short stretch, where the
edited word takes a different route between the same two vertices; such
a pair of routes is a \emph{bubble}. In the de Bruijn graph, a bubble
consists of two simple directed paths with the same endpoints and no
other common vertex. Replacing
one path by the other removes the first path's grams and introduces the
second path's grams. We orient a bubble by calling these its
\emph{negative} and \emph{positive} paths, respectively.

For example, deleting one zero from $110010$ gives $11010$. With
length-$4$ grams the two paths are
\[
\begin{aligned}
   \text{before deletion:}\quad &110\ \to\ 100\ \to\ 001\ \to\ 010,\\
   \text{after deletion:}\quad &110\ \to\ 101\ \to\ 010.
\end{aligned}
\]
The spectrum difference has entry $-1$ on $1100,1001,0010$, entry
$+1$ on $1101,1010$, and zero elsewhere. The signs identify the two
paths; reversing the edit reverses the signs.

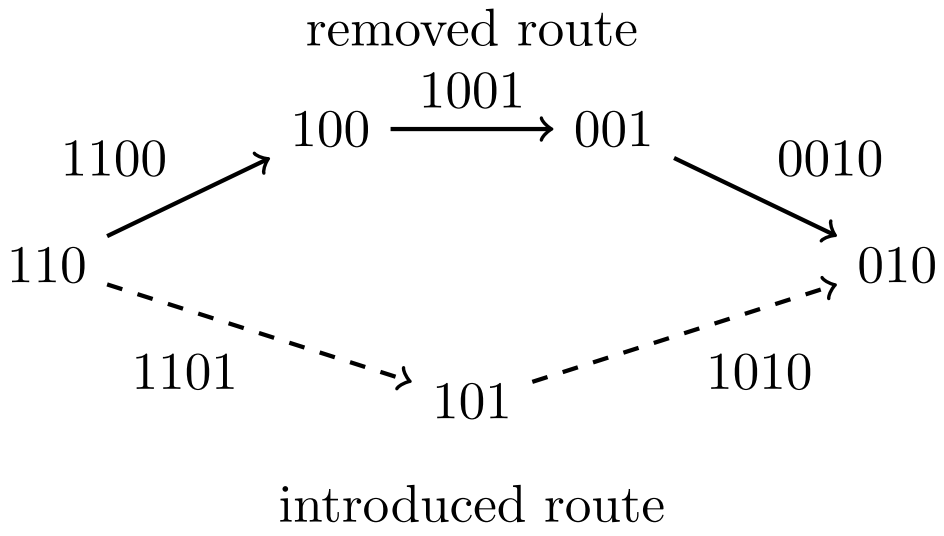
\begin{figure}[htbp]
\centering
\begin{tikzpicture}[x=1.25cm,y=0.9cm,every node/.style={font=\small}]
  \node (s) at (0,0) {$110$};
  \node (a) at (1.5,1.0) {$100$};
  \node (b) at (3.0,1.0) {$001$};
  \node (t) at (4.5,0) {$010$};
  \node (c) at (2.25,-1.0) {$101$};
  \draw[->,thick] (s) -- node[above left] {$1100$} (a);
  \draw[->,thick] (a) -- node[above] {$1001$} (b);
  \draw[->,thick] (b) -- node[above right] {$0010$} (t);
  \draw[->,thick,dashed] (s) -- node[below left] {$1101$} (c);
  \draw[->,thick,dashed] (c) -- node[below right] {$1010$} (t);
  \node at (2.25,1.75) {removed route};
  \node at (2.25,-1.75) {introduced route};
\end{tikzpicture}
\caption{A bubble for one deletion. Deleting one zero from $110010$ to
obtain $11010$ replaces the solid route by the dashed route. The two
routes meet only at their endpoints.}
\label{fig:bubble}
\end{figure}

The next lemma handles every edit in the same way: the longest common
prefix and suffix of the words before and after the edit locate the
endpoints of its bubble.

\begin{lemma}[Local bubble]\label{lem:local-bubble}
Let $x$ be $K$-unique and apply one edit, with at least
$2(L+b)$ source letters on either side of the removed substring, or of
the insertion point if nothing is removed. Its spectrum difference is
$R_L(AVB)-R_L(AUB)$ for words $AUB$ and $AVB$ with
\begin{equation}
   U\ne V,\qquad
   |U|,|V|\le b,\qquad m-K-b\le |A|,|B|\le m.
\label{eq:bubble}
\end{equation}
Here $AUB$ is a substring of $x$ and $AVB$ the corresponding substring of
the edited word, the \emph{local words} of the edit; $U$ is the removed
substring, $V$ its replacement, and $A$ and $B$ are the \emph{flanks}.
The local words share their first
and last $m$ letters, and their de Bruijn paths
are simple and meet only at these endpoints. Each local word has length
between $L$ and $2m+b$.
\end{lemma}

\begin{proof}
Write $y$ for the edited word, $p$ for the edit position, $u=|U|$,
$v=|V|$ and $\delta=v-u$. Let $\pi,\sigma$ be the lengths of the
longest common prefix and suffix of $x,y$. Put $c=|x|-\sigma$ and
$c'=|y|-\sigma=c+\delta$. The common prefix and suffix may overlap.

\emph{Locating the paths.}
The unchanged exterior gives $\pi\ge p$ and $\sigma\ge |x|-p-u$.
Moreover,
\[
   \pi-p<K+b,\qquad \sigma-(|x|-p-u)<K+b.
\]
For $\delta=0$ these inequalities follow from $U\ne V$. For
$\delta\ne0$, a common prefix extending $K$ letters beyond
$p+\max\{u,v\}$ would compare equal length-$K$ substrings of $x$
at positions differing by $\delta$, contradicting uniqueness. Reversing
the words gives the suffix inequality.

Set $a=\pi-m$ and take the substrings
\[
   x[a:c+m),\qquad y[a:c'+m).
\]
The boundary margins make them well defined. They contain the
whole edit and are words $AUB$ and $AVB$ as in~\eqref{eq:bubble}, with
flank lengths
\[
   |A|=m-(\pi-p),\qquad
   |B|=m-\bigl(\sigma-(|x|-p-u)\bigr).
\]
They share their first and last $m$ letters. Their upper length bound follows from $|A|,|B|\le m$ and
$|U|,|V|\le b$. Their lower bound follows from
$2(m-K-b)\ge m+1=L$, using $m\ge3K+3b+2$. Since their exterior walks
are unchanged, the full spectrum difference is $R_L(AVB)-R_L(AUB)$.

\emph{Excluding other common vertices.}
Both paths are simple by Lemma~\ref{lem:rigidity}. Consider equal
length-$m$ windows at global starts $i$ in $x$ and $j$ in $y$, with
$a\le i\le c$ and $a\le j\le c'$. Lemma~\ref{lem:rigidity} supplies an
original letter with the same source position at equal offsets in both
windows. If that letter precedes the
edit, then $j=i$ and $i<p\le\pi$. If $i>a=\pi-m$, the windows
include the distinct letters $x_\pi,y_\pi$. Thus this case gives only
$i=j=a$, the initial vertex. If that letter follows the edit,
then $j=i+\delta$ and the windows reach a source position at least
$p+u\ge c$. If $i<c$, they include $x_{c-1},y_{c'-1}$, which differ
by maximality of the common suffix. This case gives only $i=c,j=c'$,
the terminal vertex. The endpoints are distinct because the paths are
simple and nonempty.
\end{proof}

To count conflicts without fixing a source word, we collect every
possible local change of one edit, and every sum of $2t$
vertex-disjoint ones, in a catalogue that depends only on the
parameters.

\begin{definition}[Bubbles and the catalogue]\label{def:catalogue}
Take all pairs of words $AUB$, $AVB$ as in~\eqref{eq:bubble} that share
their first and last $m$ letters,
of lengths between $L$ and $2m+b$, whose paths are simple and
meet only at their endpoints. Either orientation is a \emph{bubble}.
Its \emph{vector} has entry $-1$ on each edge of the negative path,
$+1$ on each edge of the positive path, and zero elsewhere. It is a
spectrum difference: the spectrum of the word on the positive path
minus that of the word on the negative path.
A gram on the negative path is a \emph{negative gram}.

A \emph{rule} is the sum of $2t$ oriented bubbles with pairwise disjoint
vertex sets. The \emph{catalogue} $\cK_0$
is the set of all rules.
\end{definition}

The \emph{support} of a vector $p$ is
$\supp(p)=\{g:p_g\ne0\}$. We view its grams as edges of the de Bruijn
graph, ignoring their directions when discussing connectivity.
Each bubble has connected support; the bubbles of a rule share no
vertex, so they are exactly the $2t$ connected components of its
support. The signs then distinguish their negative and positive paths.
Thus the vector determines its bubbles. Every rule is nonzero with
entries in $\{-1,0,1\}$.

\subsection{Records of separated edits}\label{sec:records}

Two confusable words are joined by a short sequence of edits
(Lemma~\ref{lem:confuse} below). To locate these edits and later count
them, we describe a transformation of a source word into a
\emph{target} word by a \emph{record}: a list of edits applied one
after another, the first to the source and each later one to the word
produced by the edits before it. Its $i$th edit removes the $u_i\le b$
letters starting at position $p_i$ of the word it is applied to and
inserts in their place a word $V_i$ of length at most $b$, different
from the removed letters. A record is \emph{valid} if each edit fits the
word it is applied to;
together with the source, a valid record determines every intermediate
word and the target.

\begin{lemma}[Confusability gives a short record]\label{lem:confuse}
If two distinct words are confusable, a record of at most $2t$ edits
transforms one into the other.
\end{lemma}

\begin{proof}
Let $u$ be obtained from each word by at most $t$ edits. Apply the edits
from the first word to $u$, then the reverses of the edits from the
second word to $u$, in reverse order; the reverse of an edit is an edit.
\end{proof}

Edits far from one another and from the ends change the spectrum by
disjoint bubbles; we make `far' precise. Put $D_0=8(L+tb)$. A record is
\emph{separated} if its positions
satisfy
\[
   D_0\le p_i\le \ell-D_0,\qquad |p_i-p_j|\ge D_0\quad(i\ne j).
\]
Separation is only a condition used in the proof; the channel itself
allows overlapping edits. The construction rejects the words that
have an equal-hash partner reached by fewer than $2t$ edits or by
edits that are not separated.

\begin{lemma}[Coverage of separated conflicts]\label{lem:coverage}
Let $x$ be $K$-unique, and let a separated record of exactly $2t$ edits
transform $x$ into a target $z$ of the same length. Then
$R_L(z)-R_L(x)\in\cK_0$.
\end{lemma}

\begin{proof}
We show by induction that each edit acts on letters of $x$ that no
earlier edit has touched. Mark the block written by each earlier edit,
or its insertion point if it wrote nothing. Each mark has length at
most $b$, and earlier edits shift it by at most $2tb$ positions, so by
separation the next edit avoids every mark: it acts on an unchanged
substring of $x$, or an unchanged insertion point, at a source position
$a_i$ with $|a_i-p_i|\le2tb$. Hence $|a_i-a_j|\ge D_0-4tb$ for distinct
edits.

Apply Lemma~\ref{lem:local-bubble} to each edit, placed on $x$ at
$a_i$. Its local word in $x$
lies in $[a_i-m,a_i+u_i+m)$. These intervals exist and are disjoint:
their lengths are at most $2m+b<D_0-4tb$, while
$D_0-2tb-b>2(L+b)$ gives the required boundary margins. If two bubbles
shared a vertex, Lemma~\ref{lem:rigidity} would place the source
position of one original letter in both intervals, a contradiction.

For unchanged exterior words $X,Y$, the common length-$m$ prefixes and
suffixes give
\[
   R_L(XAVBY)-R_L(XAUBY)=R_L(AVB)-R_L(AUB).
\]
Apply this identity to the disjoint replacements. Their sum is the full
spectrum difference, so the difference is a rule.
\end{proof}

\subsection{Spectra and random linear maps modulo three}
\label{sec:prime-field}

The construction hashes spectra by a linear map over the field
$\mathbb F_3$ of three elements. Two facts are needed. The spectrum of
an $m$-unique word differs, modulo three, from the spectrum of every
other word of the same length. For a linear map whose matrix has
independent uniform entries, the probability that given vectors are
all sent to zero is determined by the dimension of their span, also
after some entries
have been fixed; Section~\ref{sec:d-compression} uses this to fix the
entries by conditional expectations.

\begin{lemma}[Spectra modulo three]\label{d:field-path}
Let $x$ be $m$-unique of length $\ell\ge L$. If
$z\in\Sigma^\ell$ and $R_L(z)\equiv R_L(x)\pmod 3$, then $z=x$.
\end{lemma}
\begin{proof}
Every gram of $x$ has count one. Congruence forces its count in $z$
to be a positive integer. There are $\ell-L+1$ such grams, exactly the
total number of grams in $z$, so each has count one and no other gram
occurs. Apply Lemma~\ref{lem:path} to the equal integer spectra.
\end{proof}

\begin{lemma}[A uniformly random linear map over $\mathbb F_3$]
\label{d:field-hash}
For an integer $\theta\ge1$, let
$H:\mathbb F_3^{\Sigma^L}\to\mathbb F_3^\theta$ be a linear map whose
matrix has independent uniform entries, and put $P=3^\theta$. For a
fixed matrix over $\mathbb F_3$ of rank $r$, the probability that $H$
sends all its rows to zero is $P^{-r}$.
After any entries of $H$ are fixed, the conditional probability is
computable by affine consistency and rank, separately in each output
coordinate.
\end{lemma}
\begin{proof}
One output coordinate of $H$ is given by a uniform vector
$h\in\mathbb F_3^{\Sigma^L}$: it sends a vector to its inner product
with $h$. Multiplying the fixed matrix by $h$ therefore gives the
values of this coordinate on the rows. Multiplication by a matrix of
rank $r$ is a linear map with an image of dimension $r$, so the
product is uniform on that image, and it is zero with probability
$3^{-r}$. The $\theta$ output coordinates are independent, which gives
$P^{-r}$.

After some entries of $h$ are fixed, move their contribution to the
right-hand side. The remaining linear system either is inconsistent or
has a fraction $3^{-r'}$ of solutions, where $r'$ is the rank of the
columns of the matrix at the entries not yet fixed. Multiply these
probabilities over the independent output coordinates. Gaussian
elimination computes each term exactly.
\end{proof}

\section{The closure}
\label{sec:d-closure}

The existence proof~\cite{EnGadExistence} colours a graph whose
vertices are words. A construction cannot work with that graph directly, because the
component of a word may be too large to examine. This
section defines the object that replaces the component: the
\emph{closure} of a spectrum, a linear space spanned by rules.
It delivers two facts. The closure can be built greedily, one rule at
a time, with the same result in every order
(Lemma~\ref{d:closure-exists}). A word and every word obtained from it
by applying a kernel rule have the same closure
(Lemma~\ref{d:closure-invariance}). Section~\ref{sec:d-parity} will
compute from the closure alone the vector $\alpha$ that defines the
colour, so the second fact is what makes the colours of two
conflicting words comparable.

The closure is defined for every vector with entries zero and one, and
not only for spectra of words. The vectors met while building it need
not be spectra, and allowing them is what makes the second fact hold.
The section is linear algebra. Positions of the word enter in
Section~\ref{sec:d-parity}, and its letters in
Section~\ref{sec:d-provenance}.

\subsection{Standing notation}

Throughout
Sections~\ref{sec:d-closure}--\ref{sec:d-encoding}, fix $t\ge2$ and put
$s=2t$. Two words are confusable exactly when at most $s$ edits lead
from one to the other, and a rule has $s$ bubbles. We use the
catalogue $\cK_0$ of Definition~\ref{def:catalogue}, with
$L\ge3(K+b+1)$. The parameters $K$ and $L$, and a cutoff $R$ used from
Section~\ref{sec:d-parity} on, will be chosen later.

\paragraph{Rules.}
A \emph{rule} is an element $\rho$ of $\cK_0$. By
Definition~\ref{def:catalogue}, it is a sum of exactly $s$ bubbles with
pairwise disjoint vertex sets; each bubble is one local change in the
language of Section~\ref{sec:overview}. A rule has entries in
$\{-1,0,1\}$ and at most $2s(L+b-1)$ nonzero coordinates. The catalogue
is reversible: if $\rho\in\cK_0$, then $-\rho\in\cK_0$.

\paragraph{Every vector is over $\mathbb F_3$.}
Section~\ref{sec:borrowed} defined spectra and rules with integer
entries. From here on they are vectors of $\mathbb F_3^{\Sigma^L}$,
over the field $\mathbb F_3$ of three elements, and they keep their
symbols. The entries $-1$, $0$ and $1$ of a rule, and the entries $0$
and $1$ of the spectrum of a $K$-unique word, are read as elements of
$\mathbb F_3$. Nothing changes in them: the three values remain
distinct, so a rule keeps its support and the signs of its bubbles.
This is why the field has three elements. Over the field of two
elements, which the existence proof uses, the entries $1$ and $-1$
would coincide. Any fixed odd prime would serve in place of three,
with larger constants.

The spectrum of a word that is not $K$-unique can have larger entries,
and these are reduced modulo three. Such spectra occur only for the
partners $z$ in Definition~\ref{d:exceptional}. By
Lemma~\ref{d:field-path}, the spectrum of such a word still differs
from that of every $K$-unique word of the same length.

The alphabet $\Sigma$ need not be a field; it only indexes the
coordinates $\Sigma^L$. A \emph{subspace} is a subspace of
$\mathbb F_3^{\Sigma^L}$. The construction uses no other field.

\paragraph{The hash.}
Fix an integer $\theta\ge1$ and a linear map
\[
 H:\mathbb F_3^{\Sigma^L}\longrightarrow\mathbb F_3^\theta,
 \qquad P=3^\theta .
\]
We call $H$ the \emph{hash} and $Hv$ the \emph{hash value} of $v$; a
hash value has $\theta$ entries, and there are $P$ hash values. A
\emph{kernel rule} is a rule that $H$ sends to zero, and we write
\[
 \cK_H=\{\rho\in\cK_0:H\rho=0\}.
\]
These are the rules that can be the spectrum difference of two words
with the same hash value.

Sections~\ref{sec:d-closure} to~\ref{sec:d-witness} hold for every
$\theta\ge1$; they use $\theta$ only through the number $P$ of hash
values and in running times. The value is the one announced in
Section~\ref{sec:needs}, $\theta=\lceil(s-1)\log_3\ell+A\log_3L\rceil$,
and Lemma~\ref{d:parameters} fixes it together with $L$ and $A$.

\paragraph{Fixed orders and the size of the catalogue.}
Fix orders on the alphabet, on the gram coordinates, and on the rules.
Every choice made by an algorithm below is resolved by these orders.
To enumerate $\cK_0$, enumerate the local words and replacement words
and apply the path tests of Definition~\ref{def:catalogue}. This takes
$q^{2sL+O_{t,b}(1)}\operatorname{poly}_{t,b}(L)$ time. A vector that is
produced more than once is kept once, with its first description.
Thus the catalogue has polynomial size, and the ambient space
$\mathbb F_3^{\Sigma^L}$ has polynomial dimension, for fixed $t,b,q$
and $L=O_{t,b,q}(\log \ell)$.

\subsection{Applying a rule}\label{sec:d-applying}

A spectrum of a $K$-unique word has entries zero and one
(Lemma~\ref{lem:path}). We call a vector of $\mathbb F_3^{\Sigma^L}$
whose entries are all $0$ or $1$ a \emph{zero-one vector}, and write
$\{0,1\}^{\Sigma^L}$ for the set of these vectors. The spectrum
difference of two such words is a vector that turns one zero-one
vector into another. The next definition isolates this property.

\begin{definition}[Applying a rule]\label{d:applies}
A rule $\rho$ \emph{applies} at a zero-one vector $u$ if $u+\rho$ is
again a zero-one vector.
\end{definition}

At a gram $g$, the entry $u_g$ is $0$ or $1$ and the entry $\rho_g$ is
$-1$, $0$ or $1$. Their sum in $\mathbb F_3$ is again $0$ or $1$,
except in two cases: when $u_g=\rho_g=1$, and when $u_g=0$ and
$\rho_g=-1$. So $\rho$ applies at $u$ exactly when
\begin{equation}\label{d:exposure}
 u_g=0\quad(\rho_g=1),\qquad u_g=1\quad(\rho_g=-1).
\end{equation}

The closure is built by applying rules repeatedly, starting from a
zero-one vector $v$. Let $W$ be a subspace of $\mathbb F_3^{\Sigma^L}$
that contains the rules collected so far, and form the affine space
$v+W$. The vectors
that can be reached from $v$ are zero-one vectors of $v+W$, and they
differ from $v$ only at coordinates where some vector of $W$ is
nonzero. Accordingly, for every zero-one vector $v$ and every subspace
$W$, write
\[
 F_v(W)=(v+W)\cap\{0,1\}^{\Sigma^L},\qquad
 S(W)=\bigcup_{w\in W}\supp(w).
\]
We call $F_v(W)$ the \emph{zero-one fibre} of $W$ at $v$, and $S(W)$ the
\emph{support} of $W$.

\begin{definition}[Exposed rules]\label{d:exposed}
A rule $\rho$ is \emph{exposed on $W$ at $v$} if it applies at some
vector of $F_v(W)$.
\end{definition}

The fibre $F_v(W)$ can contain zero-one vectors that are not reached
from $v$ by applying rules one at a time. For instance, let $W$ be
spanned by three rules $\rho_i=\beta+\gamma_i$ ($i=1,2,3$) that apply
at $v$, where $\beta$ is a bubble common to the three and the supports
of $\beta,\gamma_1,\gamma_2,\gamma_3$ are pairwise disjoint. From $v$
one can apply any $\rho_i$. After that no other $\rho_j$ applies: at a
gram where $\beta$ has entry $1$, the vector $v+\rho_i$ already has
entry $1$, and adding $\rho_j$ would give $2$. So applying these rules
one at a time leads from $v$ only to the three vectors $v+\rho_i$. But
$\rho_1+\rho_2+\rho_3=3\beta+\gamma_1+\gamma_2+\gamma_3$, and
$3\beta=0$ in $\mathbb F_3$. So $v+\gamma_1+\gamma_2+\gamma_3$ is a
fifth zero-one vector of $v+W$.

A rule may be exposed only at such a vector. The definition includes
these vectors so that the closure depends on the affine space $v+W$
alone. This does no harm: of an exposed rule $\rho$ the proofs use
only that each gram $g$ with $\rho_g=-1$ has $v_g=1$ or lies in $S(W)$
(Proposition~\ref{d:selected-replay}).

\subsection{The closure and its two properties}

\begin{definition}[Closure]\label{d:full-closure}
A subspace $W$ is \emph{closed at $v$} if it contains every rule of
$\cK_H$ that is exposed on $W$ at $v$. The \emph{closure} $W_H(v)$ is
the least subspace closed at $v$.
\end{definition}

The definition asks for a least closed subspace. The next lemma shows
that one exists and that the greedy procedure of
Section~\ref{sec:ov-parity} finds it.

\begin{lemma}[Existence of the closure]\label{d:closure-exists}
Start with $W=0$. Repeatedly adjoin to $W$ a rule of $\cK_H$ that is
exposed on $W$ at $v$ and lies outside $W$, until no such rule remains.
This terminates after at most $q^L$ additions. Every complete execution
returns the same space $W_H(v)$, which is the least subspace closed at
$v$. It is spanned by rules and is contained in $\ker H$.
\end{lemma}
\begin{proof}
The plan is to show that every adjoined rule lies in every closed
subspace, so that the final space is both closed and least.

\emph{Exposure is monotone.} If $W\subseteq W'$, then
$F_v(W)\subseteq F_v(W')$, because the affine space can only grow.
Hence a rule exposed on $W$ at $v$ is exposed on $W'$ at $v$.

\emph{Every adjoined rule lies in every closed subspace.} Let $U$ be
any subspace closed at $v$. We show by induction on the number of
additions that the current space $W$ is contained in $U$. This holds
for $W=0$. If $W\subseteq U$ and a rule of $\cK_H$ exposed on $W$ is
adjoined, then by monotonicity it is exposed on $U$, so it belongs to
the closed space $U$, and the enlarged space is again contained in $U$.

\emph{Termination.} Every addition adjoins a rule outside $W$ and so
increases the dimension. The ambient space has dimension $q^L$, which
bounds the number of additions.

\emph{The result.} At termination no rule of $\cK_H$ exposed on the
generated space lies outside it, so this space is closed at $v$. By the
second step it is contained in every closed subspace. It is therefore
the least closed subspace, and in particular it does not depend on the
order of the additions. All its generators belong to $\cK_H$, so it is
spanned by rules and lies in $\ker H$.
\end{proof}

The closure contains every rule of $\cK_H$ that applies at $v$ itself,
since such a rule is exposed on $0$. The second property is the reason
for working with the closure. If a kernel rule leads from one zero-one
vector to another, the two vectors have the same closure.

\begin{lemma}[A kernel rule does not change the closure]
\label{d:closure-invariance}
If $\rho\in\cK_H$ applies at $v$ and $v'=v+\rho$, then
$W_H(v')=W_H(v)$.
\end{lemma}
\begin{proof}
We show that $W_H(v)$ is closed at $v'$ and then exchange the roles of
$v$ and $v'$.

The rule $\rho$ is exposed on $0$ at $v$, so $\rho\in W_H(v)$. Hence
\[
 v'+W_H(v)=v+W_H(v).
\]
The two affine spaces have the same zero-one vectors, so the rules
exposed on $W_H(v)$ are the same at $v$ and at $v'$. Thus $W_H(v)$ is
closed at $v'$, and minimality of the closure at $v'$ gives
$W_H(v')\subseteq W_H(v)$.

The rule $-\rho$ is in $\cK_H$, because the catalogue is reversible and
$H$ is linear. It applies at $v'$, and $v'+(-\rho)=v$. The same argument
with $-\rho$ at $v'$ gives the reverse inclusion.
\end{proof}

\subsection{Zero-one fibres of a direct sum}

The test of Section~\ref{sec:d-parity} has to compute the closure. The
greedy procedure of Lemma~\ref{d:closure-exists} does this, provided
we can decide whether a given rule is exposed on the current space
$W$. That requires knowledge of the zero-one fibre $F_v(W)$, which may
be large. The test keeps it manageable by writing $W$ as a direct sum
of small spaces with pairwise disjoint supports. The next lemma shows
that the fibre is then a product, so exposure can be checked one
summand at a time. Lemma~\ref{d:fiber-listing} bounds the cost of
listing one factor.

\begin{lemma}[Zero-one fibres and local exposure]\label{d:boolean-fibers}
Suppose $W=\bigoplus_i W_i$, where the supports $C_i=S(W_i)$ are
pairwise disjoint. Then $F_v(W)$ is the Cartesian product of the
\emph{local fibres}
\[
 \mathcal F_i(v)=
 (v|_{C_i}+W_i|_{C_i})\cap\{0,1\}^{C_i},
\]
with all coordinates outside $S(W)$ fixed to their values in $v$.
A rule is exposed on $W$ at $v$ if and only if the
requirements~\eqref{d:exposure} hold at those fixed coordinates and can
be satisfied separately in every local fibre that the rule meets.
\end{lemma}
\begin{proof}
Every vector of $v+W$ has a unique expression $v+\sum_i w_i$ with
$w_i\in W_i$. Its restriction to $C_i$ depends only on $w_i$, because
the other summands vanish on $C_i$. Outside $S(W)$ it agrees with $v$.
So the vector has entries zero and one exactly when each restriction
to a $C_i$ does, which is the product assertion.

For exposure, the requirements~\eqref{d:exposure} for a rule constrain
only the coordinates in its support. Those outside $S(W)$ are fixed.
Those inside a set $C_i$ constrain only the factor $\mathcal F_i(v)$.
Compatible local choices, one in each local fibre the rule meets,
combine to a vector of $F_v(W)$ at which the rule applies; in a
component the rule does not meet we may use $v|_{C_i}$.
\end{proof}

\begin{lemma}[Listing a zero-one fibre]\label{d:fiber-listing}
An affine space of dimension $r$ in $\mathbb F_3^{\Sigma^L}$ contains
at most $2^r$ zero-one vectors. They can be listed in time
$2^r\operatorname{poly}(q^L,r)$.
\end{lemma}
\begin{proof}
Choose $r$ coordinate positions on which a basis matrix of the
underlying linear space has rank $r$. The values at these coordinates
determine a vector of the affine space uniquely. For each of their
$2^r$ assignments of zeros and ones, solve for the basis coefficients
and test whether all remaining coordinates are zero or one.
\end{proof}

\section{The test and the colour}
\label{sec:d-parity}

This section turns the closure into a polynomial-time test and a
label. It delivers Proposition~\ref{d:proper-parity}: every accepted
word receives a label, made of its hash value and a colour in
$\mathbb F_3$, there are at most $3P$ labels, and two accepted words
of the same length with the same label are never confusable.

The idea is the one of Section~\ref{sec:ov-parity}. The rules adjoined
while building the closure $W$ are linearly independent, so a colour that
changes under every kernel rule in $W$ can fail to exist only when a
combination of two or more added rules is itself a rule, giving a linear
dependence among rules in $W$. A dependence forces bubbles to overlap, and
the test records the overlaps of the added rules in a graph.

To record an overlap, the test has to know which positions of the word
each bubble occupies. Finding them is a construction of its own, the
letter graph of Section~\ref{sec:d-provenance}. The test comes first
because it shows what that construction is for. So this section uses
two results of Section~\ref{sec:d-provenance} before they are proved:
every bubble has an interval of positions, and the patches formed from
these intervals have two properties (Lemma~\ref{d:patch-support}).
Section~\ref{sec:d-patches} states both results precisely, and nothing
else from Section~\ref{sec:d-provenance} is used. The reader may take
both on trust at first.

The section has five steps.
\begin{itemize}
\item Section~\ref{sec:d-patches} defines the patches, the rule--patch
graph, the first event and strong words, and states the two results
taken from Section~\ref{sec:d-provenance}.
\item Section~\ref{sec:d-forest} proves the algebraic core: if the
rule--patch graph is a forest, the only rules in the span of the added
rules are the added rules and their negatives.
\item Section~\ref{sec:d-test} states the test. It builds the closure
by adding one rule at a time, and stops at a first event.
\item Section~\ref{sec:d-alpha} computes from the completed closure a
vector over $\mathbb F_3$ whose inner product with every rule in the
closure is not zero, and defines the colour.
\item Section~\ref{sec:d-label} defines the accepted words and proves
that each label class is a code.
\end{itemize}
Throughout, a bubble is one local change of a rule, as in
Section~\ref{sec:d-closure}.

\subsection{Patches, the rule--patch graph, the first event and strong
words}
\label{sec:d-patches}

Let $x$ be the word that is tested, and $v=R_L(x)$ its spectrum. The
test is applied only to $K$-unique words, so $v$ is a zero-one vector.
The test builds the closure of $v$ one rule at a time. At each step it
adds a kernel rule that is exposed on the span of the rules added so
far and lies outside that span; the span then grows to contain it. We
call these the \emph{added rules}, and write $W$ for the span, over
$\mathbb F_3$, of the rules added so far. To see where the bubbles of
the added rules overlap, the test gives every bubble an interval of
positions of $x$.

Recall from Definition~\ref{def:catalogue} that a bubble is a pair of
words $AUB$ and $AVB$ that satisfy conditions on their lengths and on
their de Bruijn paths. In Lemma~\ref{lem:local-bubble} such a pair
arose from an edit of a word, and $AUB$ was a substring of that word.
The definition keeps only the pair: it does not refer to $x$ or to any
other word. The vector of the bubble has entry $-1$ at the grams of
$AUB$ and $1$ at the grams of $AVB$, and we say that the bubble
\emph{replaces} $AUB$ by $AVB$. The interval of a bubble is meant to
be the place where $AUB$ stands in $x$.

For a rule that applies at $v$ itself, every gram of $AUB$ has entry
$1$ in $v$, by~\eqref{d:exposure}, so it occurs in $x$. Since $x$ is
$K$-unique, $AUB$ is then a substring of $x$, and the interval
consists of the positions of this substring.

For a rule that is exposed only at another zero-one vector $u$ of
$v+W$, the grams of $AUB$ have entry $1$ in $u$, and $u$ need not be
the spectrum of $x$ or of any word. Then $AUB$ need not be a substring
of $x$: it may contain letters inserted by rules added earlier.
Finding the interval takes more work, and
Section~\ref{sec:d-provenance} does this work. For each bubble of each
added rule, it determines which letters make up the replaced word
$AUB$: letters of $x$, at their positions, and letters inserted by
rules added earlier. The \emph{creation interval} of the
bubble is the closed interval of positions of $x$ from the first of
these letters of $x$ to the last
(Definition~\ref{d:creation-interval}).

The precise definition needs the letter graph of
Section~\ref{sec:d-provenance}. The definitions below take the
creation intervals as given, and use only that each is a closed
interval of positions of $x$.

\begin{definition}[Patches]\label{d:patches}
Take the creation intervals of all the bubbles of the added rules.
Merge intersecting intervals, repeatedly, into maximal intervals.
These are the \emph{patches}. A bubble \emph{lies in} the patch that
contains its creation interval. The \emph{gram support} of a patch is
the union of the supports of the bubbles that lie in it, that is, the
set of grams of their words $AUB$ and $AVB$.
\end{definition}

\begin{definition}[Rule--patch graph]\label{d:rule-patch-graph}
The \emph{rule--patch graph} is a bipartite multigraph. It has one
vertex for each added rule and one vertex for each patch, and one edge
for each bubble of each added rule, joining the rule to the patch in
which the bubble lies. So every added rule has degree exactly $s$. A
rule with two bubbles in the same patch is joined to that patch by two
edges, and these two edges form a cycle of length two.
\end{definition}

The patches and the graph change whenever a rule is added. Each of its
$s$ creation intervals becomes a new patch or is merged into earlier
patches, and one interval can merge several earlier patches into one.

\begin{definition}[First event]\label{d:first-event-def}
Fix an integer $R\ge1$, the \emph{component cutoff}. Rules are added
one at a time. The \emph{first event} is the first added rule after
which the rule--patch graph has a cycle or has a connected component
with more than $R$ added rules. No rule is added after the first
event.
\end{definition}

The value of $R$ is the one announced in Section~\ref{sec:ov-parity}.
Lemma~\ref{d:parameters} takes $R$ to be a small constant times
$\log \ell/\log L$, which is about $\log \ell/\log\log \ell$ because $L$ is
proportional to $\log \ell$. The test lists up to $2^R$ zero-one vectors
for one component of the graph (Proposition~\ref{d:recognizer}), and
with this value $2^R\le \ell$. For the test alone, any $R=O(\log \ell)$
would do. The compressor needs the smaller value, and
Section~\ref{sec:c-parameters} explains the choice.

\paragraph{Strong words.}
Section~\ref{sec:d-provenance} gives the creation intervals only for
words that satisfy a condition a little stronger than $K$-uniqueness.
The reason is that it compares words that are read along sequences of
letters of two kinds: letters of $x$, in increasing order of their
positions but possibly skipping some positions, and letters inserted
by added rules. Each of the sequences that are compared skips at most
$\Lambda$ positions and contains at most $\Lambda$ inserted letters,
where
\[
 \Lambda=16s^2b(R+1).
\]

In a $K$-unique word, the letters at two different runs of $K$
consecutive positions never form the same word. A strong word
satisfies a similar condition for runs that skip positions. Take two
lists of
$K$ positions of $x$, each in increasing order and within a window of
$K+3\Lambda$ positions, whose first entries are different, whose
second entries are different, and so on. In a strong word, the letters
at two such lists never form the same word.

The \emph{extent} of an increasing list of positions is the number of
positions from its first entry to its last entry, both included.

\begin{definition}[Strong words]
\label{d:strong-source}
A \emph{matching pattern} is a pair of lists of positions
\[
 i_1<\cdots<i_K,\qquad j_1<\cdots<j_K
\]
whose extents are at most $K+3\Lambda$, with $i_a\ne j_a$ for every
$a$.
A word $x\in\Sigma^\ell$ \emph{satisfies} the pattern if
$x_{i_a}=x_{j_a}$ for every $a$, and $x$ is \emph{strong} if it
satisfies no matching pattern.
\end{definition}

\paragraph{Example.}
Take the small values $K=3$ and $\Lambda=2$, so that the extents may
be as large as $9$; the values used later are much larger. Number the
positions of a word from $0$. The word
\[
 x=\mathtt{abcabdc}
\]
is $3$-unique: its substrings of length three are $\mathtt{abc}$,
$\mathtt{bca}$, $\mathtt{cab}$, $\mathtt{abd}$ and $\mathtt{bdc}$. It
is not strong. The lists $(0,1,2)$ and $(3,4,6)$ differ in every
entry, and the letters of $x$ at each of them spell $\mathtt{abc}$;
the second list skips position $5$. The lists $(0,1,2)$ and $(0,1,6)$
also both spell $\mathtt{abc}$, but they are not a matching pattern,
because their first entries are equal. Pairs of this kind occur in
almost every word, which is why a matching pattern has to differ in
every entry.

Now change the last letter to $\mathtt{e}$. The word
$\mathtt{abcabde}$ is strong. Only two pairs of distinct positions
carry equal letters, $0$ and $3$, and $1$ and $4$. A matching pattern
needs three such pairs, and it cannot use a pair twice, because both
of its lists increase.

Section~\ref{sec:d-strong} explains the two choices in the definition:
the bound $K+3\Lambda$ on the extents, and the requirement that
$i_a\ne j_a$ for every $a$.

\begin{lemma}[Strong words are $K$-unique]
\label{d:self-matching}\label{d:matching}
A strong word is $K$-unique.
\end{lemma}

\begin{proof}
Two equal substrings of $x$ of length $K$ at different starts give a
matching pattern that $x$ satisfies, in which both extents equal $K$.
\end{proof}

For a strong word $x$, Section~\ref{sec:d-provenance} gives every
bubble of every added rule its creation interval, for every rule added
up to and including the first event
(Proposition~\ref{d:selected-replay}). Only strong words will be
accepted (Definition~\ref{d:accepted}). The words that are not strong
are few, and Lemma~\ref{d:match-weight} counts them in the form that
the compressor of Section~\ref{sec:d-compression} needs.

\paragraph{Patches and grams.}
A patch is an interval of positions of $x$, and a rule is a vector
with one coordinate for each gram. The two are related through the
gram support of a patch (Definition~\ref{d:patches}). The
next lemma gives the two properties of gram supports that this section
needs. The lemmas after it are statements about vectors, and they use
the positions of the word only through these two properties. The proof
of the lemma needs the letter graph, and is given in
Section~\ref{sec:d-patch-proof}.

\begin{lemma}[Gram supports of patches]\label{d:patch-support}
Let $x$ be strong. After each rule is added, including the rule of the
first event, the patches have the following two properties, in which
$W$ is the span of the rules added so far.
\begin{description}
\item[(P1)] Distinct patches have disjoint gram supports.
\item[(P2)] For every rule in $\cK_0\cap W$, the support of each of its
bubbles is contained in the gram support of a single patch.
\end{description}
\end{lemma}

Property~(P2) concerns every rule of the catalogue that lies in $W$,
including rules that are not exposed on $W$ and rules that were never
added.

\subsection{What a forest implies}\label{sec:d-forest}

Let $\rho_1,\ldots,\rho_d\in\cK_H$ be the rules added so far, in the
order of their addition, and let
\[
 W=\spn_{\mathbb F_3}\{\rho_1,\ldots,\rho_d\}.
\]
The colour has to change under every rule of the catalogue that lies
in $W$. Rules that are combinations of two or more added rules can
make that impossible, for instance $\rho_1+\rho_2$ and
$\rho_1-\rho_2$ together (Section~\ref{sec:ov-parity}). The lemma
below says that when the rule--patch graph is a forest, $W$ contains
no such rule. A rule in $W$ is then a multiple of a single added rule,
by $1$ or by $-1$, so the only rules in $W$ are the added rules and
their negatives.

The lemma also says that $W$ then splits into spaces with pairwise
disjoint supports, one for each connected component of the graph. The
test uses this to check exposure one component at a time
(Lemma~\ref{d:boolean-fibers}).

\begin{lemma}[The rules in the span when the graph is a forest]
\label{d:forest-intersection}
Let $x$ be strong, so that (P1) and~(P2) hold by
Lemma~\ref{d:patch-support}. If the rule--patch graph is a forest,
then
\begin{equation}\label{d:forest-identity}
 \cK_0\cap W=\{\rho_1,-\rho_1,\ldots,\rho_d,-\rho_d\}.
\end{equation}
Moreover, the added rules of one connected component of the graph span
a space whose vectors vanish outside the gram supports of the patches
of that component, and $W$ is the direct sum of these spaces.
\end{lemma}
\begin{proof}
The plan is to show that a linear combination over $\mathbb F_3$ of
two or more added rules is nonzero on the gram supports of more
patches than a single rule can meet, and then to identify a rule that
is a multiple of one added rule.

\emph{Step 1: an added rule restricted to one of its patches.}
No added rule has two bubbles in one patch, since the two parallel
edges would form a cycle. So an added rule has exactly one bubble in
each patch that it is joined to. Its other bubbles lie in other
patches, whose gram supports are disjoint from this one by (P1). The
restriction of the rule to the gram support of the patch is therefore
this one bubble, with entries $1$ and $-1$ on its two paths.

Every bubble of an added rule lies in a patch of the component of the
rule. So the rules of one component vanish outside the gram supports
of the patches of that component, and by (P1) the supports of
different components are disjoint. Spaces with pairwise disjoint
supports form a direct sum, and together these spaces contain all the
added rules. This is the direct-sum assertion.

\emph{Step 2: counting patches of degree one.}
Consider a nonzero combination of added rules in which exactly $r$
rules have nonzero coefficients. Keep those rule vertices, all the
patch vertices adjacent to them, and all their edges. This subgraph is
a forest with, say, $h\ge1$ components. A tree with at least two
vertices has one edge fewer than it has vertices, and every edge adds
two to the sum of the degrees. So the sum of $\deg-2$ over the
vertices of a tree is $-2$. A leaf contributes $-1$ to this sum, every
other vertex at least $0$, and each rule exactly $s-2$. So a component
with $r_i$ rules has at least $2+(s-2)r_i$ leaves. The leaves are patches,
because a rule has degree $s\ge4$. Summing over the components, the
number of patches of degree one is at least
\[
 (s-2)r+2h .
\]

\emph{Step 3: a combination of two or more rules is not a rule.}
At a patch of degree one, exactly one of the $r$ rules has a bubble.
The other rules vanish on the gram support of that patch, by (P1). So
by Step~1 the combination restricted to that gram support is a nonzero
scalar times one bubble, and is not zero. If $r\ge2$, the combination
is therefore nonzero on the gram supports of at least
\[
 (s-2)r+2h\ge2s-2>s
\]
patches; the last inequality holds because $s\ge4$. A rule of the
catalogue that lies in $W$ is nonzero on the gram supports of at most
$s$ patches, because it has $s$ bubbles and, by (P2), the support of
each is contained in the gram support of a single patch. Such a rule
cannot equal this combination.

\emph{Step 4: a multiple of one added rule.}
A rule $\rho\in\cK_0\cap W$ is a combination of added rules, and it
is not the zero vector. By Step~3 the combination has a single rule:
$\rho=\lambda\rho_i$ for one $i$ and a nonzero $\lambda\in\mathbb F_3$,
that is, $\rho=\rho_i$ or $\rho=-\rho_i$. Conversely, each $\rho_i$ and
each $-\rho_i$ lies in the reversible catalogue and in $W$.
\end{proof}

\subsection{The test}\label{sec:d-test}

We now state the procedure that computes the closure of the spectrum
of a word, or finds a first event. It combines three ingredients: the
greedy construction of Lemma~\ref{d:closure-exists}, the procedure of
Section~\ref{sec:d-provenance} that gives the bubbles of a new rule
their creation intervals, and the local exposure test of
Lemma~\ref{d:boolean-fibers}.

Fix a word $x$ that is strong in the sense of
Definition~\ref{d:strong-source}, and put $v=R_L(x)$. A strong word is
$K$-unique (Lemma~\ref{d:matching}), so $v$ is a zero-one vector by
Lemma~\ref{lem:path}.

Before a first event the rule--patch graph is a forest, so by
Lemma~\ref{d:forest-intersection} the space $W$ is the direct sum of
the spaces spanned by the added rules of each connected component of
the graph, and these spaces have pairwise disjoint supports. The
procedure keeps, for each component, a list of the vectors of its
local fibre in the sense of Lemma~\ref{d:boolean-fibers}, and tests
exposure on these lists.

\paragraph{The procedure.}
Begin with $W=0$ and no added rules.
\begin{enumerate}
\item Scan $\cK_H$ in the fixed order of the catalogue, looking for
the first rule that lies outside $W$ and is exposed on $W$ at $v$. A
rule that lies in $W$ is passed over, because adjoining it would not
change $W$. Exposure is tested with Lemma~\ref{d:boolean-fibers} and
the lists kept in step~4.
\item Add the rule that the scan found. The procedure of
Definition~\ref{d:add-rule}, in the next section, gives each of its
$s$ bubbles a creation interval. Merge intersecting intervals into
patches, update the rule--patch graph, and adjoin the rule to $W$.
\item If this addition is a first event
(Definition~\ref{d:first-event-def}), that is, if the rule--patch graph
now has a cycle or a connected component with more than $R$ rules,
stop.
\item Otherwise list the vectors of the local fibre of each component
that changed, and restart the scan.
\end{enumerate}
A scan that finds no rule terminates the procedure successfully. If
the procedure stops at a first event instead, the word will be
rejected (Definition~\ref{d:accepted}), and
Section~\ref{sec:d-witness} turns the event into the witness that the
compressor uses. Every choice in Definition~\ref{d:add-rule} and
every tie is resolved by the fixed orders, so the procedure is
deterministic.

\begin{proposition}[The test computes the closure]
\label{d:recognizer}
Let $x$ be strong and $v=R_L(x)$.
\begin{enumerate}
\item Before a first event, the added rules of each connected
component of the rule--patch graph span a space of dimension at most
$R$, and these spaces have pairwise disjoint supports.
\item The procedure either stops at a first event or terminates
successfully with exactly $W=W_H(v)$.
\item Its running time is
\begin{equation}\label{d:recognition-cost}
 2^R\operatorname{poly}_{t,b}
       (\ell,q^L,|\cK_0|,R,\theta).
\end{equation}
In particular it is polynomial in $\ell$ when $L=O(\log \ell)$,
$R=O(\log \ell)$, and $\theta$ is polynomial in $\ell$.
\end{enumerate}
\end{proposition}
\begin{proof}
\emph{Part 1.}
Before a first event the rule--patch graph is a forest. By
Lemma~\ref{d:forest-intersection}, the components of the graph span
spaces with pairwise disjoint supports whose direct sum is $W$. The
added rules are linearly independent, since each was outside the span
of the earlier ones when it was added. The space spanned by a
component therefore has dimension equal to its number of rules, which
is at most $R$ before the first event.

Because of Part~1, Lemma~\ref{d:boolean-fibers} tests exposure on
separate lists of local fibres, one for each component; the procedure
never enumerates their Cartesian product. When an addition merges
components, the procedure first checks whether the addition is a first
event, and lists the fibre of the new component only if it is not. So
it never lists the fibre of a component with more than $R$ rules.

\emph{Part 2.}
Every added rule is a rule of $\cK_H$ exposed on the current space
$W$. By induction, as in the proof of Lemma~\ref{d:closure-exists},
every space maintained by the procedure lies in the least closed space
$W_H(v)$. A terminal scan finds no rule of $\cK_H$ outside $W$ that is
exposed on $W$, so the final space is closed at $v$.
Lemma~\ref{d:closure-exists} then gives $W=W_H(v)$.

\emph{Part 3.}
There are at most $q^L$ additions, because each increases the
dimension of $W$, and one more complete scan than additions. All lists
of local fibres have size at most $2^R$ by
Lemma~\ref{d:fiber-listing}, and all membership tests are linear
algebra over $\mathbb F_3$. Finding $\cK_H$ evaluates $H$ on every
rule of the catalogue, at a cost of $O_{t,b}(L\theta)$ operations in
$\mathbb F_3$ for each rule; this is the only step whose cost depends
on $\theta$. The procedure of Definition~\ref{d:add-rule} handles the
$s$ bubbles of one rule. For each bubble it reads at most three
entries of a dictionary that has one entry for each gram of $x$ and of
the words of the bubbles added so far, splices paths of fewer than
$3L$ letters, and records the result. These steps, and the updates of
the patches and of the graph, are polynomial in the displayed
parameters. Together the bounds give~\eqref{d:recognition-cost}.
\end{proof}

\subsection{The colouring vector and the colour}
\label{sec:d-alpha}

Suppose the test terminates successfully on $x$ and returns
$W=W_H(v)$. The colour of $x$ will be an inner product
$\langle\alpha,v\rangle=\sum_g\alpha_gv_g$, summed over all grams $g$,
with a vector $\alpha$ over $\mathbb F_3$. Let $z$ be a word whose
spectrum is $v+\rho$, for a kernel rule $\rho$ that applies at $v$. If
the same vector $\alpha$ is used for $z$, the two colours differ by
$\langle\alpha,\rho\rangle$. The rule $\rho$ lies in $W$, because the
closure contains every kernel rule that applies at $v$. So two things
are asked of $\alpha$.

First, its inner product with every rule in $W$ must be nonzero.
Second, it must be the same vector for $x$ and for $z$. The two words
have the same closure (Lemma~\ref{d:closure-invariance}), but the test
runs separately on each of them, and the two runs can add different
rules and build different forests. For instance, $\rho$ applies at
$v$, and at $v+\rho$ it is $-\rho$ that applies. So $\alpha$ has to be
computed from $W$ alone, and not from the added rules or from the
order in which they were added.

Let $d$ be the dimension of $W$. It is also the number of added rules,
because these are linearly independent and span $W$. Go through
$\cK_0\cap W$ in its fixed order, and keep a rule when it is not in
the span over $\mathbb F_3$ of the rules kept before it. Because $W$
is spanned by rules, the rules kept form a basis of $W$; call them
$e_1,\ldots,e_d$, in the order in which they were kept. The test met
no first event, so the rule--patch graph is a forest. By
Lemma~\ref{d:forest-intersection}, the set $\cK_0\cap W$ therefore
consists of the added rules and their negatives. So the basis
contains, for each added rule, either that rule or its negative,
whichever comes first in the fixed order.

\begin{definition}[Colouring vector and colour]
\label{d:canonical-alpha}
Define $\alpha(W)\in\mathbb F_3^{\Sigma^L}$ by solving
\begin{equation}\label{d:alpha-equations}
 \langle\alpha(W),e_i\rangle=1
 \qquad(1\le i\le d)
\end{equation}
over $\mathbb F_3$, with deterministic Gaussian elimination in the
fixed gram order, setting every free variable to zero. For $W=0$ put
$\alpha(W)=0$. We call $\alpha(W)$ the \emph{colouring vector} of $W$.
For a word $x$ on which the test terminates successfully, with
spectrum $v=R_L(x)$, define
\[
 \chi_H(x)=\langle\alpha(W_H(v)),v\rangle\in\mathbb F_3 .
\]
We call $\chi_H(x)$ the \emph{colour} of $x$.
\end{definition}

Three properties of this definition are used below.
\begin{itemize}
\item \emph{The equations have a solution.} The vectors $e_i$ form a
basis, so they are linearly independent and the
system~\eqref{d:alpha-equations} is consistent.
\item \emph{$\alpha(W)$ depends only on $W$.} The
equations~\eqref{d:alpha-equations} fix only the inner products of
$\alpha(W)$ with the vectors of $W$, and $v$ need not belong to $W$.
So the colour depends on which solution is taken, and the definition
prescribes one. The basis, the elimination order and the convention
for free variables depend only on $W$ and the fixed orders. So
$\alpha(W)$ does not depend on the word or on the order in which the
rules were added.
\item \emph{The inner product of $\alpha(W)$ with a rule in $W$ is not
zero.} Every vector of $\cK_0\cap W$ is some $e_i$ or $-e_i$, and
with these the inner product is $1$ or $-1$.
\end{itemize}

\begin{lemma}[A kernel rule changes the colour]
\label{d:parity-change}
Let $v=R_L(x)$ and $v'=R_L(z)$ for two words on which the test
terminates successfully. If $v'=v+\rho$ for a rule $\rho\in\cK_H$ that
applies at $v$, then $\chi_H(z)\ne\chi_H(x)$.
\end{lemma}
\begin{proof}
Lemma~\ref{d:closure-invariance} gives the same closure $W$ at $v$ and
at $v'$, hence the same colouring vector $\alpha(W)$. The rule $\rho$
applies at $v$, so it is exposed on the zero space at $v$ and belongs
to the closure $W$. It is therefore an added rule or its negative by
Lemma~\ref{d:forest-intersection}, and
$\langle\alpha(W),\rho\rangle$ is $1$ or $-1$. Thus, in $\mathbb F_3$,
\[
 \chi_H(z)-\chi_H(x)=\langle\alpha(W),\rho\rangle\ne0 .\qedhere
\]
\end{proof}

\paragraph{Why three colours.}
Two colours would suffice. Read the rules and the spectrum as integer
vectors again. When the rule--patch graph is a forest, the added rules
are also linearly independent modulo two: by Steps~2 and~3 of the
proof of Lemma~\ref{d:forest-intersection}, the sum of any nonempty
set of them restricts, on the gram support of some patch, to a single
bubble, whose entries are $1$ and $-1$. So there is a zero-one vector,
again determined by $W$ alone, whose inner product with every added
rule is odd, and the parity of its inner product with the spectrum is
a colour with two values. We use three to simplify the
construction. This way, the colour is computed in the field of the
hash, and nothing is reduced modulo two. The price is a factor $3/2$
in the number of labels, which adds at most a constant to the
redundancy.

\subsection{Accepted words and their labels}\label{sec:d-label}

Lemma~\ref{d:parity-change} separates two words on which the test
terminates successfully and whose spectra differ by a kernel rule that
applies. By Lemma~\ref{lem:coverage}, this covers two $K$-unique
confusable words with the same hash value that are joined by a
separated record of exactly $s$ edits.
Some confusable pairs with the same hash value are joined only by
records with fewer than $s$ edits, or by records whose edits are not
separated. Such a conflict need not be represented by a rule, so the
words that have one are rejected.

\begin{definition}[Exceptional words]\label{d:exceptional}
Let $\cE_{\mathrm{exc}}(H)$ consist of the $K$-unique words $x$ of
length $\ell$ that admit a valid record of at most $s$ edits to a distinct
word $z$ of length $\ell$ with
$HR_L(z)=HR_L(x)$, where the record either has fewer than $s$ edits or
is not separated. We call these words \emph{exceptional}.
\end{definition}

The target $z$ is unrestricted. In particular it need not be strong or
$K$-unique. Membership in $\cE_{\mathrm{exc}}(H)$ is tested by
enumerating the records, of which there are only polynomially many for
fixed $t,b,q$.

\begin{definition}[Accepted words and labels]\label{d:accepted}
A word $x\in\Sigma^\ell$ is \emph{accepted} if it is strong, lies outside
$\cE_{\mathrm{exc}}(H)$, and the test of Section~\ref{sec:d-test}
terminates successfully on it, without a first event. Every other word
of length $\ell$ is \emph{rejected}. Write $\cS_\ell$ for the set of accepted
words of length $\ell$. The \emph{label} of an accepted word $x$ is
\[
 f_\ell(x)=\bigl(HR_L(x),\chi_H(x)\bigr)
       \in\mathbb F_3^\theta\times\mathbb F_3,
\]
its hash value together with its colour.
\end{definition}

Sections~\ref{sec:intro} and~\ref{sec:overview} speak of one test that
accepts or rejects a word. It consists of these three conditions. From
Section~\ref{sec:d-patches} on, ``the test'' is the procedure of
Section~\ref{sec:d-test}, which decides the third condition.

\begin{proposition}[Each label class is a code]\label{d:proper-parity}
The map $f_\ell$ on the set $\cS_\ell$ of accepted words uses at most $3P$
labels, and every label class corrects $t$ $b$-substring edits. The
label is computable in the time~\eqref{d:recognition-cost}, in
addition to testing whether the word is strong and whether it is
exceptional.
\end{proposition}
\begin{proof}
There are $P$ hash values and three colours, hence at most $3P$
labels.

Suppose, for contradiction, that distinct words $x,z\in\cS_\ell$ with the
same label are confusable. Lemma~\ref{lem:confuse} gives a record of
at most $s$ edits from $x$ to $z$. Since
$x\notin\cE_{\mathrm{exc}}(H)$ and the hash values agree, this record
has exactly $s$ edits and is separated. By Lemma~\ref{lem:coverage},
the difference $\rho=R_L(z)-R_L(x)$ is a rule of $\cK_0$. Equal
hash values give $H\rho=0$, so $\rho\in\cK_H$. Both words are strong,
so both spectra are zero-one vectors, and hence $\rho$ applies at
$R_L(x)$. Lemma~\ref{d:parity-change} now gives
$\chi_H(z)\ne\chi_H(x)$, contradicting the equal labels.

For the cost, the test runs within~\eqref{d:recognition-cost} by
Proposition~\ref{d:recognizer}. The remaining computation is the
enumeration of the catalogue, the evaluation of $H$ on $R_L(x)$ in
$O(\ell\theta)$ operations, and membership tests and elimination over
$\mathbb F_3$, all within the same bound.
\end{proof}

\paragraph{Decoding.}
Proposition~\ref{d:proper-parity} is a statement about distances, and
because $t$ is fixed it gives a decoder directly. Suppose that at most
$t$ edits change an accepted word $x$ into a word $y$, and that the
length and the label of $x$ are known. List the words of that length
within $t$ edits of $y$; there are polynomially many. Keep those that
are accepted and have that label. Only $x$ remains, since any other
would be confusable with $x$.

In the code itself, the decoder does not know the length and the label
of $x$. They are transmitted with $x$, and the edits can fall on them
as well. Section~\ref{sec:d-encoding} therefore has more to do. It
protects the length and the label by short codes that themselves
correct $t$ edits, and its decoder searches in the same way over whole
transmitted words.

\section{The letter graph}
\label{sec:d-provenance}

Section~\ref{sec:d-parity} used two things without proof. Every bubble
of an added rule has a creation interval, an interval of positions of
$x$. And the patches formed from these intervals have the properties
(P1) and (P2) of Lemma~\ref{d:patch-support}. This section provides
both. It also prepares what
Sections~\ref{sec:d-witness} and~\ref{sec:d-compression} need to
compress a rejected word.

Recall from Definition~\ref{def:catalogue} that a rule is a sum of $s$
bubbles. A bubble is one local change of the rule: it replaces a word
$AUB$, its \emph{negative local word}, by a word $AVB$, its
\emph{positive local word}. The negative
local words of an exposed rule need not be substrings of $x$. Exposure
only says that the rule applies at some zero-one vector of $v+W$,
where $v=R_L(x)$ and $W$ is the span over $\mathbb F_3$ of the rules
added so far, and this vector need not be the spectrum of a word. A
negative local word of a new rule can therefore be assembled from
pieces of $x$ and pieces of the local words of rules added earlier.
This section records which letters each bubble uses.

Here a \emph{letter} is one occurrence of a symbol, and not the symbol
itself. Two positions of $x$ are two different letters, even when they
carry the same symbol of $\Sigma$, and a letter inserted by an added
rule is a new letter. A letter is thus identified without its symbol:
a letter of $x$ by its position, and an inserted letter as
Definition~\ref{d:letter-graph} says. We keep a graph whose vertices
are these
letters: the letters of $x$, which keep their positions, and the
letters inserted by added rules. This is the \emph{letter graph};
Definition~\ref{d:letter-graph} gives it precisely. Every local word
of an added rule becomes a path in it.

The section delivers three things.
\begin{itemize}
\item Each bubble of an added rule receives its creation interval, of
width between $L/2$ and $3L$ (Proposition~\ref{d:selected-replay}).
\item Different patches use disjoint sets of grams, and every bubble
of a rule in the span of the added rules lies in one patch. These are
(P1) and (P2) of Lemma~\ref{d:patch-support}, and
Section~\ref{sec:d-patch-proof} proves them.
\item The paths are chosen by a fixed procedure, and the procedure can
be replayed from the references it records
(Proposition~\ref{d:selected-replay}). Sections~\ref{sec:d-witness}
and~\ref{sec:d-compression} use the replay to compress a rejected word.
\end{itemize}

\subsection{Conventions and parameters}

Throughout this section, $s=2t\ge4$ and $m=L-1$, and $x$ is a
word of length $\ell$. We use the catalogue of
Definition~\ref{def:catalogue}: a bubble is an oriented pair of words
$AUB$ and $AVB$ with
\[
 |U|,|V|\le b,\qquad U\ne V,\qquad
 m-K-b\le |A|,|B|\le m.
\]
As above, $AUB$ is the negative local word of the bubble and $AVB$ its
positive local word; $A$ and $B$ are its flanks. Both local words have
length in $[L,2m+b]$. Their simple de Bruijn paths meet only at their
two endpoints, and a rule has $s$ bubbles with disjoint vertex sets.
In particular, every edge of either path belongs to the support of the
bubble. We use these bounds on the flanks and on the lengths
throughout.

Recall the component cutoff $R\ge1$ of
Definition~\ref{d:first-event-def}: the test allows at most $R$ added
rules in one component of the rule--patch graph. Recall also the
number $\Lambda=16s^2b(R+1)$ of Section~\ref{sec:d-patches}, and put
\begin{equation}
 \Lambda_0=14sbR.
 \label{d:provenance-parameters}
\end{equation}
Both numbers bound the same two quantities, for different paths. Two
notions are needed to say which. An \emph{original letter} is a letter
of $x$, and a \emph{fresh letter} is a letter
inserted by an added rule (Definition~\ref{d:letter-graph}). A path in
the letter graph \emph{omits} a letter of $x$ when the position of the
letter lies between the positions of two letters of $x$ on the path,
and the letter is not on the path itself.
\begin{itemize}
\item $\Lambda_0$ bounds the fresh letters and the omitted letters on
any path of at most $3L$ letters. One patch accounts for at most $sbR$
of each, and such a path meets at most fourteen patches
(Lemma~\ref{d:local-budget}).
\item $\Lambda$ is the number of fresh letters, and of omitted
letters, that the strong condition (Definition~\ref{d:strong-source})
and the alignment lemma (Lemma~\ref{d:aligned}) allow on a path. The
paths compared in this section have at most $\Lambda_0+b$ of each.
Section~\ref{sec:d-witness} uses the full value
(Lemma~\ref{d:supplier-retention}).
\end{itemize}
We assume the following inequalities. They are sufficient for the
arguments below, and the parameter choice of
Lemma~\ref{d:parameters} satisfies them.
\begin{gather}
 L\ge b+2,\quad sbR\le L/4,\quad \Lambda_0\le L/2,
 \quad \Lambda_0+b\le L,\quad m-K-b>\Lambda_0,
 \label{d:local-inequalities}\\
 m\ge K+2\Lambda,\qquad
 L-\left\lceil\frac{L+b-2}{2}\right\rceil\ge K+2\Lambda.
 \label{d:overlap-inequalities}
\end{gather}
The inequalities~\eqref{d:local-inequalities} keep the interval of a
bubble between $L/2$ and $3L$ wide and put a letter of $x$ in each of
its flanks. The inequalities~\eqref{d:overlap-inequalities} make every
overlap that we compare long enough for the alignment lemma below.
The definitions of $\Lambda_0$ and $\Lambda$ also give
$\Lambda\ge\Lambda_0+b$.

\subsection{What the strong condition is for}\label{sec:d-strong}

A path in the letter graph is a sequence whose entries are of two
kinds: positions of $x$, and letters inserted by added rules. Each
entry carries a symbol, and the positions of $x$ occur in increasing
order. The sequence \emph{spells} the word formed by these symbols.
Two different sequences can spell the same word. For example, if $01$
occurs in $x$ at positions $3,4$ and again at positions $8,9$, then
the sequences $(3,4)$ and $(8,9)$ are different, and both spell the
word $01$.

Two arguments of this section compare two paths that spell the same
word, and both arguments need the two paths to have a letter of $x$ in
common. The first is in Section~\ref{sec:d-adding}. It joins two paths
along a part that both spell, and the common letter is where they are
joined. The second is in Section~\ref{sec:d-patch-proof}. It shows
that two bubbles with a common gram lie in one patch, and the common
letter is a position in both of their creation intervals.

To state what is needed, compare the two sequences entry by entry. In
every entry they carry the same symbol. We need that in at least one
entry they have the same position of $x$. The two short sequences of
the example do not: their first entries are $3$ and $8$, and their
second entries are $4$ and $9$. Lemma~\ref{d:aligned} in the next
subsection shows that two long sequences do.

For two substrings of $x$ of length at least $K$, this holds by
$K$-uniqueness, which says that substrings of length $K$ at different
starts are different words. Indeed, if two substrings spell the same
word, then so do their first $K$ entries, so the two substrings start
at the same position and are the same sequence of positions. A
sequence may also contain inserted letters and skip positions of $x$,
and then $K$-uniqueness is not enough. This is why $x$ is required to
be strong (Definition~\ref{d:strong-source}). A matching pattern has
$i_a\ne j_a$ for every $a$. So in a strong word, two lists of $K$
positions that spell the same word, each lying within a window of
$K+3\Lambda$ positions, have the same position in at least one entry.

The number $K$ of entries is the length at which $x$ must be unique.
The slack $3\Lambda$ is what Lemma~\ref{d:aligned} uses: of the
$K+2\Lambda$ entries that it inspects, up to $2\Lambda$ are an
inserted letter in one of the two sequences, and each sequence skips
at most $\Lambda$ positions of $x$.

\subsection{Letter sequences and alignment}

A path in the letter graph gives a sequence of letters, and this
sequence can be written down and compared with another one without the
graph, and without knowing the symbols of $x$. The alignment lemma
below is
stated for such sequences, and Section~\ref{sec:d-witness} uses them
to describe a rejected word.

\begin{definition}[Letter sequences]\label{d:token-word}
A \emph{letter sequence} is a sequence of original letters and fresh
letters in which the original letters occur in strictly increasing
order of position. The symbol of an original letter is read
from $x$, and a fresh letter carries its own specified symbol. The
\emph{spelling} of a letter sequence is the word formed by the
symbols of its letters. Its \emph{fresh count} is its number of fresh
letters. Its \emph{omission count} is the number of positions of $x$
strictly between the positions of its first and last original letters
that are not positions of its original letters; it is zero if the letter
sequence has fewer than two original letters.
\end{definition}

The next lemma is where the strong condition does its work. Two letter
sequences with the same spelling are compared letter by letter: the
\emph{offset} of a letter is its index in the letter sequence.

\begin{lemma}[Aligned positions]\label{d:aligned}
Suppose $x$ is strong. Let two letter sequences have the same
spelling, of length at least $K+2\Lambda$, and let each have fresh
count at most $\Lambda$ and omission count at most $\Lambda$. Then at
some common offset both have an original letter, at the same position
of $x$. That offset can be chosen among their first $K+2\Lambda$
offsets.
\end{lemma}

\begin{proof}
We show that otherwise the two letter sequences give a matching
pattern that $x$ satisfies.
Among the first $K+2\Lambda$ offsets, at most $2\Lambda$ have a fresh
letter in either sequence, so at least $K$ have an original letter in
both.
If at none of these offsets the two original letters have the same
position of $x$, choose $K$ of them in increasing order.
The two lists of positions found there are strictly increasing, differ
at every offset, and carry equal symbols, because the spellings
agree. In either sequence their extent is at most the number
$K+2\Lambda$ of inspected offsets plus its at most $\Lambda$ omitted
positions. They
form a matching pattern that $x$ satisfies, which is impossible for a
strong word.
\end{proof}

\subsection{The letter graph, lifts and gates}

\begin{figure}[htbp]
\centering
\begin{tikzpicture}[x=1.15cm,y=0.9cm,
  let/.style={draw,circle,minimum size=0.62cm,inner sep=0pt,font=\small},
  mk/.style={let,fill=black!25}]
  \node (dots1) at (0,0) {$\cdots$};
  \node[let] (a) at (1,0) {$\lambda_3$};
  \node[let] (b) at (2,0) {$\lambda_4$};
  \node[let] (c) at (3,0) {$\lambda_5$};
  \node[mk] (d) at (4,0) {$\lambda_6$};
  \node[let] (e) at (5,0) {$\lambda_7$};
  \node[let] (f) at (6,0) {$\lambda_8$};
  \node (dots2) at (7,0) {$\cdots$};
  \node[let,dashed] (y) at (4,1.3) {$y$};
  \draw[->] (dots1) -- (a);
  \draw[->] (a) -- (b);
  \draw[->] (b) -- (c);
  \draw[->] (c) -- (d);
  \draw[->] (d) -- (e);
  \draw[->] (e) -- (f);
  \draw[->] (f) -- (dots2);
  \draw[->,dashed] (c) -- (y);
  \draw[->,dashed] (y) -- (e);
  \draw[|-|] (0.7,-0.6) -- (3.3,-0.6) node[midway,below] {\small $A$};
  \draw[|-|] (3.7,-0.6) -- (4.3,-0.6) node[midway,below] {\small $U$};
  \draw[|-|] (4.7,-0.6) -- (6.3,-0.6) node[midway,below] {\small $B$};
  \node at (4,2.0) {\small $V$};
\end{tikzpicture}
\caption{One gate. The negative lift follows the original letters and
spells $AUB$, where $U$ is the single letter $\lambda_6$. The gate adds
the dashed bypass through the fresh letter $y$, which spells $V$, and
marks $\lambda_6$ (grey). The positive lift takes the bypass and spells
$AVB$. A later path that passes through $y$ between original letters omits
position $6$.}
\label{fig:gate}
\end{figure}
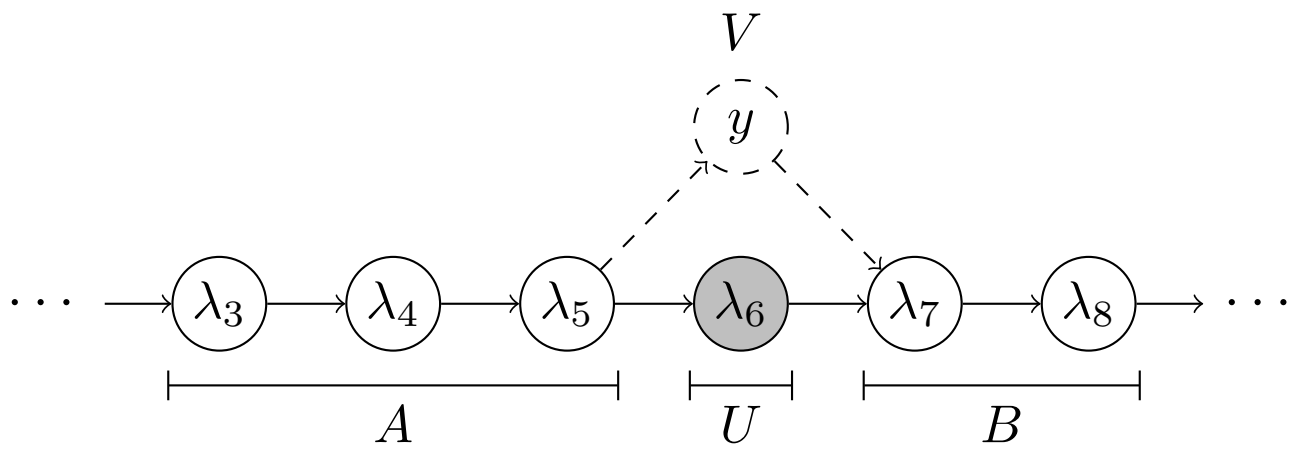

We now define the letter graph. Its paths are the letter sequences
that the construction uses. Adding a bubble changes the graph in one way:
it inserts a bypass that carries the replacement $V$ around the
removed letters $U$. Figure~\ref{fig:gate} shows an example.

\begin{definition}[Letter graph, lifts and gates]\label{d:letter-graph}
The \emph{letter graph} is a directed graph whose vertices are letters,
each carrying a symbol of $\Sigma$, together with two \emph{sentinels}
that carry no symbol. Initially it is the directed path
\[
 \lambda_0\to\lambda_1\to\cdots\to\lambda_{\ell-1}
\]
of the \emph{original letters}, where $\lambda_i$ carries the symbol of
$x$ at position $i$, with one sentinel before $\lambda_0$ and one after
$\lambda_{\ell-1}$. Equal symbols at different positions are different
vertices.

A \emph{lift} of a word is a directed path of letters in the letter
graph that spells it.

Let a bubble have local words $AUB$ and $AVB$, and let a lift of $AUB$
be given. Its \emph{gate} is the following addition to the letter
graph. Add a new directed path spelling $V$ from the vertex
immediately before the $U$ segment of the lift to the vertex
immediately after it. The interior vertices of this new path are
\emph{fresh letters}; the identity of a fresh letter is given by the
bubble that inserted it and its offset in $V$. If $U$ or $V$ is empty, its
segment is a single edge. \emph{Mark} the original letters in the $U$
segment. Every old vertex and every old edge is kept.

The given lift of $AUB$ is the \emph{negative lift} of the gate. The
path that follows the negative lift through $A$, then the new path
through $V$, then the negative lift through $B$, is its
\emph{positive lift}; it spells $AVB$.
\end{definition}

The letter graph begins as a single path, and every gate adds a bypass
around at most $b$ letters. The next lemma says what the paths of the
graph look like after any number of gates. They still go through the
original letters in increasing order of position. An original letter
that no gate has marked lies on every path between the two sentinels,
so a path can omit only letters that some gate has marked. And a path
has few fresh letters, and omits few original letters, when there are
few gates.

\begin{lemma}[Paths in the letter graph]\label{d:dag}
After any finite sequence of gates the following hold.
\begin{enumerate}
\item The letter graph is acyclic, every vertex is on a path between
the sentinels, and the positions of the original letters on any path
strictly increase.
\item Every unmarked original letter is on every path between the
sentinels. Consequently, a path omits only marked letters.
\item The number of fresh letters on a path is at most $b$ times the
number of gates. So is the number of original letters that the path
omits.
\end{enumerate}
\end{lemma}

\begin{proof}
We argue by induction on the number of gates.

\emph{Acyclicity and order.}
A gate joins two vertices that are already connected in the forward
direction, and its interior is fresh. A cycle using the new path would
give a reverse old path between its endpoints and thus an old cycle.
Both endpoints, and hence every new vertex, lie on a path between the
sentinels. A path visiting $\lambda_j$ before $\lambda_i$ with $j>i$ would
close a cycle with the path of original letters from $\lambda_i$ to
$\lambda_j$, which is kept.

\emph{Unmarked letters.}
Take a path between the sentinels and replace its traversal of a new
gate by the $U$ segment of the negative lift of that gate. The result
is an old directed walk and, by acyclicity, an old path. By induction
it contains all
original letters that were unmarked before the gate. Returning to the
new path can remove only the original letters in $U$, which have just
been marked. This proves that every unmarked original letter is on
every path between the sentinels. Now take any path, and consider its
part between its first and last original letters. Extend this part by
the path of original letters to the two sentinels; the resulting
directed walk is again a path, and it runs between the sentinels. A
letter that the given path omits lies between its first and last
original letters and is not on the extended path, so it is marked.

\emph{Counts.}
A gate inserts at most $b$ fresh letters and marks at most $b$
original letters, because $|U|,|V|\le b$. A path cannot repeat a
vertex, and by the second assertion it omits only marked letters.
\end{proof}

By the first assertion, the letters along a path form a letter
sequence. We speak of the fresh count and the omission count of a
path accordingly. The third assertion bounds both counts by $b$ times
the number of gates.

Each gate will be assigned an interval of positions of $x$. These are
the creation intervals that Section~\ref{sec:d-patches} merges into
patches.

\begin{definition}[Creation intervals]
\label{d:creation-interval}
Suppose that both flanks of the negative lift of a gate contain
original letters. The \emph{creation interval} of the gate is the
closed interval of positions of $x$ from the first to the last
original letter of its negative lift. The positive lift has the same
first and last original letters.

The creation interval of a bubble is that of its gate. The patches
are formed from the creation intervals as in
Definition~\ref{d:patches}. A fresh letter is \emph{owned} by the
patch that contains the creation interval of its gate.
\end{definition}

The original letters that a gate marks lie in the $U$ segment of its
negative lift, between the two flanks. So they lie in the creation
interval of the gate.

The next lemma says that fresh letters keep the order of the patches
that own them. Along any path, fresh letters owned by different
patches appear in the left-to-right order of those patches, and a
fresh letter comes after the original letters to the left of its patch
and before those to the right.

\begin{lemma}[Ownership]\label{d:ownership}
Suppose that, after a finite sequence of gates, both flanks of every
negative lift contain original letters.
\begin{enumerate}
\item Every fresh letter $y$ has \emph{brackets}: positions $i<j$ in
the creation interval of its gate with a directed path from $\lambda_i$
through $y$ to $\lambda_j$.
\item On any path, fresh letters owned by different patches occur in
the left-to-right order of those patches.
\item A fresh letter has the same order relative to every original
letter outside its owner patch: on any path it comes after the
original letters to the left of the patch and before those to the
right.
\end{enumerate}
\end{lemma}

\begin{proof}
The first and last original letters of a negative lift are in its
flanks, so the gate does not mark them and they remain on its positive
lift. They give the required brackets of every new fresh letter. Gates
only add vertices and edges, so these directed paths persist.

For the second assertion, let a patch $I$ lie to the left of a
disjoint patch $J$, and let $y$ and $y'$ be fresh letters owned by $I$
and by $J$. Concatenate the path from $y$ to its right bracket, the
path of original letters from there to the left bracket of $y'$, and
the path from that bracket to $y'$. This is a directed walk from $y$
to $y'$. A path that visits $y'$ before $y$ would create a cycle,
contrary to Lemma~\ref{d:dag}. The same argument with an original
letter in place of $y$ or of $y'$ proves the last assertion.
\end{proof}

\subsection{The local budget}

A rule is added by giving a gate to each of its $s$ bubbles. The
procedure that chooses the negative lifts is given in the next
subsection; here we need only that every bubble of every added rule
has a gate with a creation interval. The \emph{negative lift} and the
\emph{positive lift} of such a bubble are those of its gate.

Recall the rule--patch graph of Definition~\ref{d:rule-patch-graph}: a
bubble lies in the patch that contains the creation interval of its
gate. The two lifts of a bubble spell its two local words, so the
gram support of a patch is the set of grams on the negative and
positive lifts of the bubbles that lie in it.

Lemma~\ref{d:dag} bounds the fresh and omission counts of a path by
the total number of gates, which can be large. For a short path a
much better bound holds, as long as every component of the rule--patch
graph is small. The bound does not depend on how many components
there are.

\begin{lemma}[Local budget]\label{d:local-budget}
Suppose every component of the rule--patch graph has at most $R$
added rules and every creation interval has width at least $L/2$.
Then every path of at most $3L$ letters in the letter graph has fresh
count at most $\Lambda_0$ and omission count at most $\Lambda_0$,
independently of the total number of components.
\end{lemma}

\begin{proof}
We bound what one patch can contribute and then count the patches
that a short path can meet.

\emph{One patch.}
A patch contains the creation intervals of at most $sR$ gates, since
all the added rules with a bubble in it lie in one component. A gate
inserts at most $b$ fresh letters and marks at most $b$ original
letters, all inside its creation interval. The patch therefore owns at
most $sbR$ fresh letters and contains at most $sbR$ marked original
letters. Its width is at least $L/2$, because it contains a creation
interval.

\emph{Patches met by a path.}
Say that a path \emph{encounters} a patch if it contains an original
letter of the patch or a fresh letter owned by it.
Lemma~\ref{d:ownership} puts the encounters along the path in the
left-to-right order of the patches. Call a patch \emph{intermediate}
if it lies strictly between the first and the last encountered patch.
The path contains every unmarked original letter of an intermediate
patch. To see this, extend the path at both ends to a path between the
sentinels, going through the brackets of an endpoint if that endpoint
is a fresh letter. By the second assertion of Lemma~\ref{d:dag}, the
extended path contains every unmarked original letter. The two
extensions stay on their respective sides of an intermediate patch, so
the unmarked original letters of that patch are on the path we started
with. Each intermediate
patch therefore supplies at least $L/2-sbR\ge L/4$ letters,
by~\eqref{d:local-inequalities}. A path of at most $3L$ letters has
at most twelve such patches and two boundary patches. Their fresh
letters number at most $14sbR=\Lambda_0$.

\emph{Omitted letters.}
Every original letter that the path omits is marked, by
Lemma~\ref{d:dag}, and belongs to a patch in this same range. The path cannot skip a whole additional
patch: such a patch has an unmarked original letter, and the second
assertion of Lemma~\ref{d:dag} would force an encounter. Thus the
omission count is also at most $14sbR$.

The argument includes paths with no original letters: such a path
cannot cross an intermediate patch, because that patch contains an
unmarked original letter. No upper bound on the width of a patch was
assumed.
\end{proof}

\subsection{Adding one rule}\label{sec:d-adding}

We now fix how the negative lifts of a new rule are chosen. The
choice must be deterministic, so that the test gives every word one
label, and it must be recoverable from a short description, so that a
rejected word can be compressed. We first explain why a lift exists
and then give the rule that selects one.

\paragraph{Splicing two lifts.}
Let $x$ be strong. Suppose that a suffix of the word spelled by one
lift equals a prefix of the word spelled by another. Call this common
part the \emph{overlap}, and suppose that it has length at least
$K+2\Lambda$ and that the two subpaths that spell it have fresh count
and omission count at most $\Lambda$. By
Lemma~\ref{d:aligned} they share an original letter at the same offset
of the overlap. \emph{Splice} them: follow the first lift up to and
including this letter, and continue along the second lift strictly
after it. The resulting walk spells the two words joined along their
overlap, since the two lifts spell the same symbols on the overlap. A
repeated vertex would give a directed cycle, so the walk is a
path. In particular, a word whose grams all have known lifts can be
lifted one gram at a time whenever its overlaps of length $m$ obey
these bounds. This shows that lifts exist. It does not single one out.

\paragraph{The dictionary.}
We keep a \emph{dictionary} that gives one lift, its
\emph{dictionary lift}, to each gram that occurs in $x$ or on a lift
of a bubble of an added rule. If the gram occurs in $x$, its
dictionary lift is that occurrence, which is unique because $x$ is
$K$-unique. Otherwise it is the first occurrence of the gram on the
lifts of the bubbles, where occurrences are ordered by added rule,
then by bubble, then by orientation (negative or positive), and then
by offset along the lift.

A negative local word has length at most $2L+b-2$. Three windows of
length $L$, at its start, its middle and its end, therefore cover it,
and consecutive windows overlap enough to be spliced. The
procedure lifts these three windows and splices them.

\begin{definition}[Adding a rule]\label{d:add-rule}
Let $\rho$ be a kernel rule that is exposed on the span of the rules
already added, at $v=R_L(x)$, and lies outside this span. To
\emph{add} $\rho$, do the following.
\begin{enumerate}
\item For each bubble of $\rho$, let $h$ be the length of its negative
local word. Take the \emph{selected windows} of this word: its
subwords of length $L$ at the offsets
\begin{equation}
 0,\qquad \left\lfloor\frac{h-L}{2}\right\rfloor,
 \qquad h-L,
 \label{d:selected-offsets}
\end{equation}
without repetitions. Read the dictionary lifts of these grams and
splice them in this order, always at the \emph{first} original letter
that the two lifts share at the same offset of their overlap. Store
the \emph{references}, that is, which dictionary lifts were read, and
store the resulting path. It will be the negative lift of the bubble.
\item Carry out the first step for all $s$ bubbles of $\rho$ in the
letter graph as it was before $\rho$.
\item Only then add the $s$ gates, each along the path stored for its
bubble, which is thus its negative lift, and store the positive lifts.
\item Update the dictionary, with the order of occurrences given
above.
\item Form the creation intervals of the new gates, merge intersecting
intervals into patches, and update the rule--patch graph.
\end{enumerate}
\end{definition}

A reference is thus either an occurrence in $x$ or an occurrence on
a lift of an earlier bubble. In the second case we call the
earlier bubble a \emph{supplier} of the new bubble.

Rules are added one at a time, each as in
Definition~\ref{d:add-rule}, up to and including the first event
(Definition~\ref{d:first-event-def}).

The next proposition shows that the procedure never gets stuck and
that the lifts it stores are short and have small counts. These bounds
feed the local budget for the next rule, so the proof is an induction
on the added rules.

\begin{proposition}[Selected lifts and their intervals]
\label{d:selected-replay}
Let $x$ be strong. Add rules as in Definition~\ref{d:add-rule}, each a
kernel rule that is exposed on the span of the earlier added rules and
lies outside that span, up to and including the first event. Then the
following hold for every added rule, including the rule of the first
event.
\begin{enumerate}
\item The procedure is well defined: every selected window has a
dictionary lift, and every splice finds a shared original letter.
\item Every bubble of the rule has a creation interval, and its width
is in $[L/2,3L]$.
\item Every negative lift has fresh count and omission count at
most $\Lambda_0$, and every positive lift has these counts at
most $\Lambda_0+b$. The same bounds hold for their subpaths.
\item \emph{Replay}, that is, running the procedure again from its
recorded references, gives identical lifts and intervals.
\end{enumerate}
\end{proposition}

\begin{proof}
Initially there are no gates and no patches. Suppose the claimed
properties hold before a new rule is added, and that no event has
occurred. Then every component of the rule--patch graph has at most
$R$ added rules and every creation interval has width at least $L/2$,
so Lemma~\ref{d:local-budget} applies to the letter graph as it is
before the new rule. We call this the old graph.

\emph{Every negative gram has a dictionary lift.}
Let $W$ be the span of the rules added so far, and let the new rule
apply at the zero-one vector $u\in R_L(x)+W$. A negative gram $g$ of
the new rule satisfies $u_g=1$. If $g$ does not occur in $x$, then
$(u-R_L(x))_g=1$, so $g$ is in the support of a rule
added earlier and hence on a lift of one of its bubbles. Every gram of
every negative
local word therefore has a dictionary lift. This uses only that the
rule is
exposed on $W$; it does not use a word with spectrum $u$, and there
need not be one.

\emph{Every splice succeeds.}
Consecutive selected windows have an overlap of length at least
$L-\lceil(L+b-2)/2\rceil$, since $h\le2L+b-2$. The selected
windows, and each intermediate spliced path, have at most $h<3L$
letters; here we use $L\ge b+2$. They are paths in the old graph, so
they and their subpaths have fresh count and omission count at most
$\Lambda_0\le\Lambda$ by Lemma~\ref{d:local-budget}.
Equations~\eqref{d:overlap-inequalities} and Lemma~\ref{d:aligned}
then justify each splice. One might expect the counts of a spliced
path to be the sum of the counts of its two parts. This is not needed:
the path produced by the first splice is itself a path of fewer than
$3L$ letters in the old graph, so the bound used at the second splice
follows anew from Lemma~\ref{d:local-budget}.

\emph{Widths and counts.}
The negative lift has $h$ letters, of which at most $\Lambda_0$
are fresh. Each flank has more than $\Lambda_0$ letters
by~\eqref{d:local-inequalities}, so it contains an original letter,
and the bubble has a creation interval. The lift has at least
$h-\Lambda_0$ original letters and omits at most $\Lambda_0$ original
letters. Its creation
interval therefore has width between $L-\Lambda_0$ and
$2L+b-2+\Lambda_0$, hence in $[L/2,3L]$
by~\eqref{d:local-inequalities}. Lemmas~\ref{d:dag}
and~\ref{d:ownership} apply to the gate, and its positive lift has the
same first and last original letters.
Relative to the negative lift, the positive lift introduces at most
$b$ fresh letters and omits at most $b$ further original letters. Its
two counts are at most $\Lambda_0+b$. Taking a subpath cannot increase
either count.

\emph{The order of the steps.}
All negative lifts of the new rule are computed before any of its
gates is added, so the cutoff $R$ for the old graph justifies every
use of Lemma~\ref{d:local-budget}. The gates can then be added one
after another along their negative lifts, which are still present. If
the new rule is not the first event, every component again has at
most $R$ added rules and every creation interval has width at least
$L/2$, so the induction continues. If it is the first event, we keep
the bounds just proved, which hold at the time each lift was created.
After the event a component may have more than $R$ rules, so
Lemma~\ref{d:local-budget} need not apply to the new graph. It is not
needed there, because no rule is added after the event.

\emph{Replay.}
The identities of the letters, the prescribed window offsets, the
recorded references, and the rule of splicing at the first shared
original letter determine every splice. The symbols of $x$ are used to
verify spellings; they are not used to choose among letters. Replay
uses the same references. It does not select other lifts or rebuild a
different dictionary. It therefore gives the same lifts and intervals,
by induction on the order in which the rules were added.
\end{proof}

\subsection{Patches have disjoint gram supports}
\label{sec:d-patch-proof}

We now prove Lemma~\ref{d:patch-support}, which
Section~\ref{sec:d-parity} stated and used. Recall its setting: $x$ is
strong, rules are added as in Proposition~\ref{d:selected-replay}, and
the lemma holds after each rule is added, including the rule of the
first event. Property (P1) says that two patches share no gram,
and property (P2) that every bubble of every rule in the span of the
added rules sits inside a single patch. The second concerns all rules
in the span, also those that were never exposed and never added.

\begin{proof}[Proof of Lemma~\ref{d:patch-support}]
The proof compares two occurrences of the same word of length $m$ on
lifts of bubbles, and uses Lemma~\ref{d:aligned} to find a position of
$x$ common to the creation intervals of these bubbles. Step~1 gives
(P1), and Steps~2 and~3 give (P2).

\emph{Step 1: a common word of length $m$ puts two bubbles in one
patch.}
Choose occurrences of two equal de Bruijn vertices, that is, of two
equal words of length $m$, on lifts of bubbles of added rules. By
Proposition~\ref{d:selected-replay} their fresh and omission counts
are at most $\Lambda_0+b\le\Lambda$; these are the bounds from the
time the lifts were created, and they hold even if a first event has
just occurred. Since $m\ge K+2\Lambda$
by~\eqref{d:overlap-inequalities}, Lemma~\ref{d:aligned} supplies an
original letter common to the two occurrences. Every original letter
on a lift of a bubble belongs to the creation interval of its gate. The
two creation intervals intersect and are therefore in the same patch.
Equal grams give the same conclusion, either directly or through one
of their two endpoint words of length $m$. So a gram cannot lie on the
lifts of bubbles in two different patches. This is (P1).

\emph{Step 2: a bubble supported on the added rules lies in one
patch.}
Take a bubble in the sense of Definition~\ref{def:catalogue} such that
every gram on its two de Bruijn paths lies in the support of some
added rule. It need not be a bubble of an added rule. We show that its
two paths are contained in the gram
support of one patch. For each gram on one of its paths, choose an
occurrence on a lift of a bubble of an added rule; there is
one, because the two lifts of a bubble spell its two local words.
Two consecutive grams of the path share a word of length $m$, so the
occurrences chosen for them contain equal words of length $m$. By
Step~1 the bubbles of these two occurrences lie in the same patch. So
all the occurrences chosen along the path belong to bubbles of one
patch, and the path is contained in the gram support of that patch.
The two paths of the bubble begin with the same word of length $m$,
so by Step~1 again the patch is the same for both. The chosen
occurrences need not be dictionary lifts;
Lemma~\ref{d:aligned} applies to every occurrence on a lift of a
bubble.

\emph{Step 3: rules in the span.}
If a rule lies in the span of the added rules, its support is
contained in the union of their supports. Its bubbles have disjoint
paths, and each gram on a path has coefficient $1$ or $-1$ in the
rule, so every gram on the paths of each of its bubbles lies in this
union. Step~2 applies to each bubble separately. This is (P2).
\end{proof}

\section{The first event and its witness}
\label{sec:d-witness}

The test of Section~\ref{sec:d-parity} rejects a word when adding
rules reaches a first event (Definition~\ref{d:first-event-def}). This
section turns the first event into a \emph{witness} that
Section~\ref{sec:d-compression} can use to compress the word. It
delivers three things.
\begin{itemize}
\item The witness consists of the rule of the first event and the
components of the rule--patch graph that this rule touches. Its graph
is the rule--patch graph of these rules after the event. It includes
the rule of the first event, and it is connected. The witness has a
bounded number $d$ of rules, and its graph has $(s-1)d+1-g$ patches,
where $g$ is its number of independent cycles, that is, its number of
edges minus its number of vertices, plus one
(Proposition~\ref{d:first-event}).
\item The witness can be replayed on its own: it already contains
every earlier bubble from which one of its bubbles copied letters
(Lemma~\ref{d:supplier-retention}).
\item Apart from one position of $x$ for each patch, the witness has a
description taken from a small explicit set
(Proposition~\ref{d:grammar}).
\end{itemize}
Throughout, $x$ is strong, rules are added as in
Definition~\ref{d:add-rule}, and the parameters and inequalities of
Section~\ref{sec:d-provenance} are in force. The patches of a witness
are always taken as they are after the rule of the first event has
been added.

\subsection{The witness and its counts}

Consider the rule of the first event, the \emph{new} rule. Call a
patch or a component of the rule--patch graph \emph{old} if it is one
just before the new rule is added. A creation interval of the new rule
\emph{meets} an old patch if the two intersect, and the new rule
\emph{touches} an old component if one of its creation intervals meets
a patch of that component. Adding the new rule joins the components
that it touches into one. Since creation intervals are at most $3L$
wide and old patches are at least $L/2$ wide, the new rule touches
only a bounded number of old components. This bounds the size of what
must be kept.

\begin{proposition}[First-event witness]\label{d:first-event}
At the first event, keep the new rule and every old component of the
rule--patch graph that the new rule touches. This is the
\emph{first-event witness}. Its rule--patch graph, taken after the new
rule has been added, is connected and consists of $d$ linearly
independent added rules, $c$ patches, and $sd$ edges, where
\begin{equation}
 d\le D=8sR+1,\qquad 0\le g\le10s,\qquad
 c=(s-1)d+1-g.
 \label{d:first-event-counts}
\end{equation}
Here $g$ is the number of independent cycles of this graph: its number
of edges minus its number of vertices, plus one. Either $g=0$ and
$d>R$, or $g\ge1$. Parallel edges count as distinct edges.
\end{proposition}

\begin{proof}
We bound the number of old components that the new rule touches, then
compute $g$ from the change in the numbers of vertices and edges.

\emph{The number of rules.}
A new creation interval has width at most $3L$, by
Proposition~\ref{d:selected-replay}. Among the disjoint old patches
that it meets, all but the first and the last are contained in it.
Since each old patch has width at least $L/2$, at most six are
contained, and it meets at most eight. The $s$ new intervals therefore
meet at most $8s$ old patches, and the new rule touches at most $8s$
old components. All touched components are joined to the new rule. This
holds also when the new intervals are disjoint from one another, since
the bubbles they belong to are all bubbles of that rule. Each old
component has at most $R$ added rules, because no event occurred
before. Keeping all these components gives $d\le8sR+1$.

\emph{The number of cycles.}
Let $\tau$ be the number of touched old components, let
$\mu\le8s$ be the number of old patches merged with new intervals,
and let $j\ge1$ be the number of resulting patches that contain a new
interval. The old components are trees, because no cycle occurred
before. Adding the new rule adds $s$ edges and one rule vertex, and
changes the number of patch vertices by $j-\mu$. A forest of $\tau$
trees has $\tau$ more vertices than edges, so the connected result has
\[
 g=s+\mu-j-\tau\le9s\le10s.
\]
This also covers a first rule that touches nothing, where
$\tau=\mu=0$ and $g=s-j$.

\emph{The number of patches.}
Every kept rule keeps all $s$ of its bubbles, so the graph has $sd$
edges and $d+c$ vertices. The identity $g=sd-(d+c)+1$ gives the
formula for $c$. At the first event either a cycle has appeared, or
the new graph is a tree with more than $R$ added rules.

\emph{Independence.}
The kept rules are linearly independent because they are a subset of
the added rules, each of which was outside the span of the rules added
before it.
\end{proof}

\subsection{The witness contains its suppliers}

Recall from Definition~\ref{d:add-rule} that the negative lift of a
new bubble is spliced from dictionary lifts of its selected windows,
and that a dictionary lift is either an occurrence in $x$ or an
occurrence on a lift of an earlier bubble, a supplier. We call the new
bubble a \emph{consumer} of its suppliers.

To replay the witness from $x$ we need the lifts of all its
suppliers, of their suppliers, and so on. A supplier could belong to
a rule added long before. The next lemma shows that it nevertheless
lies in the same component as its consumer, so keeping whole
components already keeps it. No further rules are needed.

\begin{lemma}[Supplier retention]\label{d:supplier-retention}
\begin{enumerate}
\item Every supplier of a bubble of a rule in the first-event witness
lies in the patch of that bubble and belongs to a rule in the witness.
The same holds for every supplier of a supplier, recursively.
\item Replaying the rules of the witness in the order in which they
were added, starting from the path of original letters of $x$,
reproduces the lifts of their bubbles and the patches of the witness.
\item The gates of the rules of the witness insert at most
$sbd\le\Lambda$ fresh letters and mark at most $sbd\le\Lambda$
original letters in total. In particular, the fresh count and the
omission count of every path in the letter graph of the replayed
witness are at most $sbd$.
\end{enumerate}
\end{lemma}

\begin{proof}
We show that a supplier and its consumer have creation intervals with
a common position, and then follow the components as rules are added.

\emph{A supplier meets its consumer.}
Take a selected window of the consumer whose dictionary lift was read
from a supplier. Compare this occurrence of the gram on a lift of the
supplier, a
path of $L$ letters, with the corresponding subpath of $L$ letters of
the negative lift of the consumer. They spell the same
gram, and both have the fresh and omission counts of
Proposition~\ref{d:selected-replay}, which are at most
$\Lambda_0+b\le\Lambda$. A gram has length $L\ge K+2\Lambda$, so
Lemma~\ref{d:aligned} gives an original letter on both paths. Its
position lies in both creation intervals, so the supplier and its
consumer lie in one patch. The creation interval of the
consumer therefore meets the patch of the supplier, and the whole old
component of the supplier is joined to the component of the consumer.
A splice may have used an original letter that a later splice
discarded. This does not matter: the comparison here is with the
negative lift, which is the result of all the splices, and not
with an intermediate path.

\emph{Components.}
Whenever a rule is added, all its suppliers thus become members of
its component. Afterwards components only merge. At the first event,
the kept components contain all suppliers of their rules, and
induction backwards along the order of addition keeps every earlier
supplier as well. Patches also only merge, so a supplier of a supplier
lies in the same patch as the bubble we started with.

\emph{Replay.}
A negative lift uses only its references to $x$ and the lifts
that its references name, while a positive lift uses in addition its
own gate. Induction on the order in which the kept rules were added
therefore reproduces both lifts after the other rules are removed.
Removing rules renumbers the remaining ones, and with them the fresh
letters, which are named by the bubble that inserted them. A
consistent renaming does not change the first shared original letter
of a splice or any interval of positions.

\emph{Counts.}
The kept rules have $sd$ gates. A gate inserts at most $b$ fresh
letters and marks at most $b$ original letters, because
$|U|,|V|\le b$. So the gates insert at most $sbd$ fresh letters and
mark at most $sbd$ original letters, and by Lemma~\ref{d:dag} every
path has fresh count and omission count at most $sbd$. Since
$d\le D=8sR+1$ by Proposition~\ref{d:first-event},
\[
 sbd\le sb(8sR+1)\le16s^2b(R+1)=\Lambda .
\]
\end{proof}

\subsection{Short descriptions and backward slices}

Section~\ref{sec:d-compression} writes down a witness and recovers it.
The description has two parts: positions of $x$, which are expensive,
and everything else, which must come from a small set. This subsection
shows that one position for each patch suffices, and bounds the number
of possibilities for the rest.

\paragraph{One anchor for each patch.}
A patch of the witness is a connected union of at most $sd$ creation
intervals of width at most $3L$, so its width is at most $3sdL$. A
reference to $x$ names a window of $x$. That window shares an original
letter with the corresponding subpath of the negative lift of
its consumer, by the first step of the proof of
Lemma~\ref{d:supplier-retention}, applied to the occurrence in $x$ in
place of a supplier. It therefore extends at most $L$ beyond the
creation interval of the consumer. Thus all references to $x$ that
belong to one patch can be specified by one absolute position, the
\emph{anchor} of the patch, and offsets of size $O(sdL)$. We take the
anchor to be the leftmost start of a creation interval in the patch.

\paragraph{Histories and slices.}
The \emph{history} of a witness is the list of its rules in the order
of their addition, with the local words and the references of each of
their bubbles. By Lemma~\ref{d:supplier-retention}, replaying the
history reproduces the lifts and the patches. The
compressor does not always need the whole witness. Sometimes it needs
only some of its bubbles, together with what is required to replay
them.

\begin{definition}[Backward slices and active positions]
\label{d:backward-slice}
Select some bubbles of the witness, and call them the \emph{final}
bubbles. The \emph{backward slice} that ends in them consists of the
final bubbles and their suppliers, kept recursively. A slice
\emph{ends in} a set of rules if its final bubbles are the bubbles of
these rules, which are then its \emph{final rules}. A rule that is not
a final rule is not kept as a rule: only those of its bubbles that
belong to the slice are kept. The positions of $x$ that appear in the
final bubbles are called \emph{active}, even if the suppliers use
other positions.
\end{definition}

A slice thus keeps less than the witness. The bubbles of a rule that
is not final serve only to locate the final bubbles, through their
lifts. The slice does not keep the other bubbles of such a
rule, and it does not keep the facts that hold for the rule in the
witness: that it is a rule of the catalogue, that it lies in the
kernel of $H$, and that it was exposed when it was added.
Section~\ref{sec:c-setting} lists what the counts of
Section~\ref{sec:d-compression} keep and what they leave out.

\paragraph{Replay descriptions.}
A history, or a slice, is written down as a list of \emph{entries},
one for each of its bubbles, in the order in which the bubbles were
added. The entry of a bubble gives the index of its rule and the index
of its patch, the lengths of its two flanks, the words $U$ and $V$,
and up to three references in the order~\eqref{d:selected-offsets}. A
reference is null, or a start in $x$ relative to the anchor of the
patch, or the index of an earlier bubble with an orientation and an
offset along the lift. For a slice, the list also says which bubbles
and which rules are final. We call this list a \emph{replay
description}.

A replay description does not contain the anchors. Together with the
anchors it determines the history: the references say which lifts are
read, and the rule of splicing at the first shared original letter
then fixes every splice. The rule--patch graph can be read from the
two indices in each entry. Every entry is one edge of it, so parallel
edges are kept.

\begin{proposition}[Replay descriptions]\label{d:replay-grammar}\label{d:grammar}
The replay descriptions of the histories of first-event witnesses and
of their backward slices form an explicit finite set. A description
has at most $E=sD$ entries.
\begin{enumerate}
\item The number of descriptions is at most
\begin{equation}
 \Gamma(\ell)=(E+1)\bigl(100(E+1)(L+1)\bigr)^{20E}q^{4bE}.
 \label{d:Gamma}
\end{equation}
For a witness with $d$ added rules the same formula with $E=sd$ gives
a bound $\Gamma_d$, and its description costs
$O_{t,b}(d\log_q(dL)+d)$ symbols.
\item A slice ending in one bubble needs one anchor. A slice ending in
a chosen set of rules needs only the anchors of the patches that
contain the bubbles of these rules, even if its suppliers belong to
many more rules.
\item The lifts of these descriptions are reconstructed without
reading any symbol of $x$, each as a letter sequence
(Definition~\ref{d:token-word}): the positions of its original letters
and its fresh letters. The negative local word of a final bubble
has distinct increasing positions of $x$, at most $\Lambda$ fresh
letters, and length at least $L$. In particular it has at least
$L-\Lambda$ active positions. A chosen set of $r$ final rules uses at most
$sr(2L+b)$ active positions.
\end{enumerate}
\end{proposition}

\begin{proof}
We count the values of one entry, and then treat slices and the
reconstruction of the lifts.

\emph{Counting.}
For the references to $x$, signed relative starts in $[-8EL,8EL]$
suffice, including for the windows of $x$ that extend beyond a patch.
Indices of earlier bubbles are at most $E$, and offsets along a lift
are at most $3L$. Set $Q=100(E+1)(L+1)$. Each reference has at most
$Q$ possible values: a reference to $x$ has at most $16EL+1$ values,
and a reference to a supplier at most $2E(3L+1)$. Each of the two
indices, the two flank lengths, and the lengths of $U$ and $V$ has at
most $Q$ choices as well. Three references, these six fields, and the
flags that mark final bubbles and final rules fit within $Q^{20}$ per
entry. The symbols of $U$ and $V$ have at most $q^{2b}$ values per
entry; $q^{4b}$ is a convenient larger allowance. There are $E+1$
possible numbers of entries. Multiplication proves~\eqref{d:Gamma}. A
list with invalid indices, lengths or letter sequences, or with active
positions outside $x$, is not a description and is rejected.

\emph{Slices.}
By Lemma~\ref{d:supplier-retention}, every kept supplier of a given
bubble is in the patch of that bubble. Hence a slice uses only the
patches of its selected bubbles. After the omissions, the union of the
intervals of a slice within one patch need not be connected. All its
references still lie in the interval of width $3EL$ of the patch as it
is in the witness, so it needs no further anchors. The anchor of that
patch can be kept even if the entry that attains it was omitted.
Reindex the remaining entries in the order of addition, translating
their references. At most $E$ entries remain, and the same format and
offset bounds apply.

\emph{Lifts.}
Start with the positions of $x$ at each reference to
$x$, copy the subpath of an earlier lift at each reference to a
supplier, and then splice by the identity of
the letters. Fresh letters carry the symbols fixed in the entry of the
bubble that inserted them. This constructs the lifts without
asking for any symbol of $x$. In a witness, the positions of $x$ along
each lift are distinct and increasing, by Lemma~\ref{d:dag}. The
negative local
word of a final bubble has at least $L-\Lambda$ original letters by
Proposition~\ref{d:selected-replay}; its positive local word uses
only original letters already in the negative one. Summing the lengths
of the negative local words, each at most $2L+b-2$, over $s$ bubbles
in each of $r$ final rules gives the last bound.

\emph{Length of the description.}
The claim on the number of symbols follows on taking logarithms
in~\eqref{d:Gamma} with $E=sd$, for fixed $t,b,q$.
\end{proof}

\section{Compressing rejected words}\label{sec:d-compression}

This section proves that every rejected word of length $\ell$ has a
\emph{compressed form} of length $\ell-1$: a word from which it can be recovered
(Proposition~\ref{d:compressor}). The idea is the symbol balance of
Section~\ref{sec:ov-count}. A first event gives a witness with $d$
added rules on $c$ patches. Recording one position of $x$ for each
patch costs $c\log_q\ell$ symbols. Each added rule lies in the kernel of
the hash $H$, and this lets one of its bubbles be written with about
$\log_qP$ fewer symbols (Section~\ref{sec:ov-compress}), so the
witness should save about
\[
   d\log_qP-c\log_q\ell
\]
symbols, up to the cost of its replay description. The work of the
section is to realize this saving by an explicit reversible map, for
every rejected word.

Section~\ref{sec:ov-compress} described three devices, starting with
peeling. Here the families and the balanced hash come first, because
the peeling lemma uses them.
Sections~\ref{sec:c-families} and~\ref{sec:c-balance} group the
possible bubbles into families and define what it means for $H$ to be
balanced on them. Section~\ref{sec:c-small} treats families too small
for the balance to help. Section~\ref{sec:c-peeling} peels the witness
and collects the saving of every peeled rule.
Sections~\ref{sec:c-rank} to~\ref{sec:c-exceptions} treat what peeling
leaves and the words rejected before any first event; all of these are
rare, and a word in a rare set is written by an address, a variant of
its rank in the set.
Section~\ref{sec:c-hash} chooses one hash $H$ that serves all these
purposes, Section~\ref{sec:c-parameters} fixes the parameters, and
Section~\ref{sec:c-compressor} assembles the compressor.

\subsection{Setting, and what the witness provides}
\label{sec:c-setting}

Throughout this section $t\ge2$, $b\ge1$, and $q\ge2$ are fixed, and
$s=2t$. The hash is a linear map
\[
 H:\mathbb F_3^{\Sigma^L}\longrightarrow\mathbb F_3^\theta,
 \qquad P=3^\theta;
\]
the coordinates of its domain are indexed by the $L$-grams.
Lemma~\ref{d:parameters} will choose all parameters. It takes
$P\ge \ell^{s-1}L^A$ for a large constant $A$, and until then $A$ is any
positive number. Recall from
Sections~\ref{sec:d-patches} and~\ref{sec:d-witness} that
\[
 D=8sR+1,\qquad \Lambda=16s^2b(R+1),
\]
and put $G=10s$. Here $R$ is the bound on the number of rules in a
component before a first event, $D$ bounds the number of added rules
in a witness, $G$ bounds its number of independent cycles, and
$\Lambda$ bounds the number of fresh letters in its history. All
orders and tie rules used below are fixed independently of the input
word.

We recall exactly what the earlier sections provide. A \emph{bubble}
is one local change of a rule. It consists of a negative local word
$AUB$ and a positive local word $AVB$, and it replaces the
first by the second. In this section we say \emph{negative word} and
\emph{positive word} for short.

\paragraph{The witness.}
At a first event, Proposition~\ref{d:first-event} gives $d\le D$
linearly independent kernel rules of the catalogue of
Definition~\ref{def:catalogue}; these are the added rules of the
witness. Their rule--patch graph is connected, and every rule has
degree $s$ in it. The graph has $g\le G$ independent cycles and $c$
patches, where
\begin{equation}\label{d:patch-count}
 c=(s-1)d+1-g,\qquad g\ge1\ \text{or}\ d>R.
\end{equation}
The patches are disjoint intervals of positions of $x$.

\paragraph{The bubbles of the witness.}
The negative word of each bubble has length between $L$ and $2L+b$.
It is spelled by letters of two kinds, as in
Section~\ref{sec:d-provenance}: original letters of $x$, at distinct
increasing positions, and at most $\Lambda$ fresh letters. A fresh
letter was inserted by a bubble added earlier. There are fresh letters
when the negative word is not a substring of $x$, which can happen
because a rule may be exposed only at a zero-one vector other than the
spectrum of $x$ (Section~\ref{sec:d-patches}). The symbol of a fresh
letter is given by the description of the witness, and not by $x$. The
positions of the original letters of a negative word lie in the patch
of its bubble.

\paragraph{The description of the witness.}
Proposition~\ref{d:grammar} supplies a replay description of the
witness. Given one position of $x$ for each patch, its anchor, the
description determines the positions of all the original letters
above, the fresh letters with their symbols, and for every bubble the
lengths of its flanks and its words $U$ and $V$. It does so without
reading any symbol of $x$. The number of descriptions is at most the
number $\Gamma$ of~\eqref{d:Gamma}, and at most $\Gamma_d$ for a
witness with $d$ rules.

\paragraph{Slices, and what the counts impose.}
We often need only part of a witness. A backward slice
(Definition~\ref{d:backward-slice}) that ends in one bubble uses one
anchor, and a slice that ends in a chosen set of rules uses at most as
many anchors as these rules have patches
(Proposition~\ref{d:grammar}).

A witness comes from a first event of the test on a word. Where this
section counts witnesses, or slices of witnesses, it counts over a
larger set: it admits every replay description, with its anchors, that
satisfies the conditions listed next, whether or not it is the
description of a witness. This is harmless, because the count of a
larger set is still an upper bound.
The conditions on the final bubbles and the final rules are always
imposed: the letter sequences satisfy the bounds of
Proposition~\ref{d:grammar}, each final bubble is a bubble in the
sense of Definition~\ref{def:catalogue}, each final rule is in the
catalogue, and, where this is
stated, the final rules are linearly independent over $\mathbb F_3$.
Only the positions of $x$ that occur in the final bubbles are active.
Three kinds of conditions are deliberately not imposed:
\begin{itemize}
\item the equalities that hold, in a witness, among letters of $x$ at
positions that are not active; such letters are read while a rule is
added and are discarded by a later splice;
\item the condition that each rule was exposed when it was added;
\item for a rule that is not final, the facts that it is a rule of the
catalogue and that it lies in the kernel of $H$.
\end{itemize}
The description of every witness satisfies the conditions that are
imposed, so it is counted. Leaving the others out is what makes a
count depend only on the active positions, with one anchor for a slice
that ends in one bubble and a bounded number of anchors for a slice
that ends in a bounded set of rules.

\paragraph{Inverses.}
Each compressed form below comes with an \emph{inverse}: a procedure that
returns $x$ when it is given a compressed form of $x$. The proofs describe
the inverse on compressed forms.

The inverse is also run on inputs that are not compressed forms. The
decoder of Section~\ref{sec:d-decoding} does not know which word was
sent. It tries every word from which the received word could have
come, and to test a candidate it runs the inverse on a part of it. At
most one candidate is a codeword, so the others give the inverse an
input that need not be a compressed form. The inverse therefore has to
halt in polynomial time on every input. On an input that is not a
compressed form, it halts with a failure as soon as a step is not defined:
an index is out of range, a list is empty, a position lies outside the
word or receives two letters, or a letter is needed before it has been
recovered. It also fails if it exceeds the number of steps that
suffices on compressed forms, or if its result is not a word of length
$\ell$. Otherwise it returns some word of length $\ell$. The inverse is not
asked to recognize the inputs that are compressed forms. The decoder
decides only whether its candidate is a codeword: it encodes the
output of the inverse again and compares the result with the candidate
(Proposition~\ref{d:wrapper-decoding}).

\subsection{Families of bubbles}\label{sec:c-families}

To write a bubble by an index we need a list in which to index it.
A \emph{family} is such a list: it fixes the shape of a bubble and
lets the original letters vary.

Precisely, the \emph{shape} of a bubble consists of the offsets of the
fresh letters in its negative word, their symbols, the two flank
lengths, and the removed and inserted words $U$ and $V$. Here the
offset of a letter is its index in the negative word. A shape has
at most $\Lambda$ fresh letters (Section~\ref{sec:c-setting}). The
other offsets of the negative word are those of its original letters.
An original letter may lie in $U$; its offset is still among these,
although the shape prescribes its symbol. A \emph{family} consists of
the bubbles with one shape: its members are the assignments of symbols
to the offsets of the original letters for which the result is a
bubble in the sense of Definition~\ref{def:catalogue} with this shape.
Each member is thus a bubble, and has a vector
(Definition~\ref{def:catalogue}).

Number the nonempty families from $1$ to $J$. For the $j$th family,
write $\mathcal B_j$ for the set of the vectors of its members, $M_j$
for the size of this set, and $a_j$ for the number of original letters
in the negative word.

A family does not contain positions of $x$. For a bubble of a witness,
the replay description and its anchors give the position in $x$ of
each original letter of the negative word. For a final bubble of a
slice, these positions are active
(Definition~\ref{d:backward-slice}), and there are $a_j$ of them.

\begin{lemma}[Local injectivity]\label{d:local-injective}
In each family, distinct members have distinct vectors, so $M_j$ is
the number of members. Moreover,
\[
 L-\Lambda\le a_j,\qquad M_j\le q^{a_j}.
\]
The nonempty families can be listed explicitly, and their number $J$
satisfies $J\le\overline J$, where
\begin{equation}\label{d:Jbound}
 \overline J=12(L+b+1)^3q^{2b}(\Lambda+1)[3q(L+b+1)]^\Lambda.
\end{equation}
The family of every bubble of a replay description is determined by
that description; no separate family identifier is needed.
\end{lemma}

\begin{proof}
We first recover the negative word from the vector, then count.

\emph{Injectivity.}
The two paths of a bubble are simple, have distinct common endpoints,
and meet only at those endpoints (Definition~\ref{def:catalogue}).
Since $-1\ne1$ in $\mathbb F_3$, the coordinates equal to $-1$ in the
vector of a member identify exactly its negative path. Its edge set
has a
unique initial vertex and a unique directed traversal, and hence
determines the entire negative word. The shape fixes which offsets of
this word are those of original letters, so the word determines the
symbol at each of them, that is, the member. This argument does not
require the corresponding
positions of $x$ to be consecutive.

\emph{The two bounds.}
A negative word has length at least $L$ and at most $\Lambda$ fresh
letters, so it has at least $L-\Lambda$ original letters. This proves
the first bound. There are at most $q^{a_j}$ assignments of symbols to
their offsets, which proves the second.

\emph{Counting families.}
Enumerate the flank lengths, the words $U$ and $V$, and up to
$\Lambda$ offsets and symbols of fresh letters in a word of length at
most $2L+b$. The number of choices for the fresh letters is at most
$(\Lambda+1)[3q(L+b+1)]^\Lambda$. Each of $U$ and $V$ has fewer than
$2q^b$ choices, and the pair of flank lengths has at most $L^2$
choices. The product of the last two counts is at most $4L^2q^{2b}$,
which is covered by the remaining factor in~\eqref{d:Jbound}. Discard
the shapes that are not consistent, for example with two fresh letters
at one offset or with a fresh letter inside $U$ whose symbol is not
that of $U$, and discard the empty families. The test that an assignment gives
a bubble uses only the symbols at the offsets of the original letters
and the symbols that the shape fixes. In particular, membership in a
family imposes no condition on letters outside the bubble.

\emph{The family of a bubble.}
A replay description determines the shape of each of its bubbles
(Proposition~\ref{d:grammar}), and the shape names the family.
\end{proof}

\subsection{A hash balanced on every family}\label{sec:c-balance}

The \emph{hash value} of a bubble is the image under $H$ of its
vector. If it is known, the bubble is one of the members of its family
with that hash value. Call the set of these members a \emph{bucket}.
We want every bucket to be small: about a fraction $1/P$ of the
family. The next lemma
measures the imbalance of $H$ on all families at once by a single
number $\Phi(H)$, and shows that a small $\Phi(H)$ gives small buckets
in every family that is large enough.

In the definition~\eqref{d:potential} of $\Phi(H)$ below, the term of
one family is Pearson's chi-squared statistic for the hypothesis that
the members of the family fall uniformly into the $P$ buckets, divided
by $P$. We do not use the chi-squared distribution. The hash is chosen
through expectations of $\Phi$ only: its mean over a random hash, and
its conditional expectations when some entries of $H$ are fixed
(Section~\ref{sec:c-hash}).

The same vector can lie in several families. The vector records only
the two words of a bubble, while the shape also says which letters of
the negative word are fresh. This is harmless: the lemma uses only
that the vectors within one family are distinct, which is
Lemma~\ref{d:local-injective}.

\begin{lemma}[Simultaneous bucket balance]\label{d:balance}
For a hash $H$, let $\nu_{j,z}=|\{v\in \mathcal B_j:Hv=z\}|$ be the size of
the bucket of the value $z$ in the $j$th family, and define
\begin{align}
 \Phi(H)
 &=\sum_{j=1}^J\frac1{M_j}
       \sum_{z\in\mathbb F_3^\theta}(\nu_{j,z}-M_j/P)^2 \label{d:potential}\\
 &=\sum_{j=1}^J\left(
      \frac1{M_j}\sum_{v,w\in \mathcal B_j}\mathbf{1}_{H(v-w)=0}
                         -\frac{M_j}{P}\right).\nonumber
\end{align}
\begin{enumerate}
\item $\Phi(H)\ge0$, and under a hash with independent uniform
entries its mean is $J(1-P^{-1})$.
\item When the entries of $H$ are fixed one after another, the
conditional expectation of $\Phi$ is exactly computable in polynomial
time.
\item If $\Phi(H)\le3J$, every family with $M_j\ge12JP^2$ satisfies
\begin{equation}\label{d:bucket}
 \nu_{j,z}\le\frac{M_j}{P}+\sqrt{3JM_j}
          \le\frac{3M_j}{2P}\le\frac{2M_j}{P}
 \quad(z\in\mathbb F_3^\theta).
\end{equation}
\end{enumerate}
\end{lemma}

\begin{proof}
Expanding the square in the first expression gives the second, because
$\sum_z\nu_{j,z}=M_j$ and $\sum_z\nu_{j,z}^2$ is the number of ordered
pairs $(v,w)$ in $\mathcal B_j$ with $Hv=Hw$. The first expression is visibly
nonnegative.

\emph{The mean.}
In the second expression, a pair of distinct vectors has a nonzero
difference, which a uniform linear map sends to zero with probability
$P^{-1}$ by Lemma~\ref{d:field-hash}. A diagonal pair $v=w$ has
probability one. Each family therefore contributes
$\frac1{M_j}\bigl(M_j+M_j(M_j-1)P^{-1}\bigr)-M_j/P=1-P^{-1}$.

\emph{Conditional expectations.}
Use the second expression. As in Lemma~\ref{d:field-hash}, consider
one ordered pair and one output coordinate of a partially
fixed $H$. The equation that this coordinate sends $v-w$ to zero has
probability $1/3$ if the entry of the coordinate is still free at some
gram where $v-w$ is not zero. Otherwise it has probability zero or
one, according to whether the fixed entries satisfy it. Multiply these
probabilities over the $\theta$ output coordinates, and combine the
pairs as in the second expression. This is an exact finite
computation. The polynomial bounds on the lists and on exact
arithmetic are established in Lemma~\ref{d:finite}.

\emph{Buckets.}
Every summand of the first expression is nonnegative. If
$\Phi(H)\le3J$, a single summand gives
$(\nu_{j,z}-M_j/P)^2\le3JM_j$, which is the first inequality
of~\eqref{d:bucket}. When $M_j\ge12JP^2$ we have
$\sqrt{3JM_j}\le M_j/(2P)$, which gives the second.
\end{proof}

Call a family \emph{large} if $M_j\ge12JP^2$, and \emph{small}
otherwise. These names depend only on the sizes of the families and
not on the chosen hash. Empty families do not occur in the witness of
a word.

\subsection{A small family compresses without the hash}
\label{sec:c-small}

The balance~\eqref{d:bucket} says nothing about a small family. But a
small family has fewer than $12JP^2$ members, while a bubble of a
witness has at least $L-\Lambda$ original letters, which are letters
of $x$. Once $L$ is a large multiple of $\log_q\ell$, writing the bubble
by its index in the family is shorter than writing those letters. So a
single bubble of the witness with a small family already compresses
the word.

\begin{lemma}[One bubble with a small family]\label{d:small-family}
Suppose a bubble of a witness has a small family $\mathcal B_j$ and a
set $S$ of active positions of size $a_j$. Suppose the slice that ends
in this bubble has a one-anchor description of encoded length $h_j$,
including the anchor. Then the
word $x$ has a compressed form of length at most
\begin{equation}\label{d:small-saving}
 \ell-a_j+\log_q M_j+h_j+1.
\end{equation}
It can be encoded and inverted in polynomial time.
\end{lemma}

\begin{proof}
The compressed form has three parts: the replay description with its
anchor, the letters of $x$ outside $S$ in their order in $x$, and the
index of the bubble among the members of its family. The last two
parts are packed as one integer in $[0,q^{\ell-a_j}M_j)$, with one final
rounding to a whole number of $q$-ary symbols; this
gives~\eqref{d:small-saving}.

\emph{Inversion.}
The replay description and its anchor determine $S$, the family, and
the order of its members. The index then gives a member, and the
member gives the letters at the positions of $S$. The other letters of
$x$ were written literally; among them are the letters of earlier
bubbles that the slice uses and that lie outside $S$.
\end{proof}

\subsection{Peeling}\label{sec:c-peeling}

Section~\ref{sec:c-small} compresses a word whose witness has a bubble
with a small family. This subsection treats the other witnesses, in
which every family is large. There the saving comes from the hash.
Take a rule with a bubble that is alone in its patch. The kernel
equation of the rule and its other bubbles give the hash value of this
bubble, so the bubble lies in a known bucket of its family. When
$\Phi(H)\le3J$, a bucket of a large family holds at most a fraction
$2/P$ of the family, by~\eqref{d:bucket}. So writing the bubble by its
index in the bucket, in place of its letters, saves about $\log_qP$
symbols. Peeling collects this saving from the rules one at a time,
and Lemma~\ref{d:peeling} shows how the inverse recovers them.

\begin{figure}[htbp]
\centering
\begin{tikzpicture}[x=0.8cm,y=0.62cm,
  lone/.style={draw,fill=white,minimum width=0.5cm,minimum height=0.36cm,inner sep=0pt},
  piv/.style={draw,very thick,fill=white,minimum width=0.5cm,minimum height=0.36cm,inner sep=0pt},
  shared/.style={draw,fill=black!25,minimum width=0.5cm,minimum height=0.36cm,inner sep=0pt}]
  \begin{scope}
  \foreach \x in {1,...,6} {
    \draw[black!20] (\x,0.3) -- (\x,2.5);
    \node[below] at (\x,0.3) {\small \x};
  }
  \node[left] at (0.4,2) {$\rho_1$};
  \node[left] at (0.4,1) {$\rho_2$};
  \node[piv] at (1,2) {};
  \node[lone] at (2,2) {};
  \foreach \x in {3,4} \node[shared] at (\x,2) {};
  \node[piv,fill=black!25] at (3,1) {};
  \node[shared] at (4,1) {};
  \foreach \x in {5,6} \node[lone] at (\x,1) {};
  \node at (3.5,-1.0) {\small (a) every rule is peeled};
  \end{scope}
  \begin{scope}[xshift=6.8cm]
  \foreach \x in {1,...,4} {
    \draw[black!20] (\x,0.3) -- (\x,2.5);
    \node[below] at (\x,0.3) {\small \x};
  }
  \node[left] at (0.4,2) {$\rho_1$};
  \node[left] at (0.4,1) {$\rho_2$};
  \foreach \x in {1,...,4} \node[shared] at (\x,2) {};
  \foreach \x in {1,...,4} \node[shared] at (\x,1) {};
  \node at (2.5,-1.0) {\small (b) a core: no patch has degree one};
  \end{scope}
\end{tikzpicture}
\caption{Peeling for $s=4$. Each row shows the four bubbles of one
rule, and each column is a patch. Pivots are drawn with a thick
border. In (a) the two rules share patches $3$ and $4$, as in
Figure~\ref{fig:incidence}(b). Patch $1$ has degree one and is the
pivot patch of $\rho_1$. Removing $\rho_1$ also removes patch $2$, which
becomes isolated, and leaves patches $3$ and $4$ with degree one.
Patch $3$ becomes the pivot patch of $\rho_2$, although $\rho_1$ also
has a bubble there. The inverse recovers $\rho_2$ first: patches $4$, $5$
and $6$ are stored literally, and they give the hash value of its
bubble in patch $3$; the stored index then selects that bubble in its
bucket. Then patches $2$, $3$ and $4$ are known, and the bubble of
$\rho_1$ in patch $1$ is recovered in the same way. In (b) every patch
contains two bubbles, so peeling cannot start.}
\label{fig:peeling}
\end{figure}
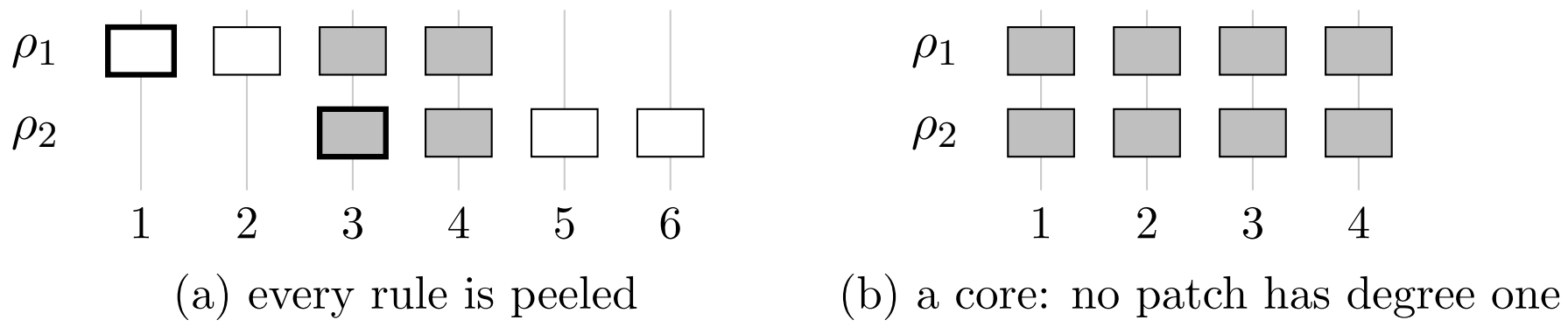

\paragraph{The peeling procedure.}
Start with the rule--patch graph of a first-event witness. As long as
some patch has degree one, choose such a patch by a fixed tie rule. It
contains exactly one bubble of the rules that remain. Call this bubble
the \emph{pivot} of its rule, and this patch the \emph{pivot patch} of
the rule. Remove this rule and its pivot patch, and remove any
other patches that have become isolated. Degrees count parallel edges.
The procedure stops when no patch has degree one, which can happen
already at the start. Then either every rule has been removed, or some
rules remain and every remaining patch has degree at least two.
Figure~\ref{fig:peeling} shows both outcomes.
Lemma~\ref{d:peeling} treats the first outcome, and
Section~\ref{sec:c-core} the second.

\begin{lemma}[Reverse peeling]\label{d:peeling}
Suppose peeling removes every rule of a first-event witness with $d$
rules, and the family of every pivot bubble is large. If
$\Phi(H)\le3J$ and $P\ge \ell^{s-1}L^A$, the word has a compressed
form that saves at least
\begin{equation}\label{d:peel-saving}
\begin{split}
 &d\log_q P-c\log_q \ell-O_{t,b,q}(d\log_q(dL))-O(1)\\
 &\qquad\ge Ad\log_q L+(g-1)\log_q \ell
                         -O_{t,b,q}(d\log_q(dL))-O(1)
\end{split}
\end{equation}
symbols. Encoding and inversion take polynomial time. The encoding
does not enumerate the $\ell^c$ tuples of anchors.
\end{lemma}

\begin{proof}
The compressed form stores everything except the letters of the pivot
bubbles, and stores each pivot bubble as an index in its bucket. The
inverse recovers the pivots in the reverse of the peeling order.

\emph{What is stored.}
Number the rules in the order in which peeling removes them, and let
$S_i$ be the set of positions of $x$ that carry the original letters
of the pivot bubble of rule $i$. These sets are disjoint, because the
pivot patches are disjoint. Store the full replay description, its $c$
anchors, and literally every letter of $x$ at a position outside
$\bigcup_iS_i$. For a pivot in the $j$th family, reserve a digit with
radix
\begin{equation}\label{d:radix}
 T_j=\lceil2M_j/P\rceil\le3M_j/P\le3q^{a_j}/P.
\end{equation}
The first inequality uses $M_j/P\ge1$. The radix depends only on the
family, which the replay description gives. It does not depend on the hash
value that the pivot must have, which the inverse does not yet know
when it reads the digit. By~\eqref{d:bucket}, the index of the pivot
within its bucket is less than $T_j$.

\emph{Recovering one rule.}
Recover the rules in reverse order. When peeling removed rule $i$,
its pivot patch contained no bubble of the other rules that remained.
So no rule removed later than $i$ has a bubble in the pivot patch of
rule $i$. Consequently, when rule $i$
is recovered, each of its other patches is of one of two kinds. Either
it is not a pivot patch, and all its letters were stored literally; or
it is the pivot patch of a rule removed later, which has already been
recovered. The pivot patch of an earlier rule cannot occur in rule
$i$. So every bubble of rule $i$ except its pivot is known. Since the
rule lies in the kernel of $H$, the hash values of its $s$ bubbles sum
to zero, and this determines the hash value of the pivot bubble. The
recorded digit selects the bubble in the bucket of this hash value,
and the bubble, a member of its family, gives the letters at $S_i$.

Several bubbles may lie in the same patch and belong to different
families. This causes no difficulty: once the letters at $S_i$ are
restored, every letter of $x$ in the pivot patch of rule $i$ is known.

\emph{Length.}
All radices are available as soon as the replay description and the
anchors are parsed. The literal letters and all the pivot digits can
therefore be unpacked from one integer of range
\[
 q^{\ell-\sum_i|S_i|}\prod_i T_{j_i}
       \le q^\ell(3/P)^d,
\]
where $j_i$ is the family of the pivot of rule $i$, so that
$|S_i|=a_{j_i}$. This uses one final rounding instead of one rounding
per bucket. The $c$ anchors cost $c\log_q \ell+O(c)$ symbols. The fixed
layout of the fields, the number of rules, and the index of the replay
description cost $O_{t,b,q}(d\log_q(dL))+O(1)$ symbols, by the first
part of Proposition~\ref{d:grammar}. This proves the first line
of~\eqref{d:peel-saving}. The
second line follows from $P\ge \ell^{s-1}L^A$ and
$c=(s-1)d+1-g$. The anchors are written as data and are not
enumerated.
\end{proof}

\subsection{Rank coding by prefix counts}\label{sec:c-rank}

Peeling can stop early, and some words are rejected before any first
event. In all these cases the rejected words form a set that contains
a small fraction of $\Sigma^\ell$. A word in a small set can be written
as its rank in the set: the number of words of the set that come
before it in the lexicographic order. To compute a rank one counts the
words of the set that begin with a given prefix; this is the
enumerative coding of Cover~\cite{Cover1973}. For the sets below we
can count only with multiplicity. Sections~\ref{sec:c-core}
and~\ref{sec:c-exceptions} define for each of them a \emph{weight}: a
function $\Omega(x)\ge0$ on the words of length $\ell$ that counts the
pairs of a word and a reason for rejecting it. A word with several
reasons is counted several times, so a weight is not the indicator of
the set, and its sums are not ranks.

This subsection uses only two properties of a weight, and $\Omega$
stands here for any function that has them. It \emph{covers} the set,
meaning that it is at least one on every word of the set. And its
\emph{prefix masses} can be computed: for every prefix $u$, the sum of
$\Omega(x)$ over the words $x$ of length $\ell$ that begin with $u$.

Given such a weight, we write a word by its \emph{address} in place of
its rank: the sum of $\Omega(y)$ over the words $y$ that come before
it. When $\Omega$ is the indicator of the set, the address is the
rank. In general each word owns an interval whose length is its
weight, as in Shannon--Fano--Elias coding and arithmetic
coding~\cite[Chapters~5 and~13]{CoverThomas}, where the lengths are
probabilities. The next lemma shows that distinct words of the set
have distinct addresses, so a word can be recovered from its address,
and that an address is short when the total weight is small. Its proof
is the argument of enumerative coding, with prefix masses in place of
prefix counts; we include it because we also need the inverse to halt
on every input (Section~\ref{sec:c-setting}).

Prefix masses are \emph{additive}: the mass of $u$ is the sum of the
masses of its one-letter extensions. The mass of the empty prefix is
the total mass, which we call the \emph{root mass}; divided by $q^\ell$
it is the \emph{normalized root mass}.

\begin{lemma}[Weighted addresses]\label{d:addresses}
Let $\Omega$ be a function on $\Sigma^\ell$ with nonnegative integer
values, whose prefix masses can be computed exactly. The address
\begin{equation}\label{d:address}
 \operatorname{addr}(x)=\sum_{y<x}\Omega(y)
\end{equation}
is injective on the words with $\Omega(x)\ge1$. Here the sum is over
the words $y$ of length $\ell$ that come before $x$ in the lexicographic
order. If $\sum_x\Omega(x)\le q^{\ell-h}$, the address of such a word
fits into $\ell-h$ symbols. Polynomial-time prefix queries give
polynomial-time encoding and inversion.
\end{lemma}

\begin{proof}
Each word $x$ owns the interval of the $\Omega(x)$ integers that start
at $\operatorname{addr}(x)$. These intervals follow one another in the
lexicographic order of the words, without overlap.

\emph{Injectivity and size.}
If $x$ comes before $x'$ and $\Omega(x)\ge1$, then
$\operatorname{addr}(x')\ge\operatorname{addr}(x)+\Omega(x)
>\operatorname{addr}(x)$. So the words with $\Omega(x)\ge1$ have
distinct addresses. The address of such a word is less than the total
mass, because $\operatorname{addr}(x)+\Omega(x)$ is at most the total
mass and $\Omega(x)\ge1$.

\emph{Encoding.}
Compute $\operatorname{addr}(x)$ along the prefixes of $x$: for each
proper prefix $u$ of $x$, add the masses of the one-letter extensions
of $u$ that come before the next prefix of $x$. This uses at most
$\ell(q-1)$ prefix queries, and it is correct because prefix masses are
additive.

\emph{Inversion.}
The interval of a prefix is the union of the intervals of the words
that begin with it. Given an integer, start with the empty prefix and
extend it one letter at a time: find the one-letter extension whose
interval contains the integer, and fail if there is none. At most $\ell q$
queries suffice. The address of a word $x$ with $\Omega(x)\ge1$ lies
in the interval of $x$, and hence in the interval of every prefix of
$x$, so this search ends at $x$.
\end{proof}

\subsection{The core that peeling leaves}\label{sec:c-core}

Suppose peeling stops before every rule is removed. The remaining
graph is the \emph{core}: every patch in it has degree at least two.
A word whose witness leaves a core is written by an address
(Lemma~\ref{d:addresses}), and this asks two things of the weight that
counts such words. Its total mass must be a small fraction of $q^\ell$,
that is, such words must be rare: only then is the address shorter
than the word. And the weight must be computable in polynomial time.
We first show that a core has few patches and a bounded number of
rules. The bound on the number of patches is what makes the words
rare, and the bound on the number of rules is what makes the weight
computable in polynomial time.

\begin{lemma}[A core is small]\label{d:core}
A nonempty core has $r$ rules and $c_0$ patches with
\begin{equation}\label{d:core-size}
 c_0\le tr,\qquad 1\le r\le r_0:=
                         \left\lfloor\frac{G-1}{t-1}\right\rfloor.
\end{equation}
Its rules are linearly independent over $\mathbb F_3$. A witness that
leaves a nonempty core has at least $t$ independent cycles.
\end{lemma}

\begin{proof}
Every remaining rule still has degree $s$, and every remaining patch
has degree at least two, so $2c_0\le sr$, that is, $c_0\le tr$. If the
core has $h\ge1$ nonempty components, its number of independent
cycles, which is its number of edges minus its number of vertices plus
its number of components, is
\[
 g_0=sr-r-c_0+h\ge(t-1)r+h.
\]
Deleting vertices and edges cannot increase the number of independent
cycles, and that number is at most $G$ for the witness. So
$g_0\le G$, which gives~\eqref{d:core-size}. Since $r\ge1$ and
$h\ge1$, the same inequality gives $g_0\ge t$, and the witness has at
least as many independent cycles as the core. The rules of the core
are a subset of the independent added rules of the witness, so they
remain independent as vectors.
\end{proof}

Thus peeling removes every rule of a witness with fewer than $t$
independent cycles. In particular, a witness without a cycle, which is
a tree with more than $R$ rules, is always peeled completely.

A core with $r$ rules needs at most $tr$ anchors, and its $r$ linearly
independent rules all lie in the kernel, which has probability
$P^{-r}$ for a random hash. Since $P\ge \ell^{2t-1}$, there are far
fewer than one such configuration per word on average. The next lemma
turns this into a weight.

\begin{lemma}[The core weight]\label{d:core-weight}
There is a nonnegative integer weight $\Omega_{\mathrm{core},H}(x)$,
defined by a polynomial-time enumeration, that is at least one on every
word whose first-event witness is left with a nonempty core by
peeling. Write
\[
 \beta_{\mathrm{core}}(H)
 =q^{-\ell}\sum_{x\in\Sigma^\ell}\Omega_{\mathrm{core},H}(x),
 \qquad \mu_{\mathrm{core}}=\mathbb E_H\beta_{\mathrm{core}}(H)
\]
for its normalized root mass and the mean of that mass over a hash
with independent uniform entries. Then
\begin{equation}\label{d:core-mean}
 \mu_{\mathrm{core}}\le
          \Gamma\sum_{r=1}^{r_0}\ell^{tr}P^{-r}.
\end{equation}
For a fixed hash, the weight has exact polynomial-time prefix masses.
For a partially fixed hash, the normalized root mass has an exact
polynomial-time conditional expectation.
\end{lemma}

\begin{proof}
The weight counts the ways in which a core can sit in $x$.

\emph{The objects counted.}
An \emph{object} consists of a number $1\le r\le r_0$; a replay
description of a slice that ends in $r$ rules whose bubbles lie in at
most $tr$ patches (Proposition~\ref{d:grammar}); an anchor for each of
these patches; and an assignment of letters to the set $S$ of active
positions of the $r$ final rules. The description and its anchors
determine $S$, and
\[
 |S|\le sr(2L+b).
\]
Call an object \emph{admissible} if its active positions lie in
$[0,\ell)$, the assignment makes every final bubble a member of its
family, its final rules are in the catalogue, and these $r$ rules are
linearly independent over $\mathbb F_3$. Membership in the family
includes that the letters assigned inside a removed word spell the
word $U$ of its entry. To test the last two conditions, write all the
rules as vectors indexed by the same set $\Sigma^L$ of grams. In
particular, when two patches contain the same gram, that gram is one
coordinate and not two. An admissible object is \emph{kept} if all its
final rules lie in the kernel of $H$. The weight of $x$ is the number
of kept objects whose assignment agrees with $x$ on $S$.

\emph{The weight covers every core.}
Let $x$ be a word whose first-event witness leaves a core with $r$
rules. Take the backward slice of the witness that ends in these
rules. It has a replay description, and it needs an anchor only for
each patch of the core (Proposition~\ref{d:grammar}). There are at
most $tr$ such patches, and $r\le r_0$, by Lemma~\ref{d:core}. With
the letters of $x$ at its active positions, this is an admissible
object: the final bubbles are bubbles of the witness, hence members of
their families; the final rules are rules of the catalogue; and they
are linearly independent, by Lemma~\ref{d:core}. The object is kept,
because the rules of a witness lie in the kernel of $H$. So the weight
of $x$ is at least one.

The object does not contain the rules of the witness outside the core,
and it imposes no condition on the letters of $x$ outside $S$
(Section~\ref{sec:c-setting}). This only admits more objects.

\emph{The mean.}
Summing the weight over all words $x$ counts each kept object
$q^{\ell-|S|}$ times, once for every word that agrees with its
assignment. So the normalized root mass is the sum of $q^{-|S|}$ over
the kept objects. An admissible object with $r$ final rules is kept
with probability $P^{-r}$ under a uniform hash, by
Lemma~\ref{d:field-hash}, because its final rules are linearly
independent; no other independence is used. For a fixed description
and fixed anchors, the set $S$ is determined and has at most
$q^{|S|}$ assignments, so the numbers $q^{-|S|}$ of the admissible
objects sum to at most one. There are at most $\Gamma$ descriptions
and at most $\ell^{tr}$ choices of the anchors. This
proves~\eqref{d:core-mean}.

\emph{Prefix masses for a fixed hash.}
Let $u$ be a prefix of length $p$. A kept object with its
assignment on $S$ contributes zero if the assignment disagrees with
$u$, and otherwise contributes $q^{\ell-|S\cup[0,p)|}$, the number of
words that extend $u$ and agree with the assignment. Summing over
objects gives the exact prefix mass.

\emph{Conditional expectations for a partially fixed hash.}
The normalized root mass is the sum of $q^{-|S|}$ over the kept
objects, as shown above. Its conditional expectation, given the
entries of $H$ that are already fixed, is therefore the sum over the
admissible objects of $q^{-|S|}$ times the conditional probability
that the object is kept. For one object, write its $r$ final rules as
the rows of a matrix, with one column for each gram.
Lemma~\ref{d:field-hash} gives the conditional probability that $H$
sends all the rows to zero. In each output coordinate of $H$, restrict
the matrix to the columns of the grams whose entries are not yet
fixed. The probability
is zero if the equations are inconsistent with the fixed entries, and
$3^{-r'}$ otherwise, where $r'$ is the rank of the restricted matrix.
Multiply over the $\theta$ output coordinates. The rank $r'$ can be
smaller than $r$, and the formula takes this into account.
\end{proof}

\subsection{Words rejected before a first event}
\label{sec:c-exceptions}

Two kinds of words are rejected without running the test of
Section~\ref{sec:d-test}: words that are not strong, and exceptional
words, which have an equal-hash partner reached by fewer than $s$
edits or by edits that are not separated. Each kind is
covered by a weight. The compressor adds these two weights to the core
weight and uses the sum with Lemma~\ref{d:addresses}
(Proposition~\ref{d:compressor}).

\begin{lemma}[The weight of matching patterns]\label{d:match-weight}
There is a nonnegative integer weight $\Omega_{\mathrm{match}}$, at least
one on every word that is not strong
(Definition~\ref{d:strong-source}), whose normalized root mass is at
most
\begin{equation}\label{d:matching-mean}
 \ell^2\binom{K+3\Lambda}{K}^{\!2}q^{-K}.
\end{equation}
Its prefix masses can be computed exactly, in polynomial time when
$K+\Lambda=O(\log \ell)$ for fixed $q$.
\end{lemma}

\begin{proof}
The weight of $x$ is the number of matching patterns that $x$
satisfies. It is at least one exactly when $x$ is not strong.

\emph{Counting patterns.}
A list of a matching pattern is determined by its first entry and by
the choice of its other entries among the next $K+3\Lambda-1$
positions. So there are at most
$\ell\binom{K+3\Lambda-1}{K-1}\le \ell\binom{K+3\Lambda}{K}$ lists, and the
number of patterns is at most the product of the first two factors
of~\eqref{d:matching-mean}.

\emph{One pattern holds with probability $q^{-K}$.}
The \emph{equality graph} of a pattern has the positions in its two
lists as vertices, and a directed edge from $i_a$ to $j_a$ for each
$a$. A position occurs at most once in each list, so every vertex has
in-degree and out-degree at most one. The $K$ edges have different
tails, so they are distinct, and none is a loop, because
$i_a\ne j_a$. The map $i_a\mapsto j_a$ is strictly increasing. On the
vertices of a directed cycle it would be an increasing permutation of
a finite ordered set, hence the identity, which $i_a\ne j_a$ excludes.
In particular, no two edges join the same two vertices in opposite
directions. An undirected cycle would have one incoming and one
outgoing edge at each of its vertices, by the degree bounds, and would
therefore be directed. Thus the $K$ edges form a forest.

A tree with $w$ vertices forces the letters at its vertices to be
equal. A uniformly random word satisfies this with probability
$q^{-(w-1)}$, and $w-1$ is the number of edges of the tree. Different
trees involve different positions, so a uniformly random word
satisfies the pattern with probability $q^{-K}$. The argument does not
use the relative position of the two lists, which may lie in
overlapping or even identical intervals. This
proves~\eqref{d:matching-mean}.

\emph{Prefix masses.}
For a prescribed prefix, form the connected components of the
equality graph of a pattern. If two letters fixed by the prefix lie in
one component and differ, the pattern contributes zero. Otherwise each
component that the prefix does not meet, and each position outside
the prefix and outside the graph, leaves one letter free and
contributes a factor $q$. The product of these factors is the number
of extensions, also when the two intervals of the pattern overlap.
Summing over the patterns
gives the prefix mass. There are at most $\ell^22^{2(K+3\Lambda)}$
patterns, a number that is polynomial in $\ell$ when
$K+\Lambda=O(\log \ell)$.
\end{proof}

\begin{lemma}[The weight of exceptional records]\label{d:exceptions}
There is a nonnegative integer weight $\Omega_{\mathrm{exc},H}$ that is at
least one on every word of $\cE_{\mathrm{exc}}(H)$
(Definition~\ref{d:exceptional}): every $K$-unique word $x$ of length
$\ell$ from which some valid record with fewer than $s$ edits, or some
valid nonseparated record with $s$ edits, leads to a distinct word of
length $\ell$ with the same hash value. Its normalized root mass $\beta_{\mathrm{exc}}(H)$ has mean
\begin{equation}\label{d:exception-mean}
 \mu_{\mathrm{exc}}\le C_{\mathrm{exc}}q^{bs}L\ell^{s-1}/P
\end{equation}
over a hash with independent uniform entries, where the explicit
constant
\begin{equation}\label{d:exception-constant}
 C_{\mathrm{exc}}=2^{s-1}[2(b+1)]^s
 \big[(s-1)+8s(s+1)(1+tb)+s(sb+1)\big]
\end{equation}
suffices for $\ell\ge sb+1$. The weight has exact polynomial-time prefix
masses, and its normalized root mass has an exact polynomial-time
conditional expectation for a partially fixed hash.
\end{lemma}

\begin{proof}
The weight counts pairs of a record and an assignment of the letters
that the record involves.

\emph{Counting records.}
Let $T=\ell+sb+1$ and
$\zeta=(b+1)\sum_{i=0}^b q^i\le2(b+1)q^b$. An edit has at most $T$
choices for its position, and at most $\zeta$ choices for its removed
length and inserted word. Positions refer to the successive
intermediate words. There are at most $(s-1)(T\zeta)^{s-1}$ records
with at least one and fewer than $s$ edits. Put $D_0=8(L+tb)$, as in
the definition of separation. For $s$ edits, the failure of one
boundary condition or of one pairwise separation condition leaves at
most
\[
 \left[s(2D_0+sb+1)+\binom{s}{2}(2D_0-1)\right]T^{s-1}\zeta^s
 \le [s(s+1)D_0+s(sb+1)]T^{s-1}\zeta^s
\]
records. Since $T\le2\ell$, the total is at most
$C_{\mathrm{exc}}q^{bs}L\ell^{s-1}$. This bound may include records that
are not valid; the enumeration rejects them.

\emph{The letters a record involves.}
For each record, start with the list of the positions of $x$ and apply
its replacements. Before each edit, the $L-1$ symbols on each side of
the removed block and the at most $b$ removed symbols determine the
negative change of the spectrum. The same flanks and the fixed
inserted word determine the positive change. Thus at most $s(2L+b)$
distinct positions of $x$ determine the telescoping difference
$\xi=R_L(z)-R_L(x)$, where $z$ is the word reached; this holds
also when successive edits overlap. Enumerate only the assignments of
letters to these positions. Keep an assignment if the record is valid
on a word with these letters and reaches a word of length $\ell$, if
$\xi\ne0$ over $\mathbb F_3$, and if $H\xi=0$. The weight of $x$ is the number of kept pairs whose
assignment agrees with $x$.

\emph{The weight covers every exceptional word.}
We must check that requiring $\xi\ne0$ loses no partner. A
$K$-unique word is $(L-1)$-unique, because $K<L$. By
Lemma~\ref{d:field-path}, no distinct word of length $\ell$ has the same
spectrum modulo three. So
every distinct partner has $\xi\ne0$.

\emph{The mean.}
A nonzero difference $\xi$ lies in the kernel of a uniform hash with
probability $P^{-1}$, by Lemma~\ref{d:field-hash}. For a fixed record,
the probabilities of its assignments in a uniform random word sum to
at most one. With the count of records, this
proves~\eqref{d:exception-mean}.

\emph{Prefix masses and conditional expectations.}
As for the core weight, a kept pair with involved positions $S$
contributes $q^{\ell-|S\cup[0,p)|}$ to the mass of a compatible prefix
of length $p$, and zero otherwise. The conditional expectations are
computed as in the proof of Lemma~\ref{d:core-weight}, with the single
vector $\xi$ in place of the $r$ final rules.
\end{proof}

\subsection{Choosing the hash}\label{sec:c-hash}

We now choose $H$. Three properties are needed of the same map: it is
balanced on the families, words with a core are rare, and words with
an exceptional record are rare. A separate hash for each property
would not suffice, because all three concern the one hash that the
code uses. The method of conditional
expectations~\cite[Chapter~16]{AlonSpencer} handles the three
properties together: it fixes the entries of $H$ one at a time, and
never lets the conditional expectation of one combined objective
increase.

\begin{lemma}[Combined conditional expectation]\label{d:combined-CE}
There is a deterministic polynomial-time choice of $H$ satisfying
\begin{equation}\label{d:three-bounds}
 \Phi(H)\le3J,\qquad
 \beta_{\mathrm{core}}(H)\le3\mu_{\mathrm{core}},\qquad
 \beta_{\mathrm{exc}}(H)\le3\mu_{\mathrm{exc}}.
\end{equation}
\end{lemma}

\begin{proof}
Compute the means $\mu_{\mathrm{core}}$ and $\mu_{\mathrm{exc}}$
exactly from their finite enumerations. Consider the objective
\[
 \frac{\Phi(H)}J+
 \frac{\beta_{\mathrm{core}}(H)}{\mu_{\mathrm{core}}}+
 \frac{\beta_{\mathrm{exc}}(H)}{\mu_{\mathrm{exc}}},
\]
omitting the first term when $J=0$ and any term whose mean is zero.
A nonnegative quantity with mean zero vanishes for every hash, so an
omitted term needs no constraint. Every term is nonnegative, and the
mean of the objective over a uniform hash is at most three, by
Lemma~\ref{d:balance} and the definitions of the two means.

Fix the entries of $H$ one at a time, in a fixed order of output
coordinates and grams. For each entry try its three values, and choose
the first for which the conditional expectation of the objective is
no larger than its current value. The average over the three candidates
equals the current value, so such a choice exists. The conditional
expectations are computable by Lemmas~\ref{d:balance},
\ref{d:core-weight} and~\ref{d:exceptions}. When every entry is fixed,
the objective is at most three. Since its terms are nonnegative, each
is at most three, which is~\eqref{d:three-bounds}.
\end{proof}

\subsection{The parameters, and why everything takes polynomial time}
\label{sec:c-parameters}

The earlier sections and this one have assumed a number of
inequalities among the parameters. The next lemma gives one explicit
choice that satisfies all of them. We do not optimize the constants;
their sizes do not matter for the result, which is polynomial time for
fixed $t,b,q$.

Before the formulas, here is what each choice is for.
\begin{itemize}
\item $K=3\eta+4$, with $\eta=\lceil\log_q\ell\rceil$, is the length at
which substrings are unique, and the number of equalities in a
matching pattern. It makes words that are not strong
rare: the factor $q^{-K}$ in~\eqref{d:matching-mean} beats $\ell^2$ and
the binomial factor.
\item $L=C(\eta+b+3)$ is the gram length. The constant $C$ is large
enough that the original letters of one bubble, at least $L-\Lambda$ of
them, outnumber the symbols needed to index a small family, about
$2\log_qP$.
\item $R$ is the component cutoff: the test allows at most $R$ added
rules in a component of the rule--patch graph. It is a small multiple
$\kappa$ of $\log \ell/\log L$. The
test enumerates at most $2^R\le \ell^\kappa$ zero-one vectors per
component, and $\kappa$ is small enough that the numbers
$\Gamma$ of descriptions and $\overline J$ of families, which grow
like $L^{O(R)}$, stay below $\ell^{1/8}$.
\item $\Lambda$ and $D$ are the functions of $R$ fixed in
Sections~\ref{sec:d-patches} and~\ref{sec:d-witness}.
\item $C_{\mathrm{meta}}$ bounds, per rule and in units of
$\log_qL$, the overhead of describing a witness: its replay description, the
number of its rules, and the rounding of its anchors and indices.
\item $A$ is the exponent of $L$ in $P\ge \ell^{s-1}L^A$. It exceeds
$C_{\mathrm{meta}}$ by enough that, for a witness that is a tree with
more than $R$ rules, the surplus $(A-C_{\mathrm{meta}})d\log_qL$ pays
the one extra anchor. A large $A$ also makes exceptional records
rare, through the factor $L^{1-A}$ in their mean.
\item $\theta=\lceil(s-1)\log_3\ell+A\log_3L\rceil$ is the length of a
hash value. The number $P=3^\theta$ of hash values is then the least
power of three that is at least $\ell^{s-1}L^A$, and it exceeds this
threshold by a factor less than three.
\item $Z$ determines the least length $\ell_0$ from which all the
inequalities hold.
\end{itemize}

\begin{lemma}[A uniform parameter choice]\label{d:parameters}
Put
\begin{align*}
 w&=\lceil\log_2q\rceil,& C&=\max(32,4s+16),\\
 \kappa&=[2^{20}s^2(b+1)(w+1)]^{-1},&
 C_{\mathrm{meta}}&=100s(b+1)(w+1),\\
 A&=C_{\mathrm{meta}}+\lceil16/\kappa\rceil+8.
\end{align*}
For a given $\ell$, take
\begin{align*}
 \eta&=\lceil\log_q\ell\rceil,& K&=3\eta+4,& L&=C(\eta+b+3),\\
 R&=\left\lfloor
       \frac{\kappa\lfloor\log_2\ell\rfloor}{\lceil\log_2L\rceil}
                  \right\rfloor,
 &D&=8sR+1,& \Lambda&=16s^2b(R+1),
\end{align*}
and put $\theta=\lceil(s-1)\log_3\ell+A\log_3L\rceil$ and $P=3^\theta$.
Let $r_0=\lfloor(10s-1)/(t-1)\rfloor$ and choose
\begin{equation}\label{d:cutoff}
\begin{split}
 Z=\Big\lceil\max\big\{&
   16,\ 2C+4bw+w+10,\ 2^{16}s^2(b+1)(w+1),\\
 &64/\kappa,\ 64(A+1),\
   64C_{\mathrm{exc}}q^{bs+8},\ 64r_0q^8
                          \big\}\Big\rceil,\qquad
 \ell_0=q^{2^Z}.
\end{split}
\end{equation}
For every $\ell\ge \ell_0$, the inequalities among the parameters that
Sections~\ref{sec:borrowed} to~\ref{sec:d-compression} assume all
hold,
\begin{equation}\label{d:parameter-bounds}
 \ell^{s-1}L^A\le P<3\ell^{s-1}L^A,\qquad
 \Gamma,\overline J,\binom{K+3\Lambda}{K}^{\!2}\le \ell^{1/8},
\end{equation}
and two compressed forms each save at least eight symbols, before an
identifier of the kind of compressed form is attached: that of a small
family (Lemma~\ref{d:small-family}) and that of a completely peeled
witness (Lemma~\ref{d:peeling}). If the hash
satisfies~\eqref{d:three-bounds}, then the core weight, the weight of
matching patterns and the weight of exceptional records each have total
mass at most $q^{\ell-8}$.
\end{lemma}

\begin{proof}
We verify in turn the bound on $P$, the inequalities assumed by the
earlier sections, the bounds on the enumerations, the two savings, and
the masses of the three weights.

\emph{The number of hash values.}
The rounded logarithms and $\theta$ are computable by comparing
integer powers: $\theta$ is the least integer with
$3^\theta\ge \ell^{s-1}L^A$. The threshold exceeds one, so $\theta\ge1$
and $3^{\theta-1}<\ell^{s-1}L^A\le3^\theta$. This is the bound on $P$.

\emph{Basic estimates.}
Put $y=\log_2\eta$. For $\ell\ge \ell_0$ we have $y\ge Z$ and
$\eta=2^y\ge y^2\ge Zy$, and $Z$ is at least each of the numbers
in~\eqref{d:cutoff}. Direct substitution gives
\[
 R\ge2,\quad sD\le L,\quad \Lambda\le \eta/8,\quad
 \log_2L\le2y,\quad L\ge400,\quad \log_2L\ge4bw.
\]
For example, $\lfloor\log_2\ell\rfloor\ge\eta-1$ and
$\lceil\log_2L\rceil\le2y+1$, so $R\ge2$ once
$\eta\ge(4y+2)/\kappa+1$, which $Z\ge64/\kappa$ provides.

\emph{The inequalities of the earlier sections.}
Section~\ref{sec:borrowed} assumes $K\ge2\lceil\log_q\ell\rceil+2$,
$L\ge3(K+b+1)$, $K>b$ and $\ell\ge L$. These follow from $K=3\eta+4$,
from $L=C(\eta+b+3)$ with $C\ge32$, and from $\eta\ge2^Z$.
Section~\ref{sec:d-provenance} assumes the
inequalities~\eqref{d:local-inequalities}
and~\eqref{d:overlap-inequalities}, in which $m=L-1$ and
$\Lambda_0=14sbR$. Here
\[
 sbR\le\Lambda_0\le\Lambda_0+b\le\Lambda\le\eta/8,
 \qquad L\ge32\eta,\qquad K=3\eta+4,
\]
so each of them holds with room to spare. For example, the last one
holds because
\[
 L-\lceil(L+b-2)/2\rceil\ge(L-b+1)/2\ge16\eta\ge K+2\Lambda.
\]

\emph{The enumerations.}
Since $\log_2\ell\le w\eta$ and $\lceil\log_2L\rceil\ge y$, the
definition of $R$ gives $R\le\kappa w\eta/y$. With $E=sD=s(8sR+1)$ and
$\Lambda=16s^2b(R+1)$, this gives
\[
 E\le8s^2\kappa w\eta/y+s,\qquad
 \Lambda\le16s^2b\kappa w\eta/y+16s^2b.
\]
Taking logarithms in~\eqref{d:Gamma} and~\eqref{d:Jbound} yields
\begin{align*}
 \log_2\Gamma
 &\le(61E+2)\log_2L
 \le976s^2\kappa w\eta+2(61s+2)y,\\
 \log_2\overline J
 &\le(2\Lambda+6)\log_2L
 \le64s^2b\kappa w\eta+(64s^2b+12)y.
\end{align*}
Also $K+3\Lambda\le5\eta$ and
$\binom{K+3\Lambda}{K}=\binom{K+3\Lambda}{3\Lambda}\le(5\eta)^{3\Lambda}$ give
\[
 \log_2\binom{K+3\Lambda}{K}^{\!2}
       \le192s^2b\kappa w\eta+192s^2by.
\]
Each right-hand side is at most $\eta/16$ by the choices of $\kappa$
and $Z$, and $\eta/16\le(\log_2\ell)/8$ at these lengths. This proves
the enumeration bounds in~\eqref{d:parameter-bounds}.

\emph{A small family.}
A small family has fewer than $12JP^2$ members, with $J\le \ell^{1/8}$
and $P<3\ell^{s-1}L^A$. So the index of a member of a small family uses
fewer than
\[
 2(s-1)\log_q\ell+2A\log_qL+2\log_q3+\log_q12
                                      +\tfrac18\log_q\ell
\]
symbols before rounding. One anchor and the description of a slice
use at most $\tfrac98\log_q\ell+3\log_qL+5$ symbols, which leaves room
for the widths of the fields and for rounding. The set of active positions has size at least
$L-\Lambda$ (Lemma~\ref{d:local-injective}), and
$L-\Lambda\ge(C-\tfrac18)\eta$. Thus the saving in
Lemma~\ref{d:small-family} is at least
\[
 (C-2(s-1)-\tfrac{11}{8})\eta-(2A+3)\log_qL
                             -2\log_q3-\log_q12-6.
\]
Here $C\ge4s+16$ and $\eta\ge64(A+1)y$ make this greater than eight.

\emph{A completely peeled witness.}
The same estimate with $E=sd$, now using $\log_qL\ge4b$, which
follows from $\log_2L\ge4bw$, gives
\[
 \log_q\Gamma_d\le(61s+2)d\log_qL.
\]
The compressed form consists of the number of rules, in
$\lceil\log_q(D+1)\rceil$ symbols, the replay description, $c$
anchors of $\lceil\log_q\ell\rceil$ symbols each, and one integer of
range at most $q^\ell(3/P)^d$ that carries the literal letters and the
pivot digits. Its length exceeds $\ell-d\log_qP+c\log_q\ell$ by at most
\[
 \log_q(D+1)+\log_q\Gamma_d+c+d\log_q3+3
 \le(61s+5+s/4)\,d\log_qL+3\le C_{\mathrm{meta}}d\log_qL+4,
\]
using $D+1\le sD\le L$, $c\le sd$ and $\log_qL\ge4$. Since
$P\ge \ell^{s-1}L^A$ and $c=(s-1)d+1-g$, the saving is consequently at
least
\begin{equation}\label{d:explicit-peel}
 (A-C_{\mathrm{meta}})d\log_qL+(g-1)\log_q\ell-4.
\end{equation}
For $g\ge1$ it exceeds eight. For $g=0$, the integer $d>R$
satisfies
\[
 d>\frac{\kappa\lfloor\log_2\ell\rfloor}{\lceil\log_2L\rceil}
   \ge\frac\kappa4\frac{\log_2\ell}{\log_2L}.
\]
Since $A-C_{\mathrm{meta}}\ge16/\kappa+8$, the first term of
\eqref{d:explicit-peel} is at least $4\log_q\ell$. This pays the extra
anchor of a tree and leaves eight symbols of saving.

\emph{The three weights.}
Finally,~\eqref{d:core-mean}, $s-1=2t-1$, and $\Gamma\le \ell^{1/8}$
give
\[
 \mu_{\mathrm{core}}\le r_0\ell^{-7/8},\qquad
 \mu_{\mathrm{exc}}\le C_{\mathrm{exc}}q^{bs}L^{1-A}.
\]
The choice of $Z$ ensures that three times each expression is at most
$q^{-8}$. The bound~\eqref{d:matching-mean} is at most
$q^{-4}\ell^{-7/8}\le q^{-8}$, because $K=3\eta+4$.
With~\eqref{d:three-bounds}, all three integer weights therefore
have total mass at most $q^{\ell-8}$.
\end{proof}

It remains to check that the setup and the prefix computations are
polynomial-time algorithms, counting bit operations. The point that
needs care is the core weight: it is computed in polynomial time
because it enumerates only the letters at the active positions of the
final rules.

\begin{lemma}[Finite enumeration and bit complexity]\label{d:finite}
For fixed $t,b,q$, the hash, the lists, the conditional expectations,
the prefix masses, and the compressed forms above have polynomial size and
deterministic polynomial bit complexity in $\ell$.
\end{lemma}

\begin{proof}
We bound the sizes of the lists, then the setup, then the arithmetic.

\emph{The lists.}
Let $Q_0=q^{C(b+4)}$, so that $q^L\le Q_0\ell^C$. Up to factors
depending only on $t,b,q$, the finite enumerations have the following
sizes:
\[
\begin{array}{ll}
 \text{entries of $H$}&\theta Q_0\ell^C,\\
 \text{members of all families}&\ell^{2C+1/8},\\
 \text{ordered pairs of members of one family}&\ell^{4C+1/8},\\
 \text{descriptions, anchors, and assignments for cores}
       &\ell^{tr_0+2Csr_0+1/8},\\
 \text{exceptional records and assignments}
       &L \ell^{s-1+2Cs},\\
 \text{matching patterns}&\ell^{17/8}.
\end{array}
\]
Polynomial factors in $L$ may be included in these bounds where
needed. The exponents are large. For binary codes correcting two
edits, where $q=2$, $t=2$ and $b=1$, we have $s=4$, $C=32$ and
$r_0=39$, and the exponent of the core enumeration is
$tr_0+2Csr_0+\tfrac18=10062+\tfrac18$. The core enumeration assigns
at most $sr_0(2L+b)$ original
letters. Enumerating the letters of all the earlier bubbles in the
history would instead introduce a factor $q^{\Theta(DL)}$; the
algorithm does not do this. Replaying a description handles $O(DL)$
letters and takes polynomial time. The lists of vectors of each
family, sorted by hash value, can be computed once and stored with
the public data. The catalogue has at most a fixed factor times
$(L+1)^{2s}\ell^{2Cs}$ rules. For each component the test enumerates at
most $2^R\le \ell^\kappa$ zero-one vectors, as proved in
Proposition~\ref{d:recognizer}.

\emph{The setup.}
At each of the $\theta q^L$ stages that fix one entry of $H$, try its
three values and scan the finite lists of objects. For each object
perform the consistency and rank calculations over $\mathbb F_3$
described above. If $T_{\mathrm{obj}}$ is the sum of the sizes of the
lists of pairs, of core objects, and of exceptional objects, a crude
bound for the setup is
\[
 q^LT_{\mathrm{obj}}\,\operatorname{poly}
                 (q^L,L,D,\theta,\ell\log q).
\]
It has fixed degree for fixed $t,b,q$, because
$\theta=O_{t,b,q}(\log \ell)$. Every object has all its
letters assigned before its conditional probability is computed. The
algorithm never asks for the number of words that extend a prefix and
have a prescribed hash value.

\emph{The arithmetic.}
The integer prefix masses have $O(\ell\log q+\log T_{\mathrm{obj}})$
bits. The conditional probabilities have denominators dividing
$P^{r_0}$, or dividing $P$ for pairs and single
differences. In a normalized root mass, each of them is multiplied by
a factor $q^{-|S|}$, whose denominator divides $q^\ell$. The potential
$\Phi$ also uses the denominators $M_j$.
Even their product has at most
$\sum_j\log M_j=\operatorname{poly}(\ell)$ bits. Summing the lists,
normalizing by the nonzero means, comparing candidates, and packing
addresses therefore take polynomial bit time, and not merely
polynomially many arithmetic operations of unbounded cost. The same
holds for field arithmetic and elimination. The prefix sums for a
fixed hash and the counts of equality components were given
explicitly above. This completes the proof.
\end{proof}

\subsection{One shrinking injection}\label{sec:c-compressor}

We now combine the compressed forms into one map. Recall from
Definition~\ref{d:accepted} that $\cS_\ell$ is the set of accepted words
of length $\ell$, and that every other word of length $\ell$ is rejected. A
word is rejected for one of three reasons: it is not strong; it is
exceptional, that is, it has a record with fewer than $s$ edits, or a
nonseparated record with $s$ edits, to a distinct word of the same
length with the same hash value; or the test of
Section~\ref{sec:d-test} stops at a first event.

The compressor has three branches, and they are not these three
reasons. The first branch takes the rare words: those that are not
strong, the exceptional ones, and those whose first-event witness is
left with a core by peeling. It writes such a word by an address. The
other two branches take the remaining words with a first event, and
write them by an index in a small family or by the bucket indices of
peeling. The compressor examines the branches in a fixed order, so the
branch used for a word is determined.

\begin{proposition}[Compression of every rejected word]\label{d:compressor}
For each fixed $t\ge2$, $b\ge1$, and $q\ge2$, the setup above gives,
for every $\ell\ge \ell_0$, a deterministic injection
\[
 \operatorname{Comp}_\ell:\Sigma^\ell\setminus\cS_\ell\longrightarrow\Sigma^{\ell-1}.
\]
Setup, evaluation and inversion take polynomial time. The public data
have polynomial size.
\end{proposition}

\begin{proof}
Choose the hash by Lemma~\ref{d:combined-CE}, and add the three
weights:
\[
 \Omega_{\mathrm{rare},H}
   =\Omega_{\mathrm{match}}+\Omega_{\mathrm{exc},H}+\Omega_{\mathrm{core},H}.
\]
The prefix masses of $\Omega_{\mathrm{rare},H}$ are the sums of theirs. By
Lemma~\ref{d:parameters}, its total mass is at most
$3q^{\ell-8}\le q^{\ell-6}$.

\emph{The three branches.}
On a rejected word, take the first applicable branch in the following
order:
\begin{enumerate}
 \item the word is not strong; or it has a record with fewer than $s$
       edits, or a nonseparated record with $s$ edits, to a distinct
       word of the same length with the same hash value; or peeling
       its first-event witness leaves a nonempty core. Use
       the address given by $\Omega_{\mathrm{rare},H}$
       (Lemma~\ref{d:addresses});
 \item the first-event witness has a bubble with a small family; use
       the compressed form of Lemma~\ref{d:small-family} for the first
       such bubble;
 \item peeling removes every rule; use the bucket indices of
       Lemma~\ref{d:peeling}.
\end{enumerate}

\emph{Every rejected word is covered.}
The weight $\Omega_{\mathrm{rare},H}$ is at least one on every word of the
first branch. Indeed, $\Omega_{\mathrm{match}}$ covers the words that are
not strong. A strong word is $K$-unique
(Lemma~\ref{d:self-matching}), so $\Omega_{\mathrm{exc},H}$ covers it if it
has a record as in the first branch. And $\Omega_{\mathrm{core},H}$ covers a
word whose witness leaves a core. If the first branch does not apply,
the rejected word has a first event, with the witness of
Proposition~\ref{d:first-event}, and peeling removes every rule of
this witness. If in addition no family in the witness is small, every
pivot family is large, and Lemma~\ref{d:peeling} applies.

\emph{Length.}
The address of the first branch has $\ell-6$ symbols, by
Lemma~\ref{d:addresses}. By Lemma~\ref{d:parameters}, the compressed forms
of the second and third branches have at most $\ell-8$ symbols. That of
the third branch begins with the number of rules, in a fixed width,
and both then give the index of a replay description. These determine
all later field widths and radices, so the inverse can tell the
compressed form from what follows it. Write a fixed identifier of the
branch in $h_0=\lceil\log_q3\rceil\le2$ symbols, followed by the
address or the compressed form, and fill the word up to the length $\ell-1$
with copies of a fixed symbol. The identifier and what follows it take
at most $\ell-4$ symbols, so the output could be shorter. It is filled up
to length exactly $\ell-1$ because the repair loop of
Section~\ref{sec:d-repair} needs every compression to remove the same
number of symbols, and one symbol is enough: the redundancy of the
code does not depend on how much the compressor shortens a word.

\emph{Inversion.}
Parse the identifier, fail if it names no branch, and otherwise run
the inverse of its branch on what follows. That inverse fails or
returns a word of length $\ell$ (Section~\ref{sec:c-setting}). The
inverse of each branch recovers the original word, and the outputs of
different branches begin with different identifiers, so
$\operatorname{Comp}_\ell$ is injective and the inverse returns $x$ on
$\operatorname{Comp}_\ell(x)$. It can also return a word on an input that
is not $\operatorname{Comp}_\ell(x)$ for any rejected word $x$. For
instance, the weight may
count a word several times, and then several integers lead to that
word, of which one is its address; a bubble or a witness may pass
every check of the inverse without being the one that the test and the
compressor select;
and a list of entries may have the format of a replay description
without being the description of a witness.
The re-encoding of Proposition~\ref{d:wrapper-decoding} excludes such
inputs.

\emph{Running time.}
All procedures take polynomial time, by Lemma~\ref{d:finite} and the
bound of Proposition~\ref{d:recognizer}.
\end{proof}

\section{Encoding and decoding}\label{sec:d-encoding}

The preceding sections give, for every sufficiently large length
$\ell$, a set $\cS_\ell$ of accepted words with labels, and a
compressor that shortens every rejected word of that length by one
symbol. This section turns them into the encoder and
decoder of Theorem~\ref{thm:deterministic}. Three problems remain.
\begin{enumerate}
\item \emph{An encoder for every message.} The compressor shortens a
rejected word, but the result may be rejected again. Repeating the
compression ends at an accepted word, whose length is not known in
advance.
\item \emph{The label and the length must survive the edits.} The
preceding sections guarantee only that two accepted words of the same
length with the same label are not confusable. So the label and the
length of the accepted word have to be sent with it, and the edits may
fall on them as well.
\item \emph{The length is expensive.} Sending the length of the
accepted word directly would cost about $\log_qn$ further symbols,
which the redundancy bound does not allow.
\end{enumerate}
Section~\ref{sec:d-repair} solves the first problem by a loop that can
be undone. Sections~\ref{sec:d-labels}
and~\ref{sec:d-tags} prepare the labels and the short edit-correcting
codes, called tag codes, that will protect the label and the length.
Section~\ref{sec:d-bins}
solves the third problem: the symbols freed by the loop pay for
the length. Sections~\ref{sec:d-separation} and~\ref{sec:d-decoding}
prove that the resulting code corrects $t$ edits and can be decoded,
and Section~\ref{sec:d-completion} completes the proof of
Theorem~\ref{thm:deterministic}.

Throughout this section, $t,b,q$ are fixed and $s=2t$. As in
Theorem~\ref{thm:deterministic}, $n$ is the length of the code. The
length of the message, which the theorem writes $k_n$, is written $k$.
The words that are tested and compressed are the message and shorter
words, and as in Sections~\ref{sec:borrowed}
to~\ref{sec:d-compression}, $\ell$ is the length of such a word. All
running times are deterministic and polynomial in $n$; their degrees
and constants may
depend on $t,b,q$.

Recall that $d_b(x,y)$ is the minimum number of $b$-substring edits
transforming $x$ into $y$ (Section~\ref{sec:intro}). An edit can be
reversed, so a code corrects $t$ such edits exactly when distinct
codewords have distance greater than $s$.

\subsection{A decreasing repair loop}\label{sec:d-repair}

We first map every message to an accepted word. The idea is to
compress the current word as long as it is rejected. Each compression
removes exactly one symbol, so the length of the final word tells how
many compressions have to be undone.

The preceding construction is carried out separately for each length
$\ell\ge \ell_0$, with the parameters and the hash chosen for that
length. Here $\ell_0$ is the threshold of Lemma~\ref{d:parameters}, which
depends only on $t,b,q$. For such a length the construction gives the
set $\cS_\ell\subseteq\Sigma^\ell$ of accepted words and, by
Proposition~\ref{d:compressor}, an injection
\[
 \operatorname{Comp}_\ell:\Sigma^\ell\setminus\cS_\ell\longrightarrow\Sigma^{\ell-1}
\]
with an inverse in the sense of Section~\ref{sec:c-setting}: it halts
in polynomial time on every input, with a word of length $\ell$ or a
failure, and it is not asked to decide whether its input is a value of
$\operatorname{Comp}_\ell$.

For $\ell<\ell_0$ we declare every word of length $\ell$ accepted, so
that $\cS_\ell=\Sigma^\ell$; in particular, the empty word is
accepted. No word of such a length is compressed, and the inverse of
$\operatorname{Comp}_\ell$ is defined to fail on every input.

\begin{lemma}[Repair and its inverse]\label{d:repair}
For every $k\ge1$, there is a polynomial-time injection
\[
 \operatorname{Rep}_k:\Sigma^{k}\longrightarrow\bigcup_{\ell=0}^k\cS_\ell .
\]
It has an inverse in the sense of Section~\ref{sec:c-setting}: a
polynomial-time procedure that, on every word of length at most $k$,
returns a word of length $k$ or fails, and that returns $u$ on
$\operatorname{Rep}_k(u)$. The loop that computes
$\operatorname{Rep}_k$ and this procedure make at most $k$ steps.
\end{lemma}

\begin{proof}
We define $\operatorname{Rep}_k$ by a loop and then describe a procedure that undoes
the loop.

\emph{The loop.}
For a message $u\in\Sigma^k$, start at $x=u$. While $x$ is rejected,
replace it by
\begin{equation}\label{d:repair-step}
 x\longleftarrow \operatorname{Comp}_{|x|}(x).
\end{equation}
Each compression decreases the length by one. The empty word is
accepted, so the loop stops after at most $k$ compressions, at an
accepted word. Define this word to be $\operatorname{Rep}_k(u)$. If its length is
$\ell$, the loop made $k-\ell$ compressions.

\emph{The reverse procedure.}
Let $y$ be a word of length at most $k$, and start with $y$ as the
current word. While the current word is shorter than $k$, let $\ell$
be its length and apply the inverse of $\operatorname{Comp}_{\ell+1}$
to it. If that
inverse fails, fail. Otherwise its output, a word of length $\ell+1$,
becomes the current word. When the current word has length $k$, return
it.

\emph{Correctness.}
The compressor is injective and shortens every word by exactly one
symbol. So if $y=\operatorname{Rep}_k(u)$, the loop made $k-|y|$ compressions, and the
reverse procedure undoes them one at a time, in the reverse order, and
returns $u$. This also proves that $\operatorname{Rep}_k$ is injective.

\emph{Cost.}
The loop and the reverse procedure make at most $k$ steps, each with
polynomial cost. For the reverse procedure this holds on every input,
including a word that is not $\operatorname{Rep}_k(u)$ for any
message $u$.
\end{proof}

\subsection{Labels at every length}\label{sec:d-labels}

The loop ends at an accepted word whose length $\ell$ can be any
integer from $0$ to $k$. We therefore prepare labels separately at
every length, and bound their number uniformly.

For $\ell\ge \ell_0$, an accepted word $x\in\cS_\ell$ has the label
\[
 f_\ell(x)=\bigl(H_\ell R_{L_\ell}(x),\chi_{H_\ell}(x)\bigr),
\]
formed by its hash value and its colour
(Definition~\ref{d:accepted}). Here $H_\ell$, $L_\ell$ and $P_\ell$
denote the hash, the gram length and the number of hash values chosen
for length $\ell$. There are at most $3P_\ell$ labels, and by
Proposition~\ref{d:proper-parity}, two distinct accepted words of
length $\ell$ with equal labels have distance greater than $s$. We
call this the \emph{distance property} of the labels at length
$\ell$.

For $\ell<\ell_0$ every word is accepted, and we take the word itself as
its label: $f_\ell(x)=x$. No two distinct words of length $\ell$ then
have equal labels, so the distance property holds at these lengths as
well.

Each length has its own hash and parameters, so labels at different
lengths are unrelated: the distance property says nothing about two
words of different lengths.

The tag codes are prepared before any message is seen, and they must
be able to carry the label of the accepted word whatever the length of
that word turns out to be. So we need one number that is at least the
number of labels at every length that can occur. These lengths are at
most $k$. We let the bound cover every length up to $n$, because $k$
is defined from the lengths of the tag codes, and these depend on the
bound. The parameter bounds of
Lemma~\ref{d:parameters} give $P_\ell<3\ell^{s-1}L_\ell^A$ for
$\ell\ge \ell_0$, with $L_\ell=C(\lceil\log_q\ell\rceil+b+3)$. Set
$L_n=C(\lceil\log_q n\rceil+b+3)$, and define the bound by
\begin{equation}\label{d:public-label-bound}
 B_n=\max\{q^{\ell_0},9n^{s-1}L_n^A\}.
\end{equation}
This integer is at least the number of labels at every length up to
$n$: it is at least $3P_\ell$ for every $\ell_0\le\ell\le n$, and at
least the number $q^\ell$ of words for every $\ell<\ell_0$.

A tag code will carry a label as an integer below $B_n$, in the same
form at every length. So we number the labels at each length by distinct
integers in $\{0,\ldots,B_n-1\}$. For $\ell\ge \ell_0$, read the
entries of the label, which are elements of $\mathbb F_3$, as the
digits of an integer in base three. For $\ell<\ell_0$, read the
symbols of the word as the digits of an integer in base $q$, where the
symbols of $\Sigma$ stand for $0,\ldots,q-1$ in the fixed order of the
alphabet. From here on $f_\ell(x)$ denotes this integer.

\subsection{Truncation and short tag codes}\label{sec:d-tags}

The label and the length will be written in short edit-correcting
codes appended to the accepted word. Two tools are needed: a lemma on
truncation, and the short codes themselves.

The lemma is for the proof that two transmitted words are far apart
(Section~\ref{sec:d-separation}). A transmitted word will consist of
several parts, among them the accepted word and two words of tag codes
(Section~\ref{sec:d-bins}). We will know that one part of the first
word is far from the corresponding part of the second; for instance,
the two words may end in different words of one tag code. From this we
want to conclude that the two transmitted words are far apart. This is
not immediate, because a sequence of edits that turns one transmitted
word into the other need not respect the boundaries between the parts.
The lemma shows that the conclusion holds all the same: cutting the
same number of symbols off the same end of two words does not increase
their distance. So if the words that remain after such cuts are far
apart, the two words we started with are far apart.

\begin{lemma}[Truncation does not increase the distance]\label{d:truncation}
For a word $w$ and an integer $r\ge0$, let $\operatorname{rt}_r(w)$ be
$w$ without its last $\min\{r,|w|\}$ symbols, and let
$\operatorname{lt}_r(w)$ be $w$ without its first $\min\{r,|w|\}$
symbols. Then for all words $w,w'$ and every $r\ge0$,
\[
 d_b\bigl(\operatorname{rt}_r(w),\operatorname{rt}_r(w')\bigr)
       \le d_b(w,w'),
 \qquad
 d_b\bigl(\operatorname{lt}_r(w),\operatorname{lt}_r(w')\bigr)
       \le d_b(w,w').
\]
\end{lemma}

\begin{proof}
We show that $\operatorname{rt}_r$ sends two words differing by one
edit to words differing by at most one edit, and then apply this along
an edit path.

Consider one edit $AUB\longmapsto AVB$, with $|U|,|V|\le b$.
If $|B|\ge r$, applying $\operatorname{rt}_r$ leaves the same edit with a shorter common
suffix. Otherwise put $h=r-|B|>0$. The outputs are prefixes of $AU$
and $AV$ of lengths
\[
 \max\{0,|A|+|U|-h\},\qquad
 \max\{0,|A|+|V|-h\}.
\]
There are two cases. If both lengths are at least $|A|$, the outputs
share $A$ and the remaining strings have length at most $b$. If one
length is smaller than $|A|$, the shorter output is a prefix of the
longer. Their length difference is at most $\bigl||U|-|V|\bigr|\le b$,
since $z\mapsto\max\{0,z\}$ is $1$-Lipschitz. Thus at most one edit
suffices in either case.

Apply this argument to every intermediate word of an edit path, using
the same $r$. The argument also covers intermediate words shorter than
$r$ and empty outputs. Reversing words proves the assertion for
$\operatorname{lt}_r$.
\end{proof}

We turn to the short codes. A \emph{tag code} is a set of words of one
length, called tags, with
minimum $d_b$ distance greater than $s$. It protects a small amount of
information against $t$ edits. The next lemma says how many tags a
greedy scan finds, and Lemma~\ref{d:tag-length} gives a sufficient tag
length. In this subsection $m$ and $M$ denote the tag length and the
number of tags; they are not the parameter $m=L-1$ of the earlier
sections or the sizes $M_j$ of the families.

\begin{lemma}[Greedy tag codes]\label{d:tag-code}
For every integer $M\ge1$, a code of $M$ tags in $\Sigma^m$ with
minimum $d_b$ distance greater than $s$ can be constructed whenever
$q^m\ge M D_b(m)$, where
\begin{equation}\label{d:tag-ball}
 D_b(m)=(s+1)(b+1)^{2s}q^{bs}(m+sb+1)^s.
\end{equation}
The construction and its lookup tables have size and running time
polynomial in $q^m$ for fixed $t,b,q$.
\end{lemma}

\begin{proof}
We bound the number of words within distance $s$ of a tag and then
scan greedily.

\emph{The ball.}
In a sequence of at most $s$ edits from a length-$m$ word, every
intermediate length is at most $m+sb$. Each edit has at most $m+sb+1$
positions, $b+1$ removed lengths, and
$\sum_{i=0}^bq^i\le(b+1)q^b$ replacement strings. Counting all records
of lengths zero through $s$, including invalid ones, bounds the whole
radius-$s$ ball, over all endpoint lengths, by \eqref{d:tag-ball}.

\emph{The scan.}
Scan $\Sigma^m$ in the lexicographic order. Retain each word that is
not yet marked, and mark the words of $\Sigma^m$ within distance $s$
of it, generating them by edit records. Two retained words are then at
distance greater than $s$. Each retained word marks at most $D_b(m)$
words, so the scan retains at least $M$ words under the stated
inequality.
The finite scan and record enumeration give the asserted complexity
bounds.
\end{proof}

\begin{lemma}[A sufficient tag length]\label{d:tag-length}
Choose an integer $C_{\mathrm{tag}}\ge bs$ satisfying
\begin{equation}\label{d:tag-constant}
 2^{C_{\mathrm{tag}}-bs}
 \ge(s+1)(b+1)^{2s}(C_{\mathrm{tag}}+s+2)^s.
\end{equation}
Such a constant is computable and depends only on $t,b$. For integers
$M\ge1$ and $e\ge0$, let $\lambda=\lceil\log_q M\rceil$ and
\[
 m=\lambda+s\lceil\log_q(\lambda+e+sb+2)\rceil+C_{\mathrm{tag}}.
\]
Then $q^m\ge MD_b(m+e)$. For $e=0$ this is the condition of
Lemma~\ref{d:tag-code}. The number $e$ allows for tags that are up to
$e$ symbols longer than $m$, as the inner tags of
Section~\ref{sec:d-bins} are.
\end{lemma}

\begin{proof}
Exponential growth ensures that an integer satisfying
\eqref{d:tag-constant} is found by sequential search.

For the displayed length, put $v=\lambda+e+sb+2$ and
$r=\lceil\log_q v\rceil\le v$. Then
$m+e+sb+1\le(C_{\mathrm{tag}}+s+2)v$. Also
$q^\lambda\ge M$, $q^r\ge v$, and
$q^{C_{\mathrm{tag}}-bs}\ge2^{C_{\mathrm{tag}}-bs}$.
Together with \eqref{d:tag-constant}, these inequalities give
$q^m\ge M D_b(m+e)$.
\end{proof}

\subsection{Length bins and the transmitted word}\label{sec:d-bins}

We now assemble the transmitted word, which has the length $n$ of the
code. The accepted word produced by the repair loop is followed by two
tags.
An \emph{inner tag} protects the length $\ell$ of the accepted word
and its label. Tags of one length that could name every $\ell$ would
be too long. So the values of $\ell$ are grouped into bins: bin $j$
contains at most $q^j$ of them, and the inner tags of bin $j$ are $j$
symbols longer than those of bin~$0$. These $j$ symbols are paid for
by the symbols that the repair loop has freed.
An \emph{outer tag} protects the index of the bin. The index takes only
about $\log_qn$ values, so this tag has doubly logarithmic length.

\paragraph{Public parameters.}
All parameters are determined by $n$. The inner tag of bin $j$ will
have length $m_0+j$, the outer tag length $m_{\mathrm{out}}$, and the
message the remaining $k$ symbols, where
\begin{equation}\label{d:wrapper-parameters}
\begin{split}
 j_{\max}&=\lceil\log_q(n+1)\rceil,\qquad
 \lambda=\lceil\log_q B_n\rceil,\qquad
 \lambda_{\mathrm{out}}=\lceil\log_q(j_{\max}+1)\rceil,\\
 m_0&=\lambda+s\lceil\log_q(\lambda+j_{\max}+sb+2)\rceil
       +C_{\mathrm{tag}},\\
 m_{\mathrm{out}}&=\lambda_{\mathrm{out}}
       +s\lceil\log_q(\lambda_{\mathrm{out}}+sb+2)\rceil
       +C_{\mathrm{tag}},\qquad k=n-m_0-m_{\mathrm{out}}.
\end{split}
\end{equation}
Here $j_{\max}$ bounds every bin index. The two tag lengths are those
of Lemma~\ref{d:tag-length}: $m_0$ for $M=B_n$ and $e=j_{\max}$, and
$m_{\mathrm{out}}$ for $M=j_{\max}+1$ and $e=0$. For sufficiently
large $n$, $k\ge1$.

\paragraph{The tag codes.}
Lemma~\ref{d:tag-length} gives
\[
 q^{m_0}\ge B_n D_b(m_0+j_{\max}).
\]
Since $D_b$ is increasing, $q^{m_0+j}\ge B_nq^jD_b(m_0+j)$ for every
$0\le j\le j_{\max}$, so by Lemma~\ref{d:tag-code} a greedy inner tag
code of length $m_0+j$ has at least $B_nq^j$ words. Prepare these
codes. Also prepare an outer tag code $U$ of length $m_{\mathrm{out}}$
for the $j_{\max}+1$ bin indices $0,\ldots,j_{\max}$. Each code has
minimum distance greater than $s$.

\paragraph{Bins.}
For a message $u\in\Sigma^{k}$, let $x=\operatorname{Rep}_k(u)$ be the accepted word
of Lemma~\ref{d:repair}, let $\ell=|x|$, and set
\[
 \Delta=k-\ell,\qquad j=\lceil\log_q(\Delta+1)\rceil.
\]
Thus $\Delta$ is the length lost in the repair loop, and we say that
the length $\ell$ lies in bin $j$. Bin $0$ contains only $\ell=k$. For
$j\ge1$, the lengths in bin $j$ are those with
$q^{j-1}\le\Delta\le q^j-1$, so bin $j$ contains at most $q^j$
lengths. Also $q^\Delta\ge\Delta+1$ for every
nonnegative integer $\Delta$, whence $j\le\Delta$: the loop has freed
at least as many symbols as the bin index.

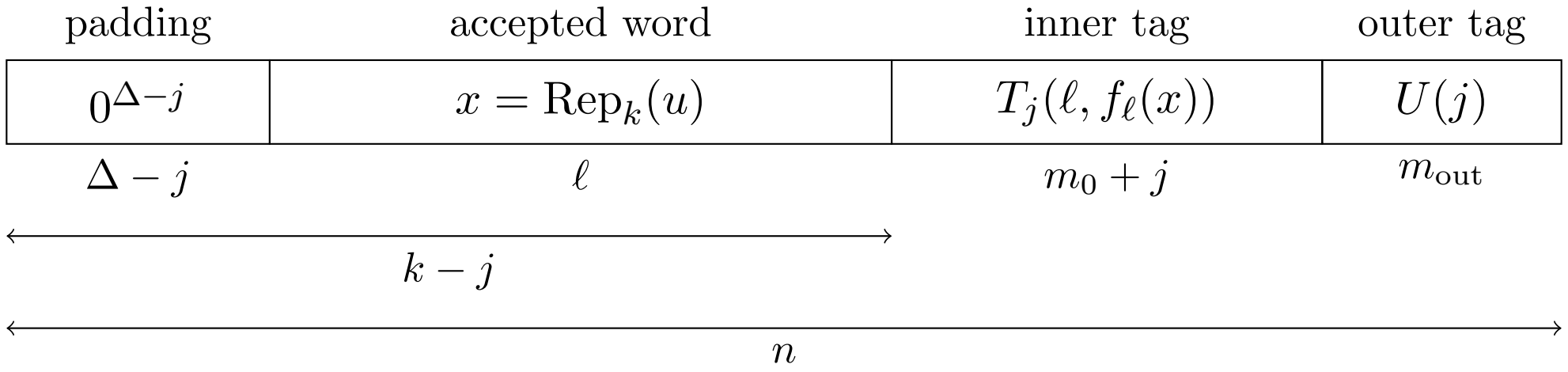
\begin{figure}[htbp]
\centering
\begin{tikzpicture}[x=1cm,y=0.7cm]
  \draw (0,0) rectangle (2.2,1);
  \draw (2.2,0) rectangle (7.4,1);
  \draw (7.4,0) rectangle (11.0,1);
  \draw (11.0,0) rectangle (13.0,1);
  \node at (1.1,0.5) {$0^{\Delta-j}$};
  \node at (4.8,0.5) {$x=\operatorname{Rep}_k(u)$};
  \node at (9.2,0.5) {$T_j(\ell,f_\ell(x))$};
  \node at (12.0,0.5) {$U(j)$};
  \node[above] at (1.1,1) {\small padding};
  \node[above] at (4.8,1) {\small accepted word};
  \node[above] at (9.2,1) {\small inner tag};
  \node[above] at (12.0,1) {\small outer tag};
  \node[below] at (1.1,0) {\small $\Delta-j$};
  \node[below] at (4.8,0) {\small $\ell$};
  \node[below] at (9.2,0) {\small $m_0+j$};
  \node[below] at (12.0,0) {\small $m_{\mathrm{out}}$};
  \draw[<->] (0,-1.1) -- (7.4,-1.1) node[midway,below] {\small $k-j$};
  \draw[<->] (0,-2.2) -- (13.0,-2.2) node[midway,below] {\small $n$};
\end{tikzpicture}
\caption{The transmitted word $\operatorname{Enc}_n(u)$
of~\eqref{d:wrapped-word}, with the length of each part. Here
$\ell=|x|$, $\Delta=k-\ell$ and $j=\lceil\log_q(\Delta+1)\rceil$. The
drawing is not to scale.}
\label{fig:wrapped-word}
\end{figure}

\paragraph{The transmitted word.}
Fix an alphabet symbol, denoted by $0$, for padding.
Assign distinct inner tags $T_j(\ell,z)$ to the at most $B_nq^j$
pairs consisting of a length $\ell$ in bin $j$ and a label
$z\in\{0,\ldots,B_n-1\}$. Unused tags or empty bins have no effect.
Transmit
\begin{equation}\label{d:wrapped-word}
 \operatorname{Enc}_n(u)=0^{\Delta-j}\,x\,T_j(\ell,f_\ell(x))\,U(j).
\end{equation}
The padding exponent $\Delta-j$ is nonnegative, and the total length
is exactly
$(\Delta-j)+\ell+(m_0+j)+m_{\mathrm{out}}=n$.
Figure~\ref{fig:wrapped-word} shows the four parts. The \emph{code} is
the set of the words $\operatorname{Enc}_n(u)$ for $u\in\Sigma^k$.
This set is the \emph{image} of $\operatorname{Enc}_n$, and its
elements are the \emph{codewords}.

The encoder is systematic only on the accepted messages. If the
message $u$ is accepted, the
repair loop leaves it unchanged: $x=u$ and $\Delta=j=0$, so the
transmitted word is $u$ followed by its two tags. A rejected message
is replaced by a shorter accepted word, and it is this word that is
transmitted. At most a fraction $1/q$ of the messages are rejected,
because the compressor maps the rejected words of length $k$
injectively to words of length $k-1$
(Proposition~\ref{d:compressor}).

\subsection{The distance of the code}\label{sec:d-separation}

We prove that two distinct transmitted words are far apart. The plan
is to cut both words down to a part in which they are known to be far
apart: the outer tags, the inner tags, or the accepted words.
Lemma~\ref{d:truncation} shows that such a cut does not increase the
distance.

\begin{proposition}[Distance of the code]
\label{d:wrapper}
The map $\operatorname{Enc}_n:\Sigma^{k}\to\Sigma^n$ is injective,
and its image corrects $t$ edits.
\end{proposition}

\begin{proof}
Take two distinct messages. We distinguish three cases, according to
the first of the following data in which the two transmitted words
differ: the bin $j$, the pair $(\ell,f_\ell(x))$, and the accepted
word $x$.

\emph{The bins differ.}
Delete the first $n-m_{\mathrm{out}}$ symbols of both words. This
leaves distinct outer tags.

\emph{The bins agree, but the pairs $(\ell,f_\ell(x))$ differ.}
Delete the last $m_{\mathrm{out}}$ symbols and then the first $k-j$
symbols of both words. This leaves distinct inner tags of the same
length $m_0+j$.

\emph{The pairs agree.}
Delete the last $m_0+j+m_{\mathrm{out}}$ symbols and then the first
$k-\ell-j$ symbols of both words. This leaves two accepted words of
length $\ell$ with the same label. They are distinct by
Lemma~\ref{d:repair}, because the messages are distinct.

In each of the three cases the remaining words have distance greater
than $s$: in the first two because they are distinct words of one tag
code, and in the third by the distance property of the labels
(Section~\ref{sec:d-labels}). Every truncation has the same fixed
length on the two words under comparison, so
Lemma~\ref{d:truncation} gives the same lower bound for the
transmitted words. Hence distinct messages have transmitted words at
distance greater than $s$. This proves that the image corrects $t$
edits, and it also proves injectivity.
\end{proof}

\subsection{The image test and decoding}\label{sec:d-decoding}

An accepted word whose length $\ell$ and label are known is recovered
by a search. After at most $t$ edits, list the words of length $\ell$
within $t$ edits of the received word. The word that was sent is among
them, and it is the only one of them that lies in $\cS_\ell$ and has
that label, by the distance property of the labels
(Section~\ref{sec:d-labels}). Whether a word lies in $\cS_\ell$ can
be decided in polynomial time. This search is the only decoder we
have for the accepted words
(Section~\ref{sec:d-label}). The decoder of the code
makes the same search over whole transmitted words: it lists every
word of length $n$ from which the received word could have come, and
tests each candidate for membership in the image of
$\operatorname{Enc}_n$.

So the tags are never decoded from a damaged word. They are read only
on a candidate, where they stand undamaged at known positions, and this
is why a tag code needs only its minimum distance. Decoding the tags
first would not save the search, and it would be harder: in the
received word the edits have moved the parts, so the positions of the
tags are not known.

\begin{proposition}[Image test and decoding]
\label{d:wrapper-decoding}
The map $\operatorname{Enc}_n$ has a polynomial-time encoder, a
polynomial-time exact test of membership in its image, and a
polynomial-time decoder, which returns $u$ from every word obtained
from $\operatorname{Enc}_n(u)$ by at most $t$ edits.
\end{proposition}

\begin{proof}
Encoding evaluates $\operatorname{Rep}_k$, a label, and two stored tags. We describe
the image test and then the decoder.

\emph{The image test.}
Let $w$ be a word of length $n$. Read its final $m_{\mathrm{out}}$
symbols as an outer tag $U(j)$, and the preceding $m_0+j$ symbols as
an assigned inner tag, which supplies $(\ell,z)$. The test fails if no
such tags exist. The length $\ell$ lies in bin $j$, so $\ell\le k-j$,
and the $\ell$ symbols that precede the inner tag form a word $x$.
Apply the reverse procedure of Lemma~\ref{d:repair} to $x$. The test
fails if that procedure fails. Otherwise the procedure returns a word
$u\in\Sigma^k$, and $w$ passes the test exactly when
$\operatorname{Enc}_n(u)=w$.

This test is exact. A word that passes is $\operatorname{Enc}_n(u)$
and so lies in the image. Conversely, if
$w=\operatorname{Enc}_n(u')$, then by~\eqref{d:wrapped-word} the steps
above read the two tags and the accepted word $x=\operatorname{Rep}_k(u')$, the reverse
procedure returns $u'$, and the comparison succeeds. The test then
also gives the message $u'$. The comparison replaces separate checks
of the padding, of the bin, of the label and of the acceptance of $x$.
It is the only check of this kind: the inverses of the compressor do
not decide whether their input is a compressed form
(Section~\ref{sec:c-setting}).

\emph{The decoder.}
Given a received word, first reject lengths outside $[n-tb,n+tb]$.
Enumerate all words of length $n$ from which the received word can be
obtained by at most $t$ edits, and apply the image test to each. There are at most
\[
 (t+1)\bigl[(n+2tb+1)(b+1)^2q^b\bigr]^t
\]
edit records to examine. The transmitted word is among the candidates.
Two distinct candidates that pass would be within $2t=s$ edits of one
another, contradicting Proposition~\ref{d:wrapper}. Return the message
from the unique candidate that passes the image test, or reject if
none exists.
\end{proof}

\subsection{Proof of Theorem~\ref{thm:deterministic}}
\label{sec:d-completion}

It remains to collect the setup, bound the running times, and compute
the redundancy.

\begin{proof}[Completion of the proof of Theorem~\ref{thm:deterministic}]
\emph{Setup.}
Prepare the parameters, the hash, the test and the compressor for each
length from $\ell_0$ to $k$. Each setup has a uniform
polynomial bound by the preceding construction, so preparing all
lengths adds only a polynomial factor. The length $\ell$ of the
accepted word, which the inner tag carries, selects the hash; no
further identifier of the hash is transmitted. Lengths below $\ell_0$
follow the conventions of Sections~\ref{sec:d-repair}
and~\ref{sec:d-labels}.

\emph{Running time.}
For fixed $t,b,q$, \eqref{d:public-label-bound} gives
\[
 \log_q B_n=(2t-1)\log_q n+O_{t,b,q}(\log_q\log_q n+1)
\]
for all sufficiently large $n$. Hence $m_0=O_{t,b,q}(\log_q n)$ and
$m_{\mathrm{out}}=O_{t,b,q}(\log_q\log_q n+1)$. The sets that the
greedy scans run over, the largest of which have
$q^{m_0+j_{\max}}$ and $q^{m_{\mathrm{out}}}$ words, therefore have
polynomial size.
The greedy tag setup, its storage, every forward repair and inverse
step, and the decoding enumeration therefore take polynomial bit time.

\emph{Correctness and redundancy.}
The encoder succeeds for all $q^{k}$ messages, and the decoder
recovers each original message after at most $t$ edits, by
Propositions~\ref{d:wrapper} and~\ref{d:wrapper-decoding}. The
redundancy is exactly
\begin{equation}\label{d:wrapper-redundancy}
 n-k=m_0+m_{\mathrm{out}}
 =(2t-1)\log_q n+O_{t,b,q}(\log_q\log_q n+1).
\end{equation}
For sufficiently large $n$, the additive constant is absorbed into the
doubly logarithmic term.

The choices of $A$, the threshold $\ell_0$, and the polynomial costs may
depend on $q$. The conclusion is therefore for a fixed alphabet. It
asserts neither a practical running time nor a remainder that is
uniform in the alphabet.
\end{proof}

\section{Further questions}\label{sec:questions}

The first question is whether the algorithms and their proofs can be
simplified. The setup enumerates the families of bubbles and the tag
codes, and the decoder tries every word within $t$ edits of the
received word. The running times are polynomial for fixed $t,b,q$,
with large exponents and thresholds. Reducing these costs, or
replacing the letter graph and the peeling by something simpler, would
make the construction more useful at the same redundancy.

The second question is whether systematic codes can attain coefficient
$2t-1$. The encoder of Theorem~\ref{thm:deterministic} leaves every
accepted message intact (all but at most a $1/q$ fraction of
$\Sigma^{k_n}$), but shortens the rejected messages before appending
tags; the existence proof of~\cite{EnGadExistence} discards bad words
altogether. Whether a systematic code with coefficient $2t-1$ exists,
and whether one can be constructed in polynomial time, are both open.

The third question concerns the lower-order term. The existence
bound~\cite[Theorem~1.2]{EnGadExistence} has the remainder
$C_{t,b}\log_q\log_qn$, with a constant that does not depend on the
alphabet, whereas the constant $C_{t,b,q}$ of
Theorem~\ref{thm:deterministic} depends on $q$. Can a deterministic
polynomial-time construction attain a constant that does not depend on
$q$?

Whether the coefficient $2t-1$ can be lowered towards the lower bound
$t$ is a question about existence, and it is
open~\cite{EnGadExistence}.

\clearpage
\end{document}